\documentclass[aps,prl,reprint,superscriptaddress,longbibliography,nofootinbib,floatfix]{revtex4-2}
\usepackage{CJKutf8}
\usepackage{amsmath,amssymb,mathrsfs}
\usepackage{hyperref}
\usepackage{orcidlink}
\hypersetup{hidelinks,breaklinks=true}
\newcommand{\dd}{\mathrm d}
\newcommand{\ii}{\mathrm i}
\newcommand{\tr}{\operatorname{tr}}
\newcommand{\diag}{\operatorname{diag}}
\newcommand{\im}{\operatorname{im}}
\newcommand{\G}{\mathscr G}
\newcommand{\K}{\mathcal K}
\newcommand{\X}{\mathcal X}
\newcommand{\F}{\mathcal F}
\newcommand{\papertitle}{Separability of Coupled Black Hole Perturbations in Five-Dimensional Supergravity}
\newcommand{\lead}[2]{\par\phantomsection\label{#1}\emph{#2}---\ignorespaces}
\begin{document}
\title{\papertitle}
\author{Ye Zhou (\begin{CJK*}{UTF8}{gbsn}周烨\end{CJK*})\,\orcidlink{0009-0004-7050-7736}}
\email{ye.zhou.horizon@gmail.com}
\email{zhouye@szbl.ac.cn}
\affiliation{Institute of Systems and Physical Biology, Shenzhen Bay Laboratory, Shenzhen 518055, China}
\begin{abstract}
We separate the coupled gravitational, vector, and scalar perturbations of rotating three-charge black holes in five-dimensional supergravity. Four first-order symmetries yield radial and angular equations for all sixteen polarizations and a map back to the original fields. We construct fixed-frequency expansions for incident radiation and for sources on an anti-de Sitter boundary. With an extra vector multiplet, changing one coupling leaves all light rays unchanged. Yet the number of polarizations that separate in a fixed class of analytic product expansions can fall from twenty to sixteen.
\end{abstract}
\maketitle
\lefthyphenmin=3\relax
\righthyphenmin=3\relax

\phantomsection\label{Sec:Intro}%
Two theories can admit exactly the same rotating black hole. Light rays follow identical paths in the two theories. Does the same set of waves separate? Consider a vector and a scalar that vanish on the solution. Their kinetic terms can still depend on the black hole's electric charges through the background scalars. A wave probes that dependence as its polarization evolves along a ray.

In Kerr, the hidden symmetry that gives a constant of geodesic motion also enters the separation of the wave equations~\cite{Carter1968,Teukolsky1973,FrolovKrtousKubiznak}. A background electric field changes the problem. An electromagnetic wave perturbs the stress tensor at first order, and the metric perturbation in turn drives the electromagnetic wave~\cite{MoncriefGauge,GiorgiKN}. Recent work on Kerr--Newman and its extensions shows how to separate the two fields together~\cite{HintzKN,YoshidaKNdS,ZhaoKNAdS,GrayOvcharenko}. In higher dimensions the usual route through a decoupled curvature equation faces an obstruction~\cite{DurkeeReall,GodazgarHertz}. New approaches to rotating vacuum black holes have progressed from special sectors to the two independent spins of the five-dimensional Myers--Perry solution~\cite{LuninGravity,SantosMP,ZhaoLyuMP} and to tensor equations on Kerr--NUT--(A)dS backgrounds~\cite{GraySkoupyWitzany}.

We consider black holes with a spherical horizon, two rotations, and three independent electric charges in five-dimensional $U(1)^3$ supergravity, the STU model~\cite{CveticYoum,WuSTU}. Here the two scalars that set the local gauge couplings fluctuate along with the metric and the gauge fields. We find four symmetries that mix all three kinds of perturbations. They separate the equations, determine how to reconstruct the physical fields, and give access to waves with prescribed incident or boundary data. We then ask which of these properties survives a change of matter couplings at fixed geometry.

\lead{Sec:Symmetry}{Hidden symmetries and separation.}
Five polarizations belong to the graviton, three to each of the three vectors, and two to the scalars. A separation label must follow a wave as it changes field species. We Fourier transform in nonrotating time $T$ and the two azimuths, with phase $e^{-\ii\omega T+\ii m\phi+\ii n\psi}$. Use squared radius $x$ and latitude variable $z=a^2\cos^2\theta+b^2\sin^2\theta$ for unequal rotation magnitudes. Let $t=x+z$. For mass parameter $\mu$ and boosts $\delta_i$ define
\begin{equation}
 q_i=\mu\sinh^2\delta_i,\quad
 s_i=t+q_i,\quad \Omega=(s_1s_2s_3)^{1/3}.
 \label{eq:shifts}
\end{equation}
The three constrained scalars are $\X_i=\Omega/s_i$. Their product is one. The gauge potentials $A_i$ retain the signs lost on squaring the boosts. The squared gauge coupling $h$ is positive in the anti-de Sitter (AdS) family and vanishes in the asymptotically flat family.

Factor the physical metric as $\widehat g=\Omega g$. The radial and angular entries of the inverse metric $g^{-1}$ are $4D(x)$ and $4Y(z)$. For $h>0$ the cyclic block splits into a sum of two matrices, one in each variable. This accounts for scalar probe separation~\cite{DavisKunduriLucietti,BirkandanWu,ChowSTU}. A tensor wave also feels the rotation of its frame and the background electric flux.

Collect the perturbations in $\Psi=(\Omega^{-1}\delta\widehat g,\delta A_i,u_i)$ with $u_i=\delta\log\X_i$. Denote the action Hessian with its density pairing by $E$ and the infinitesimal diffeomorphisms and Maxwell gradients by $\G$. We find four first-order operators $\K_e$, one for each sign triple $e$ with $e_1e_2e_3=1$. For a purely vector input the scalar output is
\begin{equation}
 (\K_e\Psi)_{u_i}=
 \frac{1}{4\Omega^3}\left[\Pi
 \left(e_j s_j\,{\cal T}_e^\sharp:\dd\,\delta A_j\right)_{j=1}^3\right]_i .
 \label{eq:curl}
\end{equation}
Here $\Pi$ subtracts the mean, $\sharp$ raises both indices with $g^{-1}$, and ${\cal T}_e$ is a closed two-form. Its two rows are particularly simple. If $s_i A_i$ are the rows of $F(z)\dd c$ with $c=(T,\phi,\psi)^t$, put $N=\diag(s_i)F'-F$. Since $F$ is affine, $N$ depends only on $x$. For now take distinct shifts and let $L$ be diagonal with $L_{ii}=1/\prod_{j\ne i}(q_i-q_j)$. Then
\begin{equation}
 {\cal T}_e=\dd x\wedge e^t LF\,\dd c+
             \dd z\wedge e^t LN\,\dd c .
 \label{eq:form}
\end{equation}
Closure follows from $\partial_x N=\partial_z F$. Conversely, a scalar gradient enters the vector row. The gravitational row corrects for the variation of the metric used in the contraction. This extends the role of antisymmetric tensors in the charged geometry~\cite{KubiznakKunduriYasui} to a symmetry that exchanges field species.

The operators given in Secs.~S1 and S2 of the Supplemental Material~\cite{SupplementalMaterial} obey
\begin{align}
 E\K_e&=\K_e^\dagger E,\qquad \K_e\G=\G C_e ,\label{eq:intertwine}\\
 [\K_e,\K_f]&=B_{ef}E+\G T_{ef} .\label{eq:commute}
\end{align}
The dagger denotes the formal adjoint before Fourier reduction. The first line ensures that each symmetry acts on physical solutions independently of their gauge representative. The second makes the induced maps commute on $\ker E/\im\G$. Moreover, after lower-order terms are subtracted, their squares give the same operator $\mathbb C$ on this quotient. Writing $k_e$ and $\mathfrak c$ for the joint eigenvalues of $\K_e$ and $\mathbb C$ gives
\begin{equation}
 \frac{(k_e+t_e)^2+d_e}{\rho_e}
 =\mathfrak c+n_e+\sum_{f\ne e}q_{i(e,f)}(k_e+k_f).
 \label{eq:square}
\end{equation}
Here $i(e,f)$ is the one slot of agreement. The shifts $t_e,n_e$ and scale $\rho_e$ depend only on the background. The quadratic form $d_e$ contains the Fourier weights (Sec.~S2). On a light ray the common principal symbol gives the separation constant up to a sign and a quadratic function of the conserved cyclic momenta.

Fix the eigenvalue of one generator $\K_0$. Eliminating $\mathfrak c$ leaves three equations whose leading terms are three separate squares. The eight square-free monomials form a basis for the resulting algebra. To determine which labels occur in the fields, we count initial data. Impose the first label up to gauge, $(\K_0-\lambda)\Psi=\G a_0$. The Taylor coefficients through degree two of the fields and the eight compensators give $6(32+8)=240$ numbers. The field equations at the point and the label equation through degree one impose $32+3(32)$ conditions. At an ordinary point these rows are independent, and the gauge parameters through degree three remove $10(8)$ more columns. This leaves 32 data. The symbol of the first label is invertible on both physical null directions of the base, so the higher coefficients are fixed modulo gauge. The compatibility conditions follow from Eq.~\eqref{eq:intertwine} and the gauge identities. For generic weights a second generator distinguishes eight joint branches, each with four independent initial values (Sec.~S3).

\lead{Sec:Reconstruct}{Reconstruction and completeness.}
Four initial values alone do not imply separation. We first need a quantity that detects a physical wave independently of coordinates. For distinct shifts take
\begin{equation}
 \chi=\sum_{\rm cyc}(q_j-q_k)s_i u_i .
 \label{eq:probe}
\end{equation}
An infinitesimal change of coordinates shifts $u_i$ by $\delta t\,\partial_t\log\X_i$. Multiplication by $s_i$ makes this an affine function of $q_i$, which the cyclic difference annihilates.

On one joint branch let $w(x,z)$ be the row giving $\chi$ from four initial numbers. Stack this row with its first three latitude derivatives at $z=z_*$. Normalize the stack by left multiplication by its inverse at $x=x_*$ and call the result $F_x(x)$. Interchange the coordinates to obtain $F_z(z)$. The derivatives allow the same scalar to distinguish four solutions on a single radial line.

The decisive step is to show that $w F_x^{-1}$ is independent of $x$. Continue in complex $x$, first at positive $h$ and generic Fourier weights. The apparent singularities $s_i=0$ move with latitude. A local lift along the $i$th gauge circle makes the metric regular there. On reducing back to five dimensions, the possible scalar pole cancels in Eq.~\eqref{eq:probe}. This leaves only the roots of $D$ and infinity.

At each simple root the two characteristic powers are fixed by the shrinking Killing direction and are independent of latitude. They occur with opposite exponents, twice each. At infinity the rows grow at most logarithmically. After factoring out the local monodromy the stack is holomorphic at each puncture. Its determinant is single valued, extends to the sphere, and equals one at $x_*$. It is therefore one everywhere. The same local factors cancel in $w F_x^{-1}$, leaving a holomorphic row on the sphere. This proves the desired independence. Applying the argument in latitude gives $w=w_* F_x F_z=w_* F_z F_x$.

Why does each equation have just two components? A one-dimensional invariant factor of either monodromy representation would require a signed sum of three independent root exponents to be an integer. Generic Fourier weights exclude this possibility. The angular action commutes with the radial one, so it acts on the space of copies of a simple radial factor. Both spaces have dimension at least two. Together they must fit into four dimensions, forcing the product $2\times2$. The logarithmic derivatives of the two fundamental matrices have only simple poles. We obtain
\begin{align}
 D r'&=R(x)r,\qquad Y f'=S_z(z)f,\label{eq:lines}\\
 v&=\sum_{\alpha,\beta=1}^2 c_{\alpha\beta}\,
                 r_\alpha(x)\otimes f_\beta(z).
 \label{eq:tensor}
\end{align}
Here $r_\alpha$ and $f_\beta$ are columns of fundamental matrices. The numerators are traceless matrix polynomials of degree at most two. They can be computed before solving either equation. For example the radial numerator before the tensor basis change starts with $D(x_*)F_x'(x_*)$. The recurrence in Sec.~S3 gives every coefficient from Taylor data through degree six. A single product would force the coefficient matrix $c_{\alpha\beta}$ to have rank at most one and discard solutions.

For the inverse, put $A_x=(R/D)\otimes I$, $A_z=I\otimes(S_z/Y)$ and write $\chi=l v$ with constant $l$ in this basis. Then
\begin{equation}
 b=\begin{pmatrix}\chi\\\chi_x\\\chi_z\\\chi_{xz}\end{pmatrix}
 =\begin{pmatrix}l\\lA_x\\lA_z\\lA_xA_z\end{pmatrix}v
 \equiv W_b v .
 \label{eq:inverse}
\end{equation}
In the opposite direction, evaluate the four rows on the physical Taylor data after applying powers zero through seven of a second generator $\K_1$. Call the resulting square matrix $O$. Let $N_0$ lift the 32 data to field and compensator jets. Let $P_0$ read the fields in a smooth local gauge. On $\K_1=\lambda_j$ the reconstruction is
\begin{equation}
 {\cal R}v=P_0 N_0 O^{-1}
 \left[(1,\lambda_j,\ldots,\lambda_j^7)^t\otimes W_bv\right].
 \label{eq:recon}
\end{equation}
The inverse ${\cal T}_{\rm ext}\Psi=W_b^{-1}b$ acts on the projected branch. On the separated and physical solution spaces, respectively, the maps obey ${\cal T}_{\rm ext}{\cal R}=I$ and ${\cal R}{\cal T}_{\rm ext}\Psi=\Psi$ modulo gauge. The gauge choice in $P_0$ must itself be differentiated. This ensures that the fields at neighboring points belong to a single solution, a central issue in reconstruction~\cite{Chrzanowski,WaldAdjoint,HollandsToomani}.

Equations~\eqref{eq:inverse} and \eqref{eq:recon} use nonsingular minors. At a spectral collision we continue the entire cluster in a regular basis. Parameter derivatives of the line equations give triangular systems for the generalized eigenvectors. Section~S3 explains how to retain the finite part even when individual projectors diverge. A regular quadratic label survives the zero-gauging and equal-charge limits (Sec.~S4). For three equal aligned charges the vector parallel to the charge couples to the metric. Each of the other two vectors couples to one scalar. The split is $8+4+4$. Keeping just the first block gives all eight polarizations of minimal supergravity~\cite{CCLP} in either asymptotic geometry.

For the boundary problems take a regular nonextremal exterior with $a^2\ne b^2$. At both axes and the future horizon we require smoothness in regular frames. The outer end determines which data we can prescribe. Equal rotation magnitudes admit a separate harmonic reduction (Sec.~S4).

For asymptotically flat solutions take $h=0$, $|a|+|b|<\sqrt\mu$ and finite real boosts. At $\omega>0$ prescribe any square-integrable incident profile on $S^3$ in the sixteen physical components. The squared norm at each direction is $\tr H^\dagger H/2+\sum_i(|v_i|^2+|u_i|^2)$ for the transverse traceless graviton, transverse vectors, and constrained scalars, respectively. A commuting angular family supplies an orthonormal basis. For each basis element we need a future-regular wave with nonzero incident amplitude. Flux conservation alone would leave a loophole when rotational energy can flow out of the hole. Continuing the radial pair about the outer root gives the reflected fraction of the incident energy
\begin{equation}
 |\rho|^2=\frac{E_R^{-1}-d_0}{E_R-d_0},\qquad
 E_R=e^{2\pi\eta_R}>0,\qquad d_0\le0 .
 \label{eq:reflection}
\end{equation}
Here $2\kappa\eta_R=\omega-m\Omega_{H,1}-n\Omega_{H,2}$, with $\kappa$ the surface gravity and $\Omega_{H,i}$ the horizon angular velocities. The number $d_0$ is the outgoing diagonal entry of the radial monodromy in a unit-flux basis. Its sign excludes a purely outgoing future-regular column, even in the superradiant range. The reflected flux exceeds the incident flux for $\eta_R<0$ and equals it at synchrony.

A single-channel bound can grow with $m,n$. To sum the channels, we first estimate the interior field by both radiation traces together (Sec.~S5). On this space of trace pairs the difference between the outgoing wave and the free propagation of the incident wave is compact. Unitarity of free propagation then forces $|\rho_j|\to1$ along an orthonormal sequence of channels. The resulting bound gives convergence up to the future horizon. A separate flux pairing proves uniqueness even among solutions outside the modal construction.

For $h>0$ we prescribe smooth boundary metric and vector sources modulo boundary gauge transformations and Weyl rescaling, together with the two logarithmic scalar sources. At a regular frequency the expansion converges when nearby angular eigenvalues are grouped into spectral clusters. At a pole the source must annihilate the adjoint kernel, and the solution is determined up to a homogeneous mode. These statements concern the fixed-frequency boundary problem of Sec.~S6. Homogeneous solutions locate quasinormal frequencies, as in recent work on Kerr--Newman~\cite{DestounisCardosoHintz}. A time-domain expansion requires further estimates~\cite{Warnick}. In separate work we ask whether the boundary response at real frequencies can predict the onset of superradiant instability~\cite{ZhouResponse}.

\lead{Sec:Count}{Which polarizations separate?}
We can now change the theory without moving the horizon. In five-dimensional supergravity a cubic polynomial specifies the scalar geometry, vector kinetic terms, and Chern--Simons couplings~\cite{GSTGeometry,GSTGauging,CeresoleDallAgata}. Add $r$ vector multiplets to a consistent STU truncation. Their scalar coordinates $U$ enter the cubic as
\begin{equation}
 {\cal N}=X_1X_2X_3-\tfrac12\sum_i X_i U^tP_iU+O(U^3).
 \label{eq:weights}
\end{equation}
Here ${\cal N}=1$, $X_i=\X_i$ on the solution, and we normalize the vacuum kinetic matrix so that the real symmetric matrices $P_i$ sum to $I_r$. The transverse fields vanish on the background, so the terms cubic in $U$ drop out of the linearized equations. The original sixteen polarizations remain a closed sector on the same black hole. The extra waves measure the matrix $J(t)=\sum_i P_i/s_i$ through their kinetic coefficient $\Omega J$.

To count polarizations we must specify what counts as separation. Each mode is a bounded sum of radial and angular products. Its reconstruction coefficients are algebraic of bounded degree over a fixed list of meromorphic functions. The bounds are uniform in the mode. We impose the continuation and pole conditions of Sec.~S7. Sums over modes may be infinite. At a generic Fourier weight a physical polarization supplies $2M+1$ independent Taylor data through order $M$, corresponding to the value and normal derivative on a curve. We count the leading growth of the span of separated solutions in these units. A finite number of exceptional modes contributes zero. With the theory fixed, one can also ask which black hole exteriors admit a positive count~\cite{ZhouGeometry}.

For the AdS family with distinct shifts we obtain the following count in the analytic class of Sec.~S7, with continuation along the two paths described there. The weights need not commute.
\begin{align}
 V_i&=\bigcap_j\ker(P_j-\delta_{ij}I_r),\nonumber\\
 n_{\rm sep}&=16+4\sum_i\dim V_i .
 \label{eq:count}
\end{align}
Each direction in $V_i$ couples to just one of the three background species. It supplies three separable vector polarizations and one separable scalar polarization. If the weights commute, simultaneous diagonalization reduces the remaining problem to one species at a time. A loop around a simple zero of a mixed kinetic coefficient multiplies a polarization amplitude by a factor that varies with the direction of the ray. An algebraic coefficient can only permute a finite set of sheets there (End Matter).

For noncommuting weights a wave could in principle avoid the loss by rotating from one species into another. We therefore compare a loop around the finite singularities with the same loop performed after transport through a common radial and angular period. Transport the result back to the original point. A separated wave must survive both continuations in the same space of polarizations. Varying the period and shrinking the loop gives two matrix conditions on a single species vector. Section~S7 shows that their only solutions lie in the pure spaces $V_i$. Thus full separation requires precisely that the $P_i$ be complementary orthogonal projections. For coincident shifts the actual signed fluxes must also be compared before merging weights.

The effect is already visible with one extra multiplet. Choose weights $(1-\eta,\eta,0)$. There are twenty propagating polarizations throughout $0\le\eta\le1$. All twenty separate at either endpoint. For $q_1<q_2<q_3$ only sixteen separate in this class when $0<\eta<1$. If the first two shifts and their fluxes coincide, all twenty separate throughout. For $q_1<q_2<q_3$ we can detect the difference with a single smooth scalar source on the AdS boundary (Sec.~S8). For any $0<\eta<1$ it drives positive flux into the hole at every positive real frequency. Even an infinite superposition of modes from a fixed scheme in the stated class fails to reproduce that response.

\par\phantomsection\label{Sec:Close}%
Separability of geodesics under sphere reductions can be tested on the metric~\cite{PilchWalkerWarner}. For coupled waves we find an additional test in the cubic that specifies the matter couplings. It distinguishes theories with identical light rays and different sets of separable polarizations. Can the same criterion be expressed directly in the scalar geometry without choosing three distinguished gauge fields?

\begin{acknowledgments}
\emph{Use of AI.}---The author used \mbox{ChatGPT} and Codex (OpenAI) throughout this study. These tools helped develop and check the derivations and proofs, wrote and ran verification code, and assisted with data analysis and the literature review. The author also used these tools to draft and revise the Letter and Supplemental Material. The author takes full responsibility for the work.
\end{acknowledgments}

\par\emph{Data availability.}---The ancillary files in \texttt{SUGRA5D} contain the field operators, exact input data, reconstruction routines, and verification scripts. Section~S3 of the Supplemental Material gives a worked example.

\nocite{DavisMulti,FrolovKubiznak,LuninMaxwell,KrtousMaxwell,ChowSymmetries,ChowLift,
  HouriTorsion,FluxSymmetry,WuDirac,WuDiracErr,WuCharged,CayusoTorsion,
  Michishita,AksteinerBackdahl,EqualSpinKY,Balser,PutSinger,Kato,
  CLPThree,CCLPTwo,CCLPThree,EzrouraLarsen,MyersPerry,GLPP,
  ChenLuPope,KunduriLuciettiReall,MurataSoda,MurataStability,KIStatic,KodamaIshibashiCharged,
  JansenScalar,CveticLarsen,CveticMode,CveticLiaoStetsko,Whiting1989,AnderssonReal,
  DafermosKerr,XuSangDai,GuoRigidity,GrayKubiznak,MeiDirect,MeiKerr,
  FurugoriYoshida,LindblomHarmonics,SergyeyevKrtous,MorreyNirenberg,HollandsWald,KeirEnergy,
  CastroMonodromy,LeeWald,IyerWald,GodazgarReall,AgmonHormander,HartmanWilcox,
  BFStability,IshibashiWald,MarolfRoss,deHaro,BianchiRenorm,Gannot,
  GannotBessel,Vasy,GohbergSigal,GreenAdS,deWitVanProeyen}
\bibliography{references}

\clearpage
\section*{End Matter}
\lead{EM:Mixed}{The mixed multiplet.}
Take $q_1<q_2<q_3$ and a single transverse scalar $U$ with vector $B$ and vanishing transverse gauging. Use
\begin{align}
 {\cal N}_\eta&=X_1X_2X_3-\tfrac12[(1-\eta)X_1+\eta X_2]U^2,\nonumber\\
 J_\eta(t)&=\frac{1-\eta}{t+q_1}+\frac{\eta}{t+q_2}.
 \label{eq:kinetic}
\end{align}
At $U=B=0$ the scalar and vector equations of the new multiplet vanish. Indeed $\partial_U{\cal N}=0$ and all cubic coefficients with one transverse index and two longitudinal indices vanish. The second variation gives $\Omega J_\eta$, positive throughout the exterior. For $c_\eta=(1-\eta)q_2+\eta q_1$ one has
\begin{equation}
 (J_\eta^{-1})''=-\frac{2\eta(1-\eta)(q_1-q_2)^2}{(t+c_\eta)^3}.
\end{equation}
The pole locates a useful test of separation. Its physical content comes from following the four amplitudes around it.

Take $0<\eta<1$ and $t_*=-c_\eta$. This lies on the analytic continuation, away from the real exterior. Put $j=J_\eta'(t_*)$, $G=g^{-1}$, ${\cal U}=[(1-\eta)\F_1+\eta\F_2]/j$ and $\F_i=\dd A_i$. For a null covector $k$ use $\dot x,\dot z$ from the Hamiltonian $k^tGk/2$ and $\delta=\dot x+\dot z\ne0$. Remove the common spreading of the ray bundle. The derivative of the kinetic coefficient gives a residue $I_4/2$. Scalar--vector conversion and the Chern--Simons rotation together add a skew matrix $T/\delta$. In a three-dimensional screen twice $T$ sends a scalar and vector $(s,v)$ to $(-w\cdot v,sw+w\times v)$, where $w$ is the screen contraction of ${\cal U}$ with $Gk$ divided by $\Omega^{3/2}$. Squaring gives $4T^2=-w^2I_4$. Each exponent
\begin{equation}
 \mu_\pm=\tfrac12\left(1\pm\sqrt{-w^2}/\delta\right)
 \label{eq:expo}
\end{equation}
occurs twice. At fixed cyclic momentum the ratio $w^2/\delta^2$ varies with the base direction. Otherwise matching the quadratic forms on the null cone would force a polynomial in $z$ to vanish on $x+z=t_*$. Its linear coefficient is $-2\Omega^3/j$ (Sec.~S8).

A small loop about a general point of this oblique line meets no singularity of either ordinary equation. An algebraic multiplier returns after finitely many circuits. The two physical continuation factors $\exp(-2\pi\ii\mu_\pm)$ vary continuously with direction. Generically neither returns after any finite number of circuits. Section~S7 shows why positive growth of separated data would require a family of precisely these directions. The four additional waves remain regular on the physical exterior, yet their polarizations prevent separation.
\end{document}


\title{Supplemental Material for\\\papertitle}
\author{Ye Zhou (\begin{CJK*}{UTF8}{gbsn}周烨\end{CJK*})\,\orcidlink{0009-0004-7050-7736}}
\affiliation{Institute of Systems and Physical Biology, Shenzhen Bay Laboratory, Shenzhen 518055, China}
\maketitle
\lefthyphenmin=3\relax
\righthyphenmin=3\relax

We first construct a local solution modulo diffeomorphisms and Maxwell gauge transformations (Secs.~S1--S4). The asymptotically flat and AdS problems require different choices of data at the outer end (Secs.~S5 and S6). We then keep the background fixed and change the transverse matter couplings. Section~S7 counts the local data that can be separated, and Sec.~S8 tests that count on a single boundary drive. The accompanying programs are organized by these section numbers.

\section{Backgrounds and field equations}\label{SM:Fields}

We work on the branch of five-dimensional Abelian supergravity with two derivatives, three vector potentials $A_i$ and positive scalars $\X_i$ satisfying $\prod_i\X_i=1$. We use mostly positive signature, $16\pi G_5=1$, $h=g_{\rm gauge}^2$ and $C_{ijk}=|\epsilon_{ijk}|$. Our normalization of the equal Fayet--Iliopoulos couplings gives
\begin{equation}
 I=\int\left[\widehat R-\tfrac12\sum_i(\dd\log\X_i)^2-\tfrac14\sum_i\X_i^{-2}\F_i^2+4h\sum_i\X_i^{-1}\right]\dd{\rm vol}_{\widehat g}
 -\tfrac16\sum_{ijk} C_{ijk}\int A_i\wedge\F_j\wedge\F_k,\qquad \F_i=\dd A_i .
 \label{a:action}
\end{equation}
The sign of the last term goes with the orientation below. A simultaneous change of sign of two potentials preserves the theory. Reversing just one of the three electric charges need not preserve even its linearized equations.

\lead{Two matrices for the rotating solution}
We give the parameter dictionary because a sign lost in going from a charge to its square affects the answer in Sec.~\ref{SM:Matter}. Use $c=(T,\phi,\psi)^t$, where $T$ is nonrotating at infinity and the angles have period $2\pi$. Take $\mu>0$, $\sigma_i=\sinh\delta_i$, $q_i=\mu\sigma_i^2$, $a^2>b^2$, $A=1-ha^2>0$, $B=1-hb^2>0$, $y=\sin^2\theta$ and $z=a^2(1-y)+b^2y$. The radial coordinate $x$ is a squared radius. Set
\begin{align}
 t&=x+z,\quad Q=\diag(q_i),\quad S=tI+Q=\diag(s_i),\quad P=\det S,\quad \Omega=P^{1/3},\nonumber\\
 \lambda_i&=\prod_{j\ne i}(q_i-q_j),\quad \Lambda=\diag(\lambda_i),\quad L=\Lambda^{-1},\quad V=\prod_{i<j}(q_j-q_i).
\end{align}
Initially the shifts are distinct. Write $u=((1-hz)/(AB),y/A,(1-y)/B)$, $w=(1,-a,-b)$, $b_0=(-abh,b,a)$ and $f_{im}=\sqrt{1+\sigma_i^2(1,ha^2,hb^2)_m}$. If $j,k$ are the other species and $n,l$ the other slots, define, without summation,
\begin{align}
 k_{im}&=w_m\sigma_i f_{im}f_{jn}f_{jl}f_{kn}f_{kl}+(b_0)_m\sigma_j\sigma_k f_{jm}f_{km}f_{in}f_{il},\\
 F&=\mu k\diag(u)=F_0+zJ,\qquad N=SJ-F=(xI+Q)J-F_0,\qquad \nu=\frac{V}{AB(a^2-b^2)}.
\end{align}
In this notation Wu's solution~\cite{WuSTU} and its ungauged limit~\cite{CveticYoum} read
\begin{align}
 \widehat g&=\Omega g,\quad
 g=\dd c^t F^t L S^{-1}N\,\dd c+\frac{\dd x^2}{4D}+\frac{\dd z^2}{4Y},\qquad
 A_i=(S^{-1}F\,\dd c)_i,\quad \X_i=\Omega/s_i,\label{a:bg}\\
 D&=\det N/\nu,\qquad Y=\det F/\nu=(a^2-b^2)^2y(1-y)(1-hz).
\end{align}
Here $F$ is a matrix of potential numerators. We reserve $\F_i$ for field strengths. For a check, expand the two products of $k$ using $f_{im}^2$ to obtain $\mu^2 k^t Lk=\diag(AB,-A(a^2-b^2),B(a^2-b^2))$ and $\det J=h\nu$. Thus $F^tLJ=\diag(-hu_1,u_2,u_3)$ with slots numbered from one. Subtracting $F^tLS^{-1}F$ gives the symmetric cyclic block in Eq.~\eqref{a:bg}. Its determinant is $-\nu^2 DY/(V^2P)$. We fix the orientation by the covariant volume form. In the coordinate order $(T,\phi,\psi,x,z)$, with $[12345]=1$, the conventions are
\begin{equation}
 \varepsilon_{abcde}=\frac{\Omega}{4\beta}[abcde],\qquad
 \varepsilon^{abcde}=-\frac{4\beta}{\Omega}[abcde],\qquad
 \sqrt{-\det\widehat g}=\frac{\Omega}{4|\beta|},\qquad
 \beta=-V/\nu .
 \label{a:vol}
\end{equation}
The minus sign on raising all five indices comes from the one timelike direction. In contrast, the coefficient of a coordinate five-form relative to the oriented volume is $4\beta/\Omega$. This latter factor enters the variation of the Chern--Simons term. In the $\eta$ coordinates below it uses $\beta_\eta=\beta\det J=-hV$. These identities also give a regular prescription at $h=0$, where $J$ loses a column.

For $h>0$ set $\dd\eta=J\dd c$, $M=F_0J^{-1}$, $W=zI+M$, $X=xI+Q-M$. Then $M\Lambda=\Lambda M^t$, $F=WJ$, $N=XJ$, $D=h\det X$, $Y=h\det W$. The inverse cyclic block in $\eta$ is $(X^{-1}+W^{-1})\Lambda$. For example, a null covector with cyclic part $\pi$ obeys
\begin{equation}
 4D k_x^2+\pi^t X^{-1}\Lambda\pi=-4Y k_z^2-\pi^t W^{-1}\Lambda\pi .
 \label{a:carter}
\end{equation}
The cancellation of $\Omega$ in the scalar wave density explains the corresponding probe separation~\cite{DavisMulti,BirkandanWu,ChowSTU}. In the field equations derivatives also hit the tensor basis and the background flux. We keep those terms below.

\lead{Physical domain}
The local calculation uses $PDY\ne0$. The exterior problem uses $s_i>0$, $D>0$ above its largest simple root $x_+$, $0<y<1$, smooth axes, spacelike $T$ slices and positive surface gravity. In the $\eta$ chart let $v$ span $\ker X(x_+)$, normalized to unit $T$ component in the $c$ chart. Since $W S^{-1}X=X-XS^{-1}X$, $g(v,v)=(x-x_+)v^tLv+O((x-x_+)^2)$ and $A_i(v)=v_i$ on the horizon. It follows that $\kappa^2=-D'(x_+)v^tLv$. Replacing $\dd\eta$ by $\dd\eta_{\rm in}-v\,\dd\log(x-x_+)/(2\kappa)$ and adding $v_i\,\dd\log(x-x_+)/(2\kappa)$ to the potentials removes the poles. The same construction in $c$ uses the horizon value of each potential. This chart keeps the axes regular. Throughout, the cyclic derivative column in $c$ is $p=(-\ii\omega,\ii m,\ii n)^t$ and in $\eta$ it is $J^{-t}p$.

\lead{The physical quotient}
Write $\Psi=(H,b_i,u_i)=(\Omega^{-1}\delta\widehat g,\delta A_i,\delta\log\X_i)$, now using $u_i$ only for perturbations. We store the upper triangle of $H$, three five-component columns and the first two scalars, with $u_3=-u_1-u_2$. The gauge map is
\begin{equation}
 \G(\xi,\gamma)=\left(\Omega^{-1}{\cal L}_\xi\widehat g,\ \iota_\xi\F_i+\dd\gamma_i,\ \iota_\xi k_i\right),\qquad k_i=\dd\log\X_i .
\end{equation}
The shift of the Maxwell gauge parameter absorbs $\dd(\iota_\xi A_i)$. Write $G=g^{-1}$, $H_g=HG$, $\tau=\tr(GH)/2$, $F_i=s_i\F_i$, $L_i=s_i\dd b_i-u_i F_i$, $T_i=F_iGF_i^t$, $f_i=F_i^\sharp:F_i$ and $f_i'=2(F_i^\sharp:L_i-T_i:GHG)$. A sharp raises both indices with $G$, and the colon contracts all ordered indices. Write $[B]_- = B-B^t$, $\sym B=B+B^t$. With this convention the Euler derivative of the quadratic action multiplied by $4|\beta|$ has the following components.
\begin{align}
 R_*={}&\delta\widehat{\rm Ric}-\tfrac12\sum_i\left\{\sym(k_i\,\dd u_i^t)+
 \frac{\sym(L_iGF_i^t)-F_iGHGF_i^t-(H f_i+g f'_i)/6}{P}\right\}
 +\frac{4h}3\sum_i s_i(H-g u_i),\nonumber\\
 E_H={}&G[g\,\tr(GR_*)/2-R_*]G,\qquad
 E_{u_i}=\partial\cdot[G\dd u_i+(\tau G-GHG)k_i]+(f'_i+\tau f_i)/(2P)-4hs_i(\tau-u_i),\label{a:hess}\\
 E_{b_i}^{\,b}={}&\partial_a\left\{\frac{s_i}{P}\big[G(L_i+(\tau-u_i)F_i-[H_gF_i]_-)G\big]^{ab}\right\}
 -\beta\sum_{jk}C_{ijk}[bcdef](\dd b_j)_{cd}\F_{k,ef}.\nonumber
\end{align}
For $\delta\widehat{\rm Ric}$ use $\delta\Gamma^c_{ab}=\widehat g^{cd}(\widehat\nabla_a(\Omega H)_{bd}+\widehat\nabla_b(\Omega H)_{ad}-\widehat\nabla_d(\Omega H)_{ab})/2$ and take $\widehat\nabla_c\delta\Gamma^c_{ab}-\widehat\nabla_b\delta\Gamma^c_{ac}$. In the Maxwell row $\tau$ varies the density, while the antisymmetrized term varies the two inverse metrics. In form notation the Maxwell equation is
\begin{equation}
 \dd(\X_i^{-2}*_{5}\F_i)+\tfrac12\sum_{jk}C_{ijk}\F_j\wedge\F_k=0 .
\end{equation}
Varying both field strengths in the second term and using the oriented volume in Eq.~\eqref{a:vol} gives the last term of the Maxwell row. Double the off-diagonal metric outputs and subtract the third scalar output from each of the first two. With these dual coordinates $E=E^\dagger$ and $E\G=0$. The formal adjoint integrates by parts before Fourier reduction and pairs $p$ with $-p$. The Hermitian flux pairing for real frequencies in Sec.~S5 also involves complex conjugation.

\section{Hidden symmetries}\label{SM:Symmetry}

\lead{The four lifts}
A principal tensor controls geodesics in rotating vacuum solutions~\cite{FrolovKubiznak} and underlies the separation of Maxwell fields~\cite{LuninMaxwell,KrtousMaxwell}. In charged solutions one can study lifts of the Killing tensors~\cite{ChowSymmetries,ChowLift} or incorporate flux through torsion~\cite{HouriTorsion,FluxSymmetry}. The latter construction has applications to spinors~\cite{WuDirac,WuDiracErr,WuCharged} and vectors~\cite{CayusoTorsion}. Our task is to act on the perturbation of the metric and on the fields that source it in the same operation. The derivative terms resemble rotation on a three-dimensional transverse space. The algebraic terms compensate for the variation of this space and for exchange of amplitude between species.

Order the sign columns $e$ as $(+--),(-+-),(--+),(+++)$, numbered from zero. With $B_0=\ad J/\nu$, put
\begin{align}
 R&=B_0e,\quad {\cal T}=\dd x\wedge e^t LF\,\dd c+\dd z\wedge e^t LN\,\dd c,\qquad
 l_i=e_i(FR)_i,\quad h_i=l_i/s_i,\quad c_{ij}=\frac{l_j-l_i}{q_i-q_j} .\label{a:T}
\end{align}
Since $F_z=N_x=J$ and $JB_0=hI$, the form is closed and $l_i'=h$ under $z$ differentiation. Hence $c_{ij}$ is constant. Extend $R$ by zero in $x,z$ and put $r=gR$. Let $\Pi$ subtract the species mean. The following intermediate tensors specify all coefficients of $\K_e$:
\begin{align}
 Z&={\cal T}/4,\quad d_i=-e_i{\cal T}/2,\quad M_0=\sum_i d_iGF_i,\quad
 Z_0=(M_0/3+M_0^t/6-g\,\tr(GM_0)/12)G/P,\nonumber\\
 {\cal Q}_d(B)_a&=\beta g_{ai}[ijklm]d_{lm}B_{jk},\quad
 D_{abc}=\Omega^{-1}\widehat\nabla_a(\Omega H)_{bc},\quad
 J'_{ab}={\cal Q}_Z([D_{\cdot b\cdot}]_-)_a,\nonumber\\
 m_i&=L_i-[H_gF_i]_- /2,\qquad v_i=d_i^\sharp:m_i/P .
\end{align}
The outputs $(H',b',u')=\K_e\Psi$ are
\begin{align}
 H'={}&\sym J'+\tfrac12\sym(Z_0H)+\sum_i\left[\frac{\sym(d_iGm_i)}{2P}
 +\frac{gv_i}{6}-\frac{h_iH}{3}-\frac{2g h_i u_i}{3}+e_i\sym(r b_i^t)\right],\nonumber\\
 u'_i={}&[\Pi(-v/2+2(h_j u_j)_j)]_i+\sum_{j\ne i}c_{ij}(u_i-u_j),\label{a:K}\\
 b'_{i,a}={}&\frac1{s_i}\left\{{\cal Q}_Z(m_i)_a+\tfrac12\sum_{jk}C_{ijk}{\cal Q}_{d_j}(m_k)_a
 -(d_iG\dd u_i)_a+\tfrac12(d_i^\sharp)^{cl}D_{cla}\right.\nonumber\\
 &\left.\hspace{8mm}+\tfrac18\left[H_g\left(\sum_{jk}C_{ijk}{\cal Q}_{d_j}(F_k)-d_iG k_i\right)\right]_a
 +\tfrac12(d_iGH_g k_i)_a\right\}\nonumber\\
 &+e_i\left[\tfrac14(\tr S-s_i)HR+
 r\left((2s_i-\tr S-P/s_i^2)u_i-\sum_j s_j u_j\right)\right]_a
 +\sum_j e_i e_j h_i b_{j,a}+\sum_{j\ne i}c_{ij}(b_{i,a}+e_i e_j b_{j,a}).\nonumber
\end{align}
For example, the derivative of $u_i$ in the potential is paired with the curl of $b_i$ in the scalar. The $H_gF_i$ term in $m_i$ corrects this pairing for the moving metric. Dropping the variation of the star in Eq.~\eqref{a:hess} would leave no such pairing.

\lead{Algebra on the quotient}
To define the separation constant choose an ordinary $z_*$, put $F_*=F(z_*)$, $a_*=F_*^{-t}p$ and $b_e=Le$. Set
\begin{align}
 \rho_e&=e^tLF_0B_0e,\quad t_e=e^tLQF_0B_0e,\quad n_e=e^tLQF_0B_0Qe,\nonumber\\
 d_e&=-(a_*\times b_e)^t(\ad\Lambda)J(\ad F_*)(a_*\times b_e)/\nu,\nonumber\\
 {\mathbb C}_e&=\frac{(\K_e+t_e)^2+d_e}{\rho_e}-n_e-
 \sum_{f\ne e}q_{i(e,f)}(\K_e+\K_f),\label{a:sq}
\end{align}
where $i(e,f)$ is the unique slot with the same sign. Use the cross-multiplied form when a $\rho_e$ vanishes. To see why the subtraction is regular, define $Z_*=F_*B_0\Lambda$. This is symmetric. Expanding a two-by-two Gram determinant gives
\begin{equation}
 (p^tR)^2-\rho_e a_*^t Z_*a_*=
 -(a_*\times b_e)^t(\ad Z_*)(a_*\times b_e)=h d_e .
\end{equation}
Here $\ad B_0=hJ/\nu$. Subtracting the common cyclic square before taking $h\to0$ avoids a spurious singularity. A change of $z_*$ shifts all four expressions by the same cyclic operator.

The differential identities used in the reduction are
\begin{equation}
 E\K_e=\K_e^\dagger E,\qquad \K_e\G=\G C_e,\qquad
 [\K_e,\K_f]\equiv0,\qquad {\mathbb C}_e-{\mathbb C}_f\equiv0 .
 \label{a:id}
\end{equation}
Here $U\equiv0$ means $U=B E+\G T$ with $B$ algebraic and $T$ of order at most one. In particular, the last two statements only imply equality of the induced maps on solutions modulo gauge. This distinction also occurs in vacuum symmetry and adjoint constructions~\cite{Michishita,AksteinerBackdahl,EqualSpinKY}. Denote the common class by $\mathbb C$. Its symbol on the null cone is the negative radial separation constant with angular origin $z_*$. In particular $\sigma_2(\mathbb C)=-4D k_x^2 I$ on either pure base null direction. This follows by inserting $\partial\mapsto k$ in Eq.~\eqref{a:K} on trace-free transverse metric tensors, transverse vectors and scalars. The longitudinal parts are gradients. The two identities $\sum1/\lambda_i=\sum q_i/\lambda_i=0$ remove the terms containing $x+z$ from the square.

\lead{Coefficient verification}
We verify Eq.~\eqref{a:id} as a differential identity. There are two distinct calculations. The adjoint identity compares operators on all field columns. The commutators and differences of squares require elimination of the equations of motion and of the gauge image. For $h\ne0$ use the $\eta$ basis. In that basis take the six entries of $M\Lambda$ on and above the diagonal and the three $q_i$ as indeterminates. One may set $h=1$ by scaling $\eta$ by $\sqrt h$, the metric by $h$ and the potentials by $\sqrt h$. Equivalently work in the $c$ basis and carry $\beta$ through the calculation. Use $\partial_a G=-Gg_{,a}G$ and $\partial_a\log\Omega=\tr(S^{-1}S_{,a})/3$. The latter logarithmic derivative is the only conformal derivative required. For arrays $U=\sum U_\alpha\partial^\alpha$ retain the derivative index until all compositions are finished. The two reduction rules are
\begin{equation}
 (UV)_\gamma=\sum_{\substack{\alpha,\delta,\ j\le\alpha\\\alpha-j+\delta=\gamma}}
 \binom{\alpha}{j}U_\alpha\partial^jV_\delta,\qquad
 (U^\dagger)_\gamma=\sum_{\alpha\ge\gamma}(-1)^{|\alpha|}
 \binom{\alpha}{\gamma}\partial^{\alpha-\gamma}U_\alpha^t .
 \label{a:rec}
\end{equation}
Thus, for example, the scalar difference term in Eq.~\eqref{a:K} enters the second-order comparison even though it has no derivative. The factors $(s_i-s_j)c_{ij}$ in that comparison are replaced by $l_j-l_i$.

To perform the second calculation, extract the algebraic multiplier $B$ first. A derivative of this multiplier never enters $BE$, so the principal symbol determines its contribution at all orders. For each output and input slot of an order-two difference $U$, choose a coordinate covector $\dd x^a$ absent from both tensor slots. At most four indices are excluded. In an orthogonal frame the gauge symbol vanishes in that output. The transverse inverse of $E_2(k)$ acts on a metric dual $Y_0$ as $2(gY_0g-g\tr(gY_0)/3)/k^2$, on vector $i$ as $Pg/(s_i^2 k^2)$ and on the two scalar rows as $\left(\begin{smallmatrix}2&-1\\-1&2\end{smallmatrix}\right)/(3k^2)$. Restrict to the transverse indices and undo the off-diagonal doubling first. This determines the indicated entry of $B$. After assembling all entries subtract the full $BE$. Read the gradient parameters from the diagonal metric rows and one potential component per species, by exact polynomial division by $2k_a$ and $k_a$, respectively, lowering the displacement first. Subtract $\G T_1$, repeat for $T_0$, and retain the undivided rows as checks. The same two gradient steps give $C_e$ from $\K_e\G$.

More explicitly, denote the remainder of these steps by $\mathcal P$. With $e=(+++)$ and $f=(+--)$, the coefficient reductions, in descending derivative order, are
\begin{align}
 [E\K_e-(E\K_e)^\dagger]_{3,2,1,0}&=(0,0,0,0),&
 [\K_e\G-\G C_e]_{2,1,0}&=(0,0,0),\nonumber\\
 [\mathcal P([\K_e,\K_f])]_{2,1,0}&=(0,0,0),&
 [\mathcal P(\rho_e\rho_f({\mathbb C}_e-{\mathbb C}_f))]_{2,1,0}&=(0,0,0).
\end{align}
These reductions use $W+X=S$, $X_{,x}=W_{,z}=I$, $W_{,x}=X_{,z}=0$, $V^2=-\det\Lambda$ and the adjugate formula for each inverse. In this calculation the common term in $d_e/\rho_e$ cancels before applying $\mathcal P$. After clearing the denominators the checks are polynomial coefficient comparisons. One can loop over input slots separately, starting with a single unit column and retaining all 56 derivative monomials through order three. Even sign changes conjugate the potential columns, and simultaneous permutation of the species and cyclic $\eta$ coordinates gives every other pair. Multipliers in the commutator satisfy $B^t=-B$. Passing back to $c$ before setting $h=0$ proves the flat identities by continuity wherever the metric and the kinetic matrices are nonsingular. The transverse extraction only uses their inverses. No restriction to a set of sampled values of the Fourier parameters is involved.

\lead{Why the square test needs only one zeroth-order entry}
The direct calculation can be shortened without specializing any background parameters. Put $Z=\rho_e\rho_f(\mathbb C_e-\mathbb C_f)$ and write $Z=BE+\G T+A$ after the second- and first-order comparisons. The remainder $A$ is multiplication by a matrix. Since the cyclic derivatives commute with $E$ and occur quadratically in $d_e$, the intertwining identity gives $EZ=Z^\dagger E$. Thus
\begin{equation}
 EA-A^t E=E(B^t-B)E .
\end{equation}
The order-four symbol on the right must vanish. For each pair of slots use a nonnull coordinate direction absent from both slots in an orthogonal frame. The symbol of $E$ is invertible on the corresponding transverse block and has zero longitudinal rows and columns. Hence $B^t=B$ and $EA=A^tE$.

For nonnull $k$ the principal identity implies that $A$ preserves the gauge kernel of $E_2(k)$. For independent nonnull $k,l$ the gauge kernels intersect in the line spanned by the symmetric product $k\odot l$. Each such line is invariant. Varying $l$ at fixed $k$ and then interchanging $k,l$ shows that the metric columns act by a common scalar $a$. The vector parts of the images of the three gradients are parallel to $k$ and their scalar parts vanish. The principal identity removes the remaining off-diagonal blocks because the transverse kernels have zero intersection as $k$ varies. Consequently $A=\diag(aI_{15},m\otimes I_5,N)$, with $m$ and $N$ acting on vector and scalar species.

In the metric-to-vector block, first-order terms give $(m^t-aI)E_{1,bH}=0$. Derivatives of $A$ in the principal part cannot mix these blocks. Taking $H=g$ in the Maxwell row leaves $\tau F_i-[H_gF_i]_- = F_i/2$. The three field strengths are independent at an ordinary point, since their $x$ rows are the rows of $-S^{-2}W$ in the $\eta$ chart. Contraction with arbitrary covectors therefore gives $m=aI$. The vector-to-scalar first-order row pairs each independent curl with its background field strength and projects onto the two scalar differences. Its image spans the scalar dual, so $N=aI$ as well. It remains to test one diagonal entry. The reduced calculation uses the first independent scalar, component 30 with indexing from zero. The vanishing obtained on the ordinary chart extends by rationality. The option \texttt{--square --brute} in \texttt{src/algebra.py} retains every zeroth-order entry for a direct check.

\section{Separation and reconstruction}\label{SM:Separation}

\lead{Initial data at one fixed label}
Fix $p$ and a first label $\K_0=\lambda$. An equation for a class must allow a compensator $a$. In particular, solve
\begin{equation}
 E\Psi=0,\quad (\K_0-\lambda)\Psi=\G a,\qquad
 (\Psi,a)\sim(\Psi+\G\xi,a+(C_0-\lambda)\xi).
 \label{a:pair}
\end{equation}
The compensator records the gauge change made by the symmetry. Setting $a=0$ at the outset could discard an eigenvector of the induced map. Use Taylor coefficients in the two noncyclic variables, with factorials divided out. Form $C_j^{\rm jet}$ by retaining the two equations through orders $j-2$ and $j-1$ on pairs of order $j$. At $j=2$ there are 240 columns, 128 rows and 80 gauge columns from order three. On the ordinary chart the row rank is 128 and the gauge rank is 80. Thus 32 independent numbers remain. This is a dimension of initial data for the joint field and label equations. The underlying theory has sixteen radiative polarizations.

Here is why the finite count suffices. In a complex orthonormal base frame the degree-two principal equations make the cyclic metric and vector components and the scalars harmonic. The mixed metric and base vector curls are constant and homogeneous of degree one, hence zero. The two-dimensional Ricci tensor is pure trace. Taking the trace and using harmonicity forces the Hessian of the cyclic trace to vanish, and the base metric is a symmetric gradient. The quotient consists of the squares of the two null coordinates times transverse spaces of dimension $5+9+2$ each. On either space $\sigma_1(\K_0)^2=-4\rho_0 D k_x^2 I$. For $\rho_0\ne0$ the second equation removes both spaces. The only homogeneous kernel consists of the 32 cubic gauge directions.

At degree $j\ge3$ differentiate a kernel element in both directions. The two resulting gauge parameters are compatible since their cross difference is a homogeneous Killing parameter of degree at least two. Integration gives one parameter of degree $j+1$. There are thus $40(j+1)$ new columns, $32(2j-1)$ new rows and $8(j+2)$ null columns. To see that all lower data extend, denote the two residuals by $f,b$. They obey
\begin{equation}
 \G^\dagger f=0,\qquad E b-(\K_0^\dagger-\lambda)f=0 .
\end{equation}
They give $40(j-2)$ conditions with $8(j-3)$ overlaps. Indeed a polynomial null row of the principal matrix of $E$ is a gauge row over the fraction field. The diagonal and mixed equations determine its multiplier separately where $k_x$ or $k_z$ is invertible. The intersection of these localizations is the polynomial ring. Thus no denominator or additional identity enters the count. The $32j-56$ independent conditions exhaust the cokernel. In fact
\begin{equation}
 32(2j-1)-\big[40(j+1)-8(j+2)\big]=32j-56 .
\end{equation}
The compatibility equations vanish on the lower jet, so every such jet lifts. To obtain transport, take the first jet of a pair modulo the prolonged gauge image and differentiate a local set of independent rows. The second jet entering this derivative is unique up to the cubic gauge columns just identified. Their first-jet projections vanish. This defines a connection on the quotient. The common third-order lift makes its curvature zero, so ordinary initial data give actual analytic solutions.

\lead{Rank defects}
Write $T$ for the two rows in Eq.~\eqref{a:pair} with the compensator on the left. Bars denote adjoints taken before Fourier substitution. The next maps are
\begin{equation}
 D_1=\begin{pmatrix}\bar{\G}&0\\-(\bar{\K}_0-\lambda)& E\end{pmatrix},\qquad
 D_2=(\bar C_0-\lambda,\bar{\G}),\qquad D_1T=D_2D_1=0 .
\end{equation}
The row defect at order two equals the dimension of $\ker(C_{0,-p}-\lambda)$ on $\ker\G_{-p}$. To verify this, split the constant-rank third-degree symbol. Its 40 row relations are $D_1$. Extending arbitrary second jets on its image leaves only residuals proportional to $C_2^{\rm jet}$. Consequently $\partial_i C_2^{\rm jet}+C_2^{\rm jet}A_i=B_i C_2^{\rm jet}$ for analytic matrices $A_i,B_i$, so the defect is locally constant. A basis of relations $lT=0$ satisfies $\partial_i\circ l=\Gamma_i l+U_iD_1$. Cross differentiation and the polynomial argument above reduce the first-degree relations of $D_1$ to $D_2$. Thus $\Gamma$ is flat. In a parallel basis $\partial_x\circ U_z-\partial_z\circ U_x=R D_2$. Apply the two-variable transpose to 1. This gives precisely the stabilizer equations at $-p$. Conversely those equations express $R D_2$ as a divergence, by reading off its first derivatives. Integrating the resulting closed pair $U_iD_1$ gives $l$, uniquely by descending symbol order.

For distinct shifts and $p\ne0$, vanishing scalar variations require $\xi^x+\xi^z=0$. In the $\eta$ chart the cyclic potential rows then require $\xi^z\dd\eta^i/s_i+p_\eta\gamma_i=0$ for all three species. They force $\xi^z=\gamma_i=0$. The cyclic symmetric gradient removes the remaining displacement. At $p=0$ retain the stabilizers. Reflection of all cyclic coordinates combined with reversal of the potentials separates the cyclic metric, base metric, cyclic potentials and moduli from the mixed metric and base potentials. The latter are six two-dimensional connections. Their equations integrate once to six constant momenta conjugate to the curls. Evaluate the symmetry on these constants before imposing the label. A smooth axis forces each conserved momentum to vanish because the area of its orbit tends to zero. The remaining odd potentials are locally gauge. The even equations have the propagating data. This prescription avoids dividing a stationary perturbation by frequency.

\lead{Joint labels and a scalar that sees them}
At fixed $\lambda$ eliminate $\mathbb C$ between the four versions of Eq.~\eqref{a:sq}. In the other three labels the leading monomials are their separate squares. Since these monomials are relatively prime, the eight square-free monomials form a basis. The induced matrices on the 32 initial data are parallel. At ordinary labels a separating linear combination, say $\K_1$, has eight distinct eigenvalues $\lambda_j$ and each joint space has dimension four. To see how to verify the multiplicities directly, introduce
\begin{equation}
 \chi=\sum_{\rm cyc}(q_j-q_k)s_i u_i .
 \label{a:chi}
\end{equation}
Under a displacement $u_i$ changes by $(\xi^x+\xi^z)(\sum_k s_k^{-1}/3-s_i^{-1})$. Both $\sum_{\rm cyc}(q_j-q_k)$ and $\sum_{\rm cyc}(q_j-q_k)s_i$ vanish. This proves gauge invariance without a gauge condition. For each of the row lists
\begin{equation}
 (\chi,\chi_x,\chi_z,\chi_{xz}),\qquad
 (\chi,\chi_z,\chi_{zz}/2,\chi_{zzz}/6),\qquad
 (\chi,\chi_x,\chi_{xx}/2,\chi_{xxx}/6)
 \label{a:rows}
\end{equation}
stack the list after acting on the field with $\K_1^i$, $0\le i<8$. Write $B_4$ for one list of rows on the 32 initial data and $Z_1$ for the induced action of $\K_1$. The stack is $O=(B_4 Z_1^i)_{i=0}^7$ with vertical concatenation. On an eigenvector with eigenvalue $\lambda_j$ it returns the column $(1,\lambda_j,\ldots,\lambda_j^7)^t\otimes B_4v$. The Vandermonde matrix of the eight simple eigenvalues is invertible. If $O$ is invertible, no eigenspace can have dimension greater than four. Their dimensions add to 32, so all eight occur with dimension four. The last two lists test whether four measurements on a single coordinate line suffice.

For a reproducible nonzero-minor test in the $\eta$ chart use $h=1/10$, $q=(0,3,4)$, $M=-O\diag(1/4,1,10)O^{-1}$, where
\begin{equation}
 O=(I-C)(I+C)^{-1},\qquad C=\begin{pmatrix}0&37/10&12/5\\37/40&0&3/8\\-4/5&1/2&0\end{pmatrix}.
\end{equation}
Use $(x_*,z_*)=(6,1/2)$, $p_\eta=(-2,1,3)^t$ and the label 7 for $\K_0/h$. Divide all four operators by $h$ for this test. Reduce the Taylor matrices modulo $1000000007$. The ranks of $C_2^{\rm jet}$, its pure second-degree part and $C_3^{\rm jet}$ are $128,88,248$. All three stacks have rank 32 and the second generator has square-free minimal polynomial of degree eight. These are lower bounds on rank in characteristic zero. The symbol identities supply the upper bounds.

The preceding test used independent matrix entries. We must also relate that chart to the physical black hole parameters. Append $(x,z)\mapsto c_0(x+d_x,z+d_z)$, $(q_i,M)\mapsto c_0(q_i-d_x-d_z,M-d_zI)$ to the six physical parameters. Differentiate the radicands in Sec.~\ref{SM:Fields} to compute the nine-by-nine Jacobian to the shifts and upper triangle of $M$. At $(a,b,h,\mu)=(3,2,5,7)$ and $\sigma=(14,19,20)$ the determinant modulo the same prime is $592938083$. The input order is $a,b,\mu,\sigma_1,\sigma_2,\sigma_3,d_x,d_z,c_0$ and the outputs are the three shifts followed by the six upper triangular entries in row order. Use $f_{im}=(f_{im}^2)^{(p+1)/4}$ in the prime field of order $p$ for this calculation. As polynomials in the independent parameters, each radicand has a prime divisor absent from the others, so the radical cover is irreducible. Nonvanishing is generic on the physical branch. This argument establishes genericity without prescribing physical angular eigenvalues.

\lead{Removing mixed singularities}
A flat connection may still have inseparable solutions. Denote the restriction of $\chi$ to a joint space by a row $w(x,z)$. On $PDY\ne0$ a zero of a chosen pivot is harmless. Keep all first jets of the pair in Eq.~\eqref{a:pair}, project off its gauge columns with any local left inverse and solve the second-degree block of rank 88. Its null columns are cubic gauge variations. They disappear under the differentiated projection, giving a regular first-order system on redundant rows. In particular an elimination cannot create a genuine singularity on a mixed characteristic curve.

The remaining moving curves $s_i=0$ require a different argument. Near each introduce a circle with $\vartheta=\dd\sigma+A_i$ and use circle-independent fields
\begin{equation}
 g_6=\X_i^{1/2}\widehat g+\X_i^{-3/2}\vartheta^2,\quad
 \varphi=\log(\X_k/\X_j),\qquad
 H_3=\F_j\wedge\vartheta+\X_k^{-2}*_{5}\F_k .
\end{equation}
The auxiliary six-dimensional density consists of the Einstein term, $-(\partial\varphi)^2/4$, $-e^\varphi |H_3|^2/2$ in form norm and $4h[g_6(\partial_\sigma,\partial_\sigma)+2\cosh(\varphi/2)]$. The last term uses the specified circle. Write $H_3=\F_j\wedge\vartheta+G_3$ and impose $\dd G_3+\F_i\wedge\F_j=0$ with multiplier $-A_k$. Eliminating $G_3$ restores Eq.~\eqref{a:action}. At nonzero cyclic weight a closed form has a local primitive by contraction with a Killing vector divided by its weight. This reduction works on the linearized quotient in both directions.

In $\eta$ coordinates $\sqrt{s_js_k}\,g_6=s_js_k g+s_i\vartheta^2$. The sole metric pole has coefficient $1-s_js_k/\lambda_i$, zero at $s_i=0$. The determinant is $-s_js_k/(16h^2 V^2)$. For the three-form, let $a,b,c$ denote cyclic slots in the $\eta$ chart. The $x$ and $z$ rows of $\F_k$ are $-W_{k\cdot}/s_k^2$ and $X_{k\cdot}/s_k^2$. Raising both indices uses $W G_{\rm cyc}=S X^{-1}\Lambda$ and $X G_{\rm cyc}=S W^{-1}\Lambda$. In the Hodge dual contract with the lower volume tensor in Eq.~\eqref{a:vol}. For cyclic $(i,j,k)$ the two possible residues are
\begin{equation}
 \left.s_i s_j^2
 \begin{pmatrix}(H_3)_{xab}\\(H_3)_{zab}\end{pmatrix}\right|_{s_i=0}
 =
 \left.\sum_c[abc]\begin{pmatrix}(\ad W)_{ck}\\(\ad X)_{ck}\end{pmatrix}
 \left(1+\frac{h\lambda_k s_j}{\beta_\eta}\right)\right|_{s_i=0}=0 .
\end{equation}
For the second row use $X_{i\cdot}=-W_{i\cdot}$ on the divisor. The cancellation follows from $\lambda_k(q_j-q_i)=V$ and $\beta_\eta=-hV$. The check \texttt{tests/lift\_orientation.py} computes both residues and $\dd H_3$ directly from the potentials for all three lifts. The squared normal is $4(D+Y)/\sqrt{s_js_k}$ and is generically nonzero. Normal gauge for the lifted metric and two-form leaves an invertible second normal derivative. For a formal normal decomposition over tangential meromorphic germs~\cite{Balser}, flatness preserves the exponential blocks. An irregular phase has a normal derivative one order more singular than its tangential derivative, which is impossible in the normal equation. Regular powers solve $\alpha(\alpha-1)=0$, and a logarithm at either lowest power gives an uncancelled normal term. Regular singular convergence then applies. On reduction $u_i$ has at most a simple pole and $u_j-u_k$ is regular. To see the cancellation in $w$ explicitly, put $d_a=(q_b-q_c)s_a$ for cyclic $(a,b,c)$. Since $d_i+d_j+d_k=0$ and $u_i+u_j+u_k=0$,
\begin{equation}
 \chi=\tfrac32 d_i u_i+\tfrac12(d_j-d_k)(u_j-u_k).
\end{equation}
The first term is regular because $d_i$ vanishes at the divisor, and the second is regular by the lifted scalar equation. Isolated intersections are removable by Hartogs' theorem on each local sheet.

\lead{From transverse data to two ordinary equations}
First take $h>0$. Write $(d,Z)=(\det X,X)$ or $(\det W,W)$. At a simple zero $a$ of $d$ the exponents of $w$ belong to the two families starting at
\begin{equation}
 \pm\nu_a,\qquad \nu_a^2=-p_\eta^t(\ad Z(a))\Lambda p_\eta/(4h\,d'(a)^2).
 \label{a:exponent}
\end{equation}
The kernel of $Z(a)$ is the shrinking Killing direction. Gauge its constant potential away and take Cartesian normal coordinates $u,v$ with $uv$ the displacement in squared radius. The weight of $u\partial_u-v\partial_v$ is $2\nu_a$. In wave and Lorenz gauge the leading normal derivative is a multiple of $\partial_u\partial_v$. A lowest term $u^\alpha v^\beta$ has $\alpha\beta=0$. Tensor components shift weights by integers. In the family with integral $\beta$, a negative minimum of $\beta$ would leave an uncancelled term of degree $(\alpha-1,\beta-1)$, since $g^{uu}=O(u^2)$, $g^{vv}=O(v^2)$ and $g^{uA}=O(u)$. Interchanging $u,v$ treats the other family. The scalar has no tensor shift. Thus no power below the stated starting powers occurs in $w$ or its tangential derivatives. We work first off resonance.

At $x=\infty$ put $\tau=x^{-1/2}$ and $\Theta=\tau\partial_\tau$. In radial gauge the leading tangential equations for the rescaled metric $H_\parallel$, vector and scalar have operators $\Theta(\Theta-4)H_\parallel-g_0\Theta\tr_{g_0}H_\parallel$, $\Theta(\Theta-2)$ and $(\Theta-2)^2$, respectively. The normal constraint fixes the additional trace coefficient. Scalars start at $\tau^2$, so $w$ has at most logarithmic growth in $1/x$. Exchanging $x,z$ and $M,Q-M$ sends the potentials to $\dd\eta^i-A_i$ and reverses orientation, giving the same bound at the other infinity.

Let $E_x(x)$ be the four rows of $w$ and its first three divided $z$ derivatives at $z_*$ and define $E_z$ by interchange. Put $F_x=E_x(x_*)^{-1}E_x(x)$ and $F_z=E_z(z_*)^{-1}E_z(z)$. The three finite exponents in each direction are independent linear forms up to sign since the kernel directions are independent. The product of monodromy determinants is one. With unipotent monodromy at infinity, generic weights therefore require two copies of each sign at every root. Take a logarithm $C_a$ of the right monodromy divided by $2\pi\ii$, with these eigenvalues and zero eigenvalues at infinity. Then $E_x(x)(x-a)^{-C_a}$ is single valued with at most logarithmic growth and extends holomorphically. Its determinant equals $\det E_x$ since $\tr C_a=0$. On the sphere this determinant is constant, nonzero at the base point. Hence the regular part has a holomorphic inverse everywhere.

In particular, near a finite root we have $F_x=H_a(x)(x-a)^{C_a}$ with $H_a$ holomorphic and invertible, in a chosen local branch. Therefore
\begin{equation}
 F_x'F_x^{-1}=H_a'H_a^{-1}+\frac{H_a C_a H_a^{-1}}{x-a}.
\end{equation}
At infinity the logarithmic derivative is $O(x^{-1})$ by the same computation in $1/x$. Multiplication by the cubic $D$ leaves a polynomial of degree at most two. Its trace vanishes because the determinant is constant. Applying the same argument to $w F_x^{-1}$ at fixed $z$ shows it is constant in $x$. Since continuation on the two punctured spheres commutes, conjugating a $z$ monodromy by $F_x$ gives a holomorphic matrix on the $x$ sphere and hence a constant. Conjugating $F_x$ by $F_z$ now gives the same conclusion. Thus
\begin{equation}
 w(x,z)=w_* F_x(x)F_z(z)=w_* F_z(z)F_x(x).
\end{equation}
Neither monodromy algebra has a one-dimensional constituent, which would require a signed sum of the three exponents to be an integer. A simple constituent of the joint representation is a tensor product~\cite{PutSinger}. Indeed the second algebra carries a simple submodule of the first to copies of itself and acts on their multiplicity space. Both dimensions are at least two. Since the total dimension is four, they are exactly two. The commuting matrices act on their respective factors by the commutant theorem. In this basis the two equations are
\begin{equation}
 D r'=R(x)r,\qquad Y f'=S_z(z) f,\qquad
 R=\sum_{j=0}^2 R_j(x-x_*)^j,\qquad S_z=\sum_{j=0}^2 S_j(z-z_*)^j .
 \label{a:ode}
\end{equation}
The numerators are traceless. The role of monodromy here is to establish product structure. No monodromy data are needed as input to the algorithm.

\lead{Finite construction and inverse}
Compute the divided coefficients $w_{ij}$ by prolonging Eq.~\eqref{a:pair} at the base point. Stack $w_{i0},w_{i1},w_{i2},w_{i3}$ as the four rows of $T_i$. Set $F_i^x=T_0^{-1}T_i$. For $D=\sum D_j(x-x_*)^j$, coefficient comparison gives the four-dimensional numerator
\begin{equation}
 H_i=\sum_{j=0}^iD_j(i+1-j)F^x_{i+1-j}-\sum_{j=0}^{i-1}H_j F^x_{i-j},\qquad 0\le i\le2 .
 \label{a:finite}
\end{equation}
Swap the indices and use $Y$ to obtain $J_i^z$. The largest total Taylor order is six. To split these commuting matrices choose $v_0\in\im(H_2J_2^z)$ nonzero. Take $v_0,J_0^zv_0,H_0v_0,H_0J_0^zv_0$ as the columns of a change of basis $B$ when independent. Otherwise split the matrix algebras using a minimal idempotent and its multiplicity space. Tensor products of fundamental solutions give all four initial columns, including linear combinations with coefficient matrix of rank two.

Let $A_x=(R/D)\otimes I$, $A_z=I\otimes(S_z/Y)$, $l=w_*B$, $\partial_xv=A_xv$ and $\partial_z v=A_zv$. Here $l$ is constant on the branch. The line matrices in the next four rows are evaluated at the point of interest, which can differ from the normalization point. Put
\begin{equation}
 b=(\chi,\chi_x,\chi_z,\chi_{xz})^t,\qquad
 W_b=\begin{pmatrix}l\\ lA_x\\ lA_z\\ lA_xA_z\end{pmatrix},\qquad
 b=W_b v .
\end{equation}
Choose a basis $N_0$ for the paired jet kernel complementary to gauge and let $P_0$ return the gauge-fixed field value. Denote the first stack in Eq.~\eqref{a:rows} applied to $N_0$ by $O$. On the branch $\K_1=\lambda_j$ the inverse and reconstruction are
\begin{equation}
 {\cal T}_{\rm ext}\Psi=W_b^{-1}b,\qquad
 {\cal R}v=P_0 N_0 O^{-1}
 \left[(1,\lambda_j,\ldots,\lambda_j^7)^t\otimes b\right] .
 \label{a:read}
\end{equation}
There is an important distinction between $N_0$ and $P_0$. A complement in jet space can be chosen point by point. The output field must be a representative on a neighborhood. Let $A$ select cyclic metric and potential rows and the two independent scalars. Then $A\G=G_c(x,z)$ is algebraic at fixed $p$, since every derivative acting on a gauge parameter in these rows is cyclic. The argument following the rank calculation gives $\operatorname{rank}G_c=8$ on the ordinary distinct-shift patch at $p\ne0$. Choose eight independent rows with a constant selector $S_c$ and let $L_0=(S_cG_c)^{-1}S_c A$. In this patch $L_0\G=I$ as a differential identity.

Evaluate $P_0$ by taking the value of $\Psi-\G(L_0\Psi)$. In particular, for $d=x,z$ the derivative supplied to the gauge operator is
\begin{equation}
 \partial_d(L_0\Psi)=L_0\partial_d\Psi
 -(S_cG_c)^{-1}S_c(\partial_d G_c)L_0\Psi .
\end{equation}
Only first derivatives of $\Psi$ occur. The second term vanishes on a jet already in the chosen slice. For an arbitrary lift it is essential. Replacing $\Psi$ by $\Psi+\G\xi$ gives exactly the same returned field. Two smooth slices on an overlap differ by a smooth gauge transformation.

Every $v_*$ has a unique original solution class by prolongation. Its row $w$ agrees everywhere with the product solution just constructed. The stack is invertible, so the reconstructed class is that solution. Thus $E{\cal R}v=0$, $\mathcal T_{\rm ext}{\cal R}v=v$ and $\mathcal R{\cal T}_{\rm ext}\Psi-\Psi\in\im\G$. Change the measured rows before a pivot vanishes. Apply the joint projections before inverting $W_b$ on a sum of branches.

\lead{A reconstruction away from the initial point}
Use the rational background and weights of the rank test, with both labels measured in units of $h$. Set $\lambda/h=7$. For the lowest real root of the second label, $\lambda_j/h\simeq-5.742157846911$, choose the first column of $H_2J_2^z$ for $v_0$ in the tensor basis above, using the monic denominators $D/h$ and $Y/h$ with the corresponding numerators also divided by $h$. Starting with $v_*=(1,2,3,4)^t$ at $(6,1/2)$ yields $\chi\simeq-6.81962900177\times10^6$ at $(7,2/3)$. The coefficient matrix has determinant $-2$. Thus this initial datum requires two products. The normalization of $\chi$ depends on the chosen basis and has no flux interpretation.

One can test all branches without rounding the roots. Let $f$ be the monic degree-eight polynomial for the second label in these units. In $\mathbb Q[\ell]/(f)$ the two scalar rows for $\chi_{xx},\chi_{zz}$ obtained by differentiating the line systems agree at the second point with the rows obtained directly by eliminating the fields. This tests two rows of four entries with eight coefficients each. It does not yet test derivatives of the reconstructed metric or potentials.

For that purpose write $U=P_0N_0O^{-1}$ in Eq.~\eqref{a:read} and $b_*$ for its stacked input at a variable point. Subscripts $\alpha=(i,j)$ below denote divided Taylor coefficients at the target. For every matrix inverse in $U$ use
\begin{equation}
 (A^{-1})_\alpha=-A_{00}^{-1}\!\!\sum_{0<|\beta|,\ \beta\le\alpha}
 A_\beta (A^{-1})_{\alpha-\beta},\qquad
 \Psi_\alpha=\sum_{\beta\le\alpha} U_\beta(b_*)_{\alpha-\beta}.
\end{equation}
Here $|\alpha|=1,2$ in the first identity. The line equations supply $b_*$ through order two, including derivatives of $\chi_{xz}$. No field equation is used to fill a missing second derivative of $\Psi$. The program \texttt{tools/field\_jets.py} represents multiplication by the label by a companion matrix. With \texttt{--rational} it differentiates the inverse over $\mathbb Q$. As a cross-check it differentiates the coordinate formulas for $E,\G,\K_0,\K_1$ separately and compares all six Taylor blocks of each jet map with those generated by the C++ implementation.

We first use the input of the rank test. We then keep the geometry fixed and take $p_\eta=(45,328,277)^t$. A third test changes the geometry and the label using \texttt{tests/rational.in}. All three inputs give physical rank 32 at both $(7,2/3)$ and $(8,3/4)$. The residual $E\Psi$ vanishes, both label equations hold modulo gauge through first order, and the scalar jet is recovered. Increasing just the divided $xx$ coefficient of the first scalar in one column by one leaves the value and gradient unchanged and produces a rank-one residual. These calculations test the local inverse at the stated inputs. The argument for general parameters uses the transport and continuation above.

\lead{Spectral collisions}
The argument off resonance proves identities of rational matrices on the finite label algebra. They continue across integer weights where their denominators are units. When individual idempotents are singular, work on the image of a contour enclosing the entire cluster~\cite{Kato}. Equivalently take the kernel of the full primary factor with its algebraic multiplicity. This includes the generalized eigenvectors. A Jordan chain of length $k$ is obtained by working modulo $\epsilon^k$ with label $\lambda+\epsilon$. For a line system with coefficient $A(\epsilon)=\sum A_i\epsilon^i$ its equations are $v_j'=\sum_{i=0}^j A_i v_{j-i}$. The chain equation for the original fields has the preceding field on its right-hand side, in addition to the compensator. This distinguishes a chain from repeated copies of an eigenvector.

Here is a prescription that also covers a singular choice of generating label. Use the regular paired-jet basis, with its first-order systems along $z=z_*$ and $x=x_*$. Deform parameters along an analytic curve through the desired point, ordinary away from zero. Denote the two normalized line matrices by $P_x,P_z$. On the punctured curve Eq.~\eqref{a:read} expresses every full transport entry as
\begin{equation}
 P_{ab}(x,z)=\sum_{ijkl} C_{ab}^{ijkl}(x,z,\epsilon)
 (P_x)_{ij}(x,\epsilon)(P_z)_{kl}(z,\epsilon).
 \label{a:deform}
\end{equation}
Indeed the transverse derivatives on either line are supplied by the original connection. All remaining operations are algebraic. After finite ramification the $C$'s have a finite pole order $m$. The left side is analytic in a regular basis. Its value is the constant term on the right, found from the two triangular systems through order $m$. All negative powers cancel. This includes $\lambda=0$ if the original polynomial is retained before division, and a collision at a nonzero label if the whole cluster is retained. The pole order here is an order in the deformation parameter. It has no bearing on the growth of a solution at a horizon or at infinity. At exceptional rank retain the stabilizer equations before taking a limit. Equation~\eqref{a:deform} requires a constant-rank solution bundle. It does not continue a chosen eigenvector through an arbitrary rank jump.

\section{Truncations and limiting cases}\label{SM:Limits}

\lead{A regular label at colliding shifts}
Three limits have different effects. A charge collision can make the generators singular in an otherwise regular chart. Removing the gauging changes the singularity at radial infinity. Equal rotation magnitudes remove a coordinate altogether. We handle the first limit by changing the label, the second by solving a new radiation problem, and the third by using the additional rotational symmetry.

Parameter limits are taken on the fields in $c$ before inversion of a spectral matrix. The change of basis to $\eta$ is singular at zero gauging. A regular second-order operator is represented by
\begin{equation}
 \mathbb D=\mathbb C+\sum_f\alpha_f\K_f,\qquad
 \alpha_f=-\mu\sum_{i<j}f_i\sigma_i f_j\sigma_j .
 \label{a:Dreg}
\end{equation}
Here $f$ runs over the four sign columns. Align a colliding pair $\sigma_2=\sigma_3\ne0$. The two rows with equal signs there have removable divided differences. The other two rows $f,f'$ have at most a common double pole, only in the algebraic differences $c_{23}$. Their difference has at most a simple pole. With $r=\sigma_2-\sigma_3$, their coefficients in the $+++$ expression are $\alpha_f-q_3$ and $\alpha_{f'}-q_2$, each $O(r)$, and their sum is $-\mu r^2$. This removes both orders. Sign changes and permutation treat the other divisors. At an intersection first reduce modulo field and gauge terms as in Sec.~\ref{SM:Symmetry}. In a regular frame the inverse transverse blocks stay nonsingular. The reduced coefficients have no codimension-one poles and so extend across the intersections.

For $n_0$ fields and $g_0$ gauge parameters take field jets through degree three, compensator jets through degree two and both residuals through degree one in Eq.~\eqref{a:pair} with $\mathbb D-\ell$. There are $10n_0+6g_0$ columns, $6n_0-g_0$ independent rows without stabilizers and $15g_0$ gauge columns. The subtracted $g_0$ rows are Noether relations. At degree $j\ge4$ the added rank is $n_0(j+1)-2g_0$. Indeed the two null screens are multiplied by $-4D k_x^2$, an isomorphism between their new homogeneous layers. Compatibility gives $g_0(j-2)+n_0(j-3)-g_0(j-4)$ relations, exactly the defect in the $2n_0(j-1)$ rows. The row argument of Sec.~\ref{SM:Separation} applies with the second-order intertwiner in place of $\bar{\K}_0$. At zero weight retain the extra kernel of the label on the stabilizers of opposite weight until the axis test. With no stabilizer the dimension is $4(n_0-2g_0)$. It is 64 for STU, 36 for the interacting nine polarizations when two boosts vanish, 20 for vacuum gravity, 12 for a free vector and 4 for a scalar.

The 64 data here and the 32 in Sec.~\ref{SM:Separation} refer to different orders of the label equation. At fixed $\ell$, Eq.~\eqref{a:sq} gives four separate leading squares after replacing $\mathbb C$ by $\ell-\sum_f\alpha_f\K_f$. At $\ell=\epsilon^{-2}$ the rescaled labels $\epsilon\K_f$ have limiting squares $\rho_f$. Hence there are generically 16 distinct branches. Each occurs by the first-label construction, and $16\times4$ exhausts the 64 data. This supplies the punctured family needed in Eq.~\eqref{a:deform}. In applying that equation to $h=0$ first fix ordinary finite radii. The singularity at infinity changes type, and boundary data cannot be obtained by taking a pointwise limit there.

\lead{The minimal theory}
The special rotating solutions of Refs.~\cite{CLPThree,CCLPTwo,CCLPThree} provide checks on the parameter restrictions. To reach the general minimal solution~\cite{CCLP}, put $\sigma_i=e_i s$ with $\prod e_i=1$ and $s$ signed. Define $C=\sqrt{1+s^2}$, $F_a=\sqrt{1+ha^2s^2}$, $F_b=\sqrt{1+hb^2s^2}$, $H=F_a F_b-hab s C$ and $r=H^{-2}$. In the nonrotating frame the minimal parameters are
\begin{align}
 a'&=(a C F_b-b s F_a)/H,\quad b'=(b C F_a-a s F_b)/H,\quad
 x'=r(x+\mu s^2)+(r-1)/h,\qquad y'=y,\nonumber\\
 q'&=\mu s C F_aF_b/H^3,\quad
 M'=\frac{\mu(C^2-ABs^2)(C^4-ABs^4)}{2H^6}-ha'b'q'.
\end{align}
Use the derivative of $r$ at zero for the last quotient in $x'$. Combine the three rows in $F^tLS^{-1}F$ as a second divided difference in $q_i$. With aligned signs the remaining species enter symmetrically, so this difference tends to half the second derivative at coincidence. Substitution gives $1-ha'^2=rA$, $1-hb'^2=rB$ and $x'+z'=r(t+\mu s^2)$. Each potential is $e_i$ times the same minimal potential $\alpha$ and the scalars are constant.

Let $W_\perp$ have orthonormal columns in $e^\perp$ and set $T_e=(e,W_\perp)$. With $C(e)_{ij}=\sum_k C_{ijk}e_k$, direct multiplication yields
\begin{equation}
 T_e^t T_e=\diag(3,1,1),\qquad T_e^t C(e)T_e=\diag(6,-1,-1).
\end{equation}
Use $\diag(e)W_\perp$ for the constrained scalars. The kinetic and Chern--Simons terms and the scalar--vector mixing now split into the minimal block and two identical relative blocks. A minimal potential variation is $e^tb/3$, while its conjugate current is $e^t J_{\rm current}$. The canonically normalized background potential is $\sqrt3\,\alpha$. This distinction ensures that the symplectic form pulls back correctly. The dimensions are $8+4+4$. With only two aligned species equal the transposition gives $12+4$. The relative fields are genuine perturbations~\cite{EzrouraLarsen}. Near the aligned charged locus take $\K_{+++}/(2R_{+++}^T)$ and $\sum_e\K_e/(2R_e^T)$, where the superscript $T$ denotes the time component. Pair opposite residues before taking a divided difference. Restrict these regular combinations, the jet equations and the dual rows to each invariant block. One must replace the scalar row in Eq.~\eqref{a:chi}, which vanishes in the minimal sector.

\lead{An independent vacuum check}
In the neutral limit the metric of Myers and Perry~\cite{MyersPerry} or its AdS extension~\cite{GLPP,ChenLuPope} decouples. Use the physical metric $g_v$, the variation $H=\delta g_v$, $I_v=g_v^{-1}$ and the order $(T,x,y,\phi,\psi)$. Put $U=x+z$, $l=\sum_m w_m u_m\dd c^m$, $n=\sum_m(b_0)_m u_m\dd c^m$ with the background weights of Sec.~\ref{SM:Fields}. Define
\begin{align}
 \Theta(v)&=\dd x\wedge v+\dd y\wedge[U\partial_yv-(b^2-a^2)v],\quad
 \tau=\Theta(-l),\quad \sigma=\Theta(n),\quad d=-\tau/2,\quad f=\mu\,\dd(l/U),\nonumber\\
 V_0&=\partial_T+ha\partial_\phi+hb\partial_\psi,\quad r_0=g_vV_0,\quad M=dI_v f,\qquad N=(M/3+M^t/6-g_v\tr(I_vM)/12)I_v,\nonumber\\
 {\cal C}_t(H)&=\sym\left\{\frac{AB}{2U}(g_v)_{ai}[ijklm]t_{lm}\nabla_jH_{bk}\right\}_{ab},\qquad
 {\cal B}_0(w)=\tfrac12\sym(d I_v w)+g_v(I_v d I_v:w)/6,\nonumber\\
 {\cal B}(b)&={\cal B}_0(\dd b)+\sym(r_0b^t),\qquad {\cal A}(H)_a=\tfrac12(I_vdI_v)^{jk}\nabla_jH_{ka}+\tfrac12(HV_0)_a,\nonumber\\
 G_0&={\cal C}_\tau,\qquad G_1(H)={\cal C}_\sigma(H)+\sym(NH)/2-{\cal B}_0([H I_v f]_-)/2-\mu H/(3U).
\end{align}
The commuting pair on the metric quotient is $\mathscr L=2G_0$, $\mathscr D=-G_0^2-3{\cal B}{\cal A}-6G_1$. The intermediate vector in ${\cal B}{\cal A}$ carries no independent data. In the following polynomial only, let $(T,X,Y)$ denote the cyclic derivative eigenvalues. Set $S=a^2+b^2$, $C=ab$, $D=aX+bY$, $E=bX+aY$, $u=1+hS$, $R=T+hD$, $J=CT+E$, $U_1=D+ST+hCE$, $W=RU_1+hJ^2$, $Z=CR^2+hJU_1+hCu$. At fixed $\mathscr D=\ell$ the characteristic polynomial on the 20 data is the fourth power of
\begin{equation}
 F_2(L)=L^5+(5\ell-3u)L^3+(48hC-42RJ)L^2+
 4[\ell(\ell-3u)+18W]L+24[\ell(2hC-RJ)-6Z] .
\end{equation}
A coefficient prescription is to restrict $\mathscr L$ to the degree-three kernel above, lifting to degree four before applying it. Compute $s_j=\tr(\mathscr L^j)/4$ for $1\le j\le5$. Starting with $c_0=1$, the recursion $ic_i=-\sum_{j=1}^i c_{i-j}s_j$ gives the displayed coefficients in descending order. Substitution on the same kernel gives $F_2(\mathscr L)=0$. The mass cancels from the polynomial but remains in the two line systems. This gives a comparison with the five gravitational polarizations~\cite{ZhaoLyuMP,GraySkoupyWitzany}. The five roots are separation labels.

At enhanced symmetry one can also study individual tensor sectors~\cite{KunduriLuciettiReall}. When $a^2=b^2$, $z$ is constant. Change to invariant one-forms on $S^3$ and decompose each frame component in Wigner matrices~\cite{MurataSoda,MurataStability,EqualSpinKY}. A frame component of right weight $s$ uses a matrix element of right index $k-s$. The ladder coefficients $\sqrt{(j\mp k')(j\pm k'+1)}$ at $k'=k-s$ realize all angular derivatives. Delete absent columns with $|k'|>j$ before forming the gauge quotient. The remaining radial system is finite, including at the lowest representations. The static limit gives the scalar, vector and tensor harmonic sectors~\cite{KIStatic,KodamaIshibashiCharged,JansenScalar}. The equal-rotation reduction uses the enhanced isometry group independently of the two-coordinate rank argument.

\section{Scattering at positive real frequency}\label{SM:Scattering}

Scalar waves in this geometry have been used to study absorption~\cite{CveticLarsen}, mode stability~\cite{CveticMode}, and tidal response~\cite{CveticLiaoStetsko}. We now set $h=0$ and measure lengths in units for which $\mu$ of Sec.~\ref{SM:Fields} is 2. In this section $\mu$ denotes the angular eigenvalue and $s_i$ denotes a boost sine. We use $y$ instead of $z$. We prove three statements in turn. The sphere supplies a complete basis of incident fields. Each basis element has a future-regular solution with a nonzero incident coefficient, even in the superradiant range. Finally the solutions can be added with arbitrary square-summable coefficients. The last statement needs estimates independent of the two azimuthal numbers. The distinction between real-frequency scattering and mode stability already arises in Kerr~\cite{Whiting1989,AnderssonReal,DafermosKerr}. For the corresponding coupled stability questions in Kerr--Newman see Refs.~\cite{XuSangDai,GuoRigidity}.

\lead{Flat normalization}
Here $C_{ijk}=|\varepsilon_{ijk}|$. The species labels $i,j,k$ take the values $1,2,3$. Use $x=r^2$, $y=\sin^2\theta$, $v=a^2(1-y)+b^2y$, $s_i=\sinh\delta_i$, $c_i=\cosh\delta_i$, $C=\prod c_i$, $H=\prod s_i$. For cyclic $(i,j,k)$ put $p_i=s_ic_jc_k$, $l_i=c_i s_j s_k$. A useful inverse form of the three-charge solution~\cite{CveticYoum,ChowSTU,ChowSymmetries} is
\begin{align}
 U&=x+v,\quad q_i=2s_i^2,\quad \Sigma_i=U+q_i,\quad P=\prod_i \Sigma_i,\quad \Omega=P^{1/3},\quad X_i=\Omega/\Sigma_i,\quad \widehat g=\Omega g,\quad G=g^{-1},\\
 D&=(x+a^2)(x+b^2)-2x,\quad Y=y(1-y),\quad G^{xx}=4D,\quad G^{yy}=4Y,\quad r_0=(2C,a,b)^t,\quad t_0=(2H,b,a)^t,\\
 G_{\rm cyc}&=\diag(-U-2-\textstyle\sum q_i,1/y,1/(1-y))-
 \frac{x r_0r_0^t+ab(r_0t_0^t+t_0r_0^t)+(2-a^2-b^2-x)t_0t_0^t}{D},\\
 A_i&=\frac{2}{\Sigma_i}\left[s_ic_i\,\dd T-(ap_i-bl_i)y\,\dd\phi-(bp_i-al_i)(1-y)\,\dd\psi\right].
 \label{supp:back}
\end{align}
The displayed $3\times3$ block is ordered as $(T,\phi,\psi)$. The mixed blocks vanish. In particular $\det G_{\rm cyc}=-P/(DY)$ and $\sqrt{-\widehat g}=\Omega/4$. Both azimuthal coordinates have period $2\pi$. We assume real finite boosts, $|a|+|b|<\sqrt2$, $a^2\ne b^2$ and $x>R^2$, where $D=(x-R^2)(x-H_*^2)$, $R>|H_*|$ and $RH_*=ab$. The sign of $H_*$ matters when the spins have opposite signs. The neutral metric is Myers--Perry~\cite{MyersPerry}. For equal boosts the moduli are constant and $\sqrt3 A_1$ is the canonically normalized minimal vector of the asymptotically flat solution~\cite{CCLP}. Equal boosts constrain the background alone unless we also impose equal vector perturbations and set the moduli perturbations to zero.

\lead{The flat generators} Here use the four rows $\epsilon_\alpha=(+--),(-+-),(--+),(+++)$ and define
\begin{align}
 \sigma_\alpha&=\sum_i\epsilon_{\alpha i}\delta_i,\qquad
 (A_\alpha^*,B_\alpha^*)=(a\cosh\sigma_\alpha+b\sinh\sigma_\alpha,b\cosh\sigma_\alpha+a\sinh\sigma_\alpha),\qquad l_\alpha^*=\sum_i\epsilon_{\alpha i}l_i,\\
 2\mathfrak b_\alpha&=-[x+(a^2-b^2)y]\,\dd T+[(x+a^2)A_\alpha^*-2(al_\alpha^*+bH)]y\,\dd\phi
 +[(x+b^2)B_\alpha^*-2(bl_\alpha^*+aH)](1-y)\,\dd\psi .
\end{align}

Put $t_\alpha=\dd\mathfrak b_\alpha$. The change of variables also fixes the orientation. In the order $(T,\phi,\psi,x,y)$ the coefficient replacing $\beta$ is $\beta\,\partial y/\partial z=1$. At $h=0$ the first column of $J$ vanishes. Its other two columns are proportional to the corresponding columns of $F$, with multipliers $-1/[(a^2-b^2)y]$ and $1/[(a^2-b^2)(1-y)]$. Thus the vector $R$ of Eq.~\eqref{a:T} has only a time component,
\begin{equation}
 R^T=-\sum_i\frac{2\epsilon_{\alpha i}s_i c_i}{\lambda_i}.
\end{equation}
Dividing the generator by $2R^T$ makes its time component $1/2$ and the $xT$ entry of its two-form $-1/2$. In Eq.~\eqref{a:K} replace the shifted factors $s_i$ of Sec.~\ref{SM:Fields} by $\Sigma_i$, then take $\mathcal T=t_\alpha$, $R=\partial_T/2$, $h_i=\epsilon_{\alpha i}s_ic_i/\Sigma_i$ and $c_{ij}=(\epsilon_{\alpha j}s_jc_j-\epsilon_{\alpha i}s_ic_i)/(q_i-q_j)$. This is a constant rescaling of each of the four generators after the change to $y$. At a pole of the individual rescalings take the regular common combination of Sec.~\ref{SM:Limits}. The following convention for the spin matrices fixes the sign of the incident vector fields.

\lead{The radiation space} Use the phase $e^{-\ii\omega T+\ii m\phi+\ii n\psi}$ throughout, with $\omega>0$ and $m,n\in\mathbb Z$ for physical waves. At infinity take physical orthonormal components on the three-plane perpendicular to the radial ray. A radiative amplitude is $\mathbf a=(h,v_i,u_i)$, where $h$ is symmetric and traceless, $v_i$ are three vectors and $\sum u_i=0$. Its squared norm is $\frac12\tr h^\dagger h+\sum_i(|v_i|^2+|u_i|^2)$. This is the free kinetic norm of Eq.~\eqref{a:action}. We use bilinear products unless conjugation is indicated.

For four vectors $w_\alpha$ let $z=\sum_\alpha w_\alpha/4$, $d_i=-\sum_\alpha\epsilon_{\alpha i}w_\alpha/2$ and $[z]v=z\times v$. The action on the screen is
\begin{align}
 (\mathcal S(w)\mathbf a)_h&=[[z],h]+\tfrac12\sum_i(d_i v_i^t+v_i d_i^t)_0,\nonumber\\
 (\mathcal S(w)\mathbf a)_{v_i}&=[z]v_i+\tfrac12\sum_{jk} C_{ijk}[d_j]v_k-\tfrac12h d_i-u_i d_i,\qquad
 (\mathcal S(w)\mathbf a)_u=\Pi(d_i\cdot v_i)_i .
 \label{supp:spin}
\end{align}
The outer bracket in the first term is a commutator. Subscript zero means trace removal. Let $S_{\alpha j}$ denote the coefficient of $w_{\alpha j}$ and put $S_j=\sum_\alpha S_{\alpha j}$. The diagonal action is ordinary spatial rotation. Multiplying Eq.~\eqref{supp:spin} gives
\begin{equation}
 S_{\alpha j}^\dagger=-S_{\alpha j},\qquad
 [S_{\alpha j},S_{\beta k}]=\delta_{\alpha\beta}\varepsilon_{jkl}S_{\alpha l},\qquad S_{\alpha j}^2=-I/4 .
 \label{supp:fourspin}
\end{equation}
For a component check use $\diag(2,-1,-1)$, the symmetric entries $12,13$, $\diag(0,1,-1)$ and the symmetric entry $23$, followed by three Cartesian triples and the scalar vectors $(1,-1,0),(1,1,-2)$. Each commuting rotation algebra can contain only spin $1/2$. Their smallest tensor product has dimension 16, so it occurs once. Under diagonal rotations it contains one spin two, three spin ones and two singlets. Exchange of equal species 1 and 2 swaps the first two factors, as can also be seen by the dimensions 12 and 4 of its even and odd spaces.

The use of a first-order symmetry on the perturbations is related to homogeneous operators in four dimensions~\cite{GrayKubiznak} and direct metric separation in Kerr~\cite{MeiDirect,MeiKerr}. For coupled four-dimensional fields, separation has been extended to nonzero cosmological constant~\cite{YoshidaKNdS,ZhaoKNAdS} and the Pleba\'nski--Demia\'nski family~\cite{GrayOvcharenko}. One can also formulate a separation criterion for chiral doublets~\cite{FurugoriYoshida}. Here each of the four sign choices acts by a boost that preserves the same difference of squared spins.

Use the spherical coframe $(\dd\theta,s\,\dd\phi,c\,\dd\psi)$, $s=\sin\theta$, $c=\cos\theta$. Write
\begin{align}
 V&=\mathcal S((0,-A_\alpha^*s,-B_\alpha^*c)_\alpha),\qquad T_1=S_1,\qquad W=[T_1,\partial_\theta V],\qquad C_S=\sum_j S_j^2,\\
 \DD&=\sum_j S_j\nabla_j+\ii\omega V,\qquad
 \JJ=\nabla^2+C_S+2I-2\ii\omega W-\omega^2(a^2s^2+b^2c^2)I .
 \label{supp:pair}
\end{align}
To get $\DD$, apply Eq.~\eqref{a:K} to $r^{-3/2}e^{\ii\omega(r-T)}\mathbf a$. In Cartesian coordinates the common growing part of $t_\alpha$ is $\dd T\wedge r\,\dd r$. Its dual has only spherical slots, leaving $r$ times a tangential derivative. The constant spatial two-forms contracted with the ray give the two azimuthal components in $V$. The differences $d_i$ have no growing part. The physical background field strengths and scalar gradients are $O(r^{-3})$. Projection thus gives Eq.~\eqref{supp:spin} for the frequency term and the ordinary covariant curl for the derivative. The incoming trace is $C_{\rm in}\DD C_{\rm in}$, where $C_{\rm in}(h,v_i,u_i)=(h,-v_i,u_i)$.

\lead{Completeness on the sphere} The role of $\JJ$ is to supply ellipticity. At zero frequency $\nabla^2+C_S$ is the signed isometry Casimir on $SO(4)/SO(3)$, obtained by splitting invariant derivatives into horizontal and vertical parts. It commutes with the invariant curl. This is the round-sphere limit of the joint problem~\cite{LindblomHarmonics,ZhaoLyuMP}. In a parallel frame $\nabla_j V=[W,S_j]$, $\nabla_j W=[V,S_j]$, $\nabla^2 V=\sum_j[S_j,[S_j,V]]=-2V$. Indeed $W$ interchanges $A_\alpha^*$ and $B_\alpha^*$ in $V$. At first order in $\omega$ the derivative terms of $[\JJ,\DD]$ cancel and the remaining matrix is proportional to $-2V+[C_S,V]+2\sum_jS_j[V,S_j]=0$. The quadratic term vanishes by
\begin{equation}
 2[W,V]+\sum_j S_j\nabla_j(a^2s^2+b^2c^2)=0,
\end{equation}
since $(A_\alpha^*)^2-(B_\alpha^*)^2=a^2-b^2$ for every factor. This provides a matrix counterpart of commuting scalar operators~\cite{SergyeyevKrtous}.

At $s=0$ let $j$ be the eigenvalue of $-\ii S_3$. The polar-frame connection shifts $\ii m$ to $\ii(m+j)$, so Cartesian smoothness requires the component to be $s^{|m+j|}$ times a smooth even function of $s$. At $c=0$ use the eigenvalue of $-\ii S_2$ and the factor $c^{|n+j|}$. These signs refer to the frame in Eq.~\eqref{supp:pair}. For real parameters $\JJ$ is self-adjoint on $H^2(S^3)$ with compact resolvent. Its eigenspaces are smooth and finite dimensional. The symmetric operator $\DD$ and the two axial generators can be diagonalized on each. This proves completeness without an ellipticity assumption on $\DD$. The weight space measure, after integration over the two circles and removal of a common constant, is $\dd y$.

\lead{A two-dimensional initial space} Set $P_2=(\ii m+c S_3)/s$, $P_3=(\ii n+s S_2)/c$, $A=c/s-s/c$ and
\begin{equation}
 B=S_2P_2+S_3P_3+\ii\omega V,\qquad U_a=P_2^2+P_3^2+C_S+2I-2\ii\omega W-\omega^2(a^2s^2+b^2c^2)I .
\end{equation}
On $\JJ\mathbf a=\mu\mathbf a$, the value and derivative of $\DD\mathbf a$ are obtained by applying $N$ to $(\mathbf a,\mathbf a')^t$, with
\begin{equation}
 N=\begin{pmatrix}B&T_1\\ B'+T_1(\mu-U_a)&B-AT_1\end{pmatrix},\qquad
 \partial_\theta\binom{\mathbf a}{\mathbf a'}=\mathcal H\binom{\mathbf a}{\mathbf a'},\qquad
 \mathcal H=\begin{pmatrix}0&I\\ \mu-U_a&-A\end{pmatrix}.
 \label{supp:Cauchy}
\end{equation}
Commutation gives $N'=[\mathcal H,N]$. In the component order above conjugate both halves by the phases $(1,\ii,\ii,1,1)$, $(1,\ii,\ii)$ for each vector and $(1,1)$ for the scalars. In this real representation, with $G_s=\diag(3,1,1,1,1,I_9,2,6)$ in the unnormalized basis above, $B-B^\dagger=AT_1$ and $2B'-A'T_1+[U_a,T_1]=0$ imply $N^t\mathbb J=\mathbb J N$, where $\mathbb J=\left(\begin{smallmatrix}0&G_s\\-G_s&0\end{smallmatrix}\right)$. Thus
\begin{equation}
 \det(LI-N)=F(L,\mu)^2,\qquad F(L,\mu)=\Pf[\mathbb J(LI-N)]/\Pf\mathbb J .
 \label{supp:pf}
\end{equation}
At a simple root in $L$ the determinant has a double zero. The nullity of a skew matrix of even size is even, so the kernel has dimension exactly two. At fixed $L\ne0$ the degree in $\mu$ is five, with leading coefficient $4L^6$. To see this set $\mu=t^2$ and divide the derivative slots by $t$. The leading off-diagonal blocks are $tT_1$. The weights of $T_1/\ii$ have multiplicities $1,4,6,4,1$ and the zero-weight compression of $B$ vanishes. In fact $S_2,S_3$ change the weight and the weight-preserving parts of $S_2S_3,S_3S_2$ vanish at weight zero. For equal first and second boosts the even and odd degrees are four and one. These are generic degree statements.

\lead{Exchanging the axes with the roots of $D$} Put $d=R^2-H_*^2$. In Eq.~\eqref{supp:Cauchy} replace the parameters by
\begin{align}
 a'&=\ii R,\quad b'=-\ii H_*,\quad y'=\sin^2\theta'=(R^2-x)/d,\qquad \mu'=\mu+(4+\textstyle\sum_i q_i)\omega^2,\nonumber\\
 m'&=\ii[2\omega(RC+H_*H)-m(aR+bH_*)-n(bR+aH_*)]/d,\nonumber\\
 n'&=\ii[2\omega(H_*C+RH)-m(aH_*+bR)-n(bH_*+aR)]/d .
 \label{supp:change}
\end{align}
Keep the boosts, $\omega$ and $L$ fixed. Then $F_{\rm primed}(L,\mu')=F(L,\mu)$. For computation choose a frame $J_\pi$ of $\ker(N'-LI)$ for the primed problem, normalized by two independent constant rows $\pi J_\pi=I_2$. Here the prime on $N$ denotes parameter substitution. The radial equation for the two retained entries $b$ is
\begin{equation}
 \partial_x b=-\frac{\pi\mathcal H_{\rm primed} J_\pi}{2d\sin\theta'\cos\theta'}b .
 \label{supp:two}
\end{equation}
This follows by writing the full column as $J_\pi b$ and using $\pi\,\partial_x J_\pi=0$. Change rows whenever the chosen minor vanishes. The transition from $\pi$ to $\tilde\pi$ is $\tilde\pi J_\pi$. The 16 entries of the primed column are auxiliary. Section~\ref{SM:Separation} explains how to combine them with an angular column to obtain the physical metric, potentials, and moduli.

\lead{Proof of the polynomial identity} We give the reduction to a small finite matrix calculation. It also fixes the additive shift in $\mu$. Set $\alpha=(a+b)\omega$, $\beta=(a-b)\omega$, $M=m+n$, $N_-=m-n$, $g_i=e^{\sigma_i}$ for the four spin factors, and $e_2=\sum_{i<j}g_i g_j=2\sum_{i=1}^3\cosh 2\delta_i$. Follow the translation
\begin{equation}
 (\alpha^2)^{\displaystyle\cdot}=(\beta^2)^{\displaystyle\cdot}=1,\qquad
 (M\alpha)^{\displaystyle\cdot}=\tfrac14\sum g_i,\qquad (N_-\beta)^{\displaystyle\cdot}=\tfrac14\sum g_i^{-1},\qquad
 \dot\mu=-(1+e_2/2)/2 .
 \label{supp:translation}
\end{equation}
The parameter interval $-2\omega^2$ gives Eq.~\eqref{supp:change}, since the two means are $C+H,C-H$. Simultaneously reversing either pair $(\alpha,M)$ or $(\beta,N_-)$ amounts to interchanging the axes with possible reversal of both azimuths.

Let $\kappa^2=\alpha\beta$, $w=\kappa e^{\ii\theta}$. Rotate generators 2 and 3 in each factor by the matrix with rows $(\cosh h_i,\ii\sinh h_i)$, $(-\ii\sinh h_i,\cosh h_i)$, where $e^{h_i}=\alpha g_i/\kappa$. Use $(\ii X_i,Y_i,\ii Z_i)$ for the rotated triple, with $X_i,Z_i$ half the Pauli matrices and $(Y_i)_{21}=-(Y_i)_{12}=1/2$. Unsuffixed letters are sums. Grade matrices by the eigenvalue of $[Z,\cdot]$. The absolute grade is at most the number of active factors, hence at most four.

At $w=\infty$ the positive formal graph $\mathbf a'=\ii\mathcal L\mathbf a$ satisfies
\begin{equation}
 -w\mathcal L_w-\mathcal L^2+\ii A\mathcal L+U_a-\mu=0,\qquad
 \mathcal L=wI/2+\sum_{j\ge0}L_j w^{-j}.
\end{equation}
The negative graph has the opposite leading term. The graphs are invariant because a differential operator with Laurent coefficients cannot interchange the distinct formal exponentials. Each graph is isotropic for the conserved bilinear Wronskian $sc\,\mathbb J$ because two equal phases cannot give a constant. They pair nondegenerately with each other, so $D_+=-X\mathcal L+B$ on the first graph has characteristic polynomial $F$. Expand $U_a-\mu=w^2I/4-wZ+\sum_{j\ge0}U_j w^{-j}$ and $B=-wY/2-X+\sum_{j\ge1}B_j w^{-j}$. Since $A=2\ii+O(w^{-4})$, through order four, up to an irrelevant scalar at order four,
\begin{equation}
 L_0=-3I/2-Z,\qquad L_j=(j-3)L_{j-1}-\sum_{k+l=j-1}L_kL_l+U_{j-1},\quad
 U_0=-X^2+[2-\mu-(\alpha^2+\beta^2)/4]I .
\end{equation}
With $P_i^\pm=Y_i\pm Z_i$ the needed derivatives at fixed $w$ are
\begin{align}
 \dot U_0&=e_2 I/4,\quad \dot B_1=-\tfrac14\sum_{i\ne j,t=\pm1}(g_i g_j)^tP_i^t,\quad \dot U_1=-2[X,\dot B_1],\\
 \dot B_2&=-\sum_{i,j,t}t(g_i g_j)^t P_i^tP_j^t,\qquad \dot U_2=2\sum_{i,j,t}(g_i g_j)^tP_i^tP_j^t+\text{scalar}.
\end{align}
These follow by substituting $2\ii s=w/\kappa-\kappa/w$, $2c=w/\kappa+\kappa/w$.

Only the grade-zero limit after a change of frame will enter the characteristic polynomial. For this reduction use $W_*=I+\sum_{j=1}^4W_j w^{-j}$. Construct it with $U_0=-X^2+2I$ and $U_{j>0}=0$ in the recurrence for $L_j$, using grade projections $(\ )_k$,
\begin{equation}
 R_j=L_j+\sum_{i=1}^{j-1}(L_iW_{j-i}-W_{j-i}K_i),\qquad W_j=\sum_{k>j}(R_j)_k/(k-j),\qquad K_j=R_j+[L_0,W_j]+j W_j .
\end{equation}
The omitted changes in $L_1,L_2,L_3$ involve at most zero, one and two factors, respectively, since the change to $U_0$ is scalar, $U_1$ is linear in spin generators and $U_2$ is at most quadratic. The scalar commutes and $W_1$ has grade at most two. Thus no omitted term restores a grade $k>j$. In the basis $W_*w^{-Z}$, after removing the common exponential and power, the connection for $w\partial_w$ has nonpositive powers with strictly raising, hence nilpotent, constant coefficient. A parallel endomorphism has no positive powers either, since its highest positive degree would be a nonzero eigenvalue of a nilpotent commutator.

It remains to check the constant term of the transformed $\dot D_+$. Differentiate the $L_j$ recurrence using the displayed derivatives, write $d_j=\dot L_j$, and iterate
\begin{equation}
 C_j=\dot B_j-Xd_j+\sum_{i=1}^{j-1}[(\dot B_i-Xd_i)W_{j-i}-W_{j-i}C_i].
\end{equation}
In this calculation one may use the simplified undifferentiated $L_j$. The error in $d_3$ is scalar, that in $d_4$ has at most two factors, and $\dot B_3,\dot B_4$ have at most one and two. None contributes at grade $j$ or above. Collecting the 14 Laurent monomials after using $\prod g_i=1$ gives $(C_j)_k=0$ for $k\ge j$, $1\le j\le4$ by rational matrix multiplication. Higher grades are absent. Thus the limiting characteristic polynomial is constant along Eq.~\eqref{supp:translation}. Polynomial continuation removes the generic restrictions and exchange symmetry gives the two equal-charge factors separately.

\lead{Identifying the two labels}
On the equal-charge locus the polynomial splits into the minimal polynomial and the square of the relative-sector polynomial. In the minimal convention the second label is $z_{\rm C}=\mu+\omega^2[2(a'^2+b'^2)+a^2-a'^2]$. Thus the generic degrees at fixed nonzero $L$ add as $5=3+1+1$. The minimal factor is monic of degree eight in $L$. Do not divide by $L$ when it is zero. The unmodified matrix in Eq.~\eqref{supp:Cauchy} then defines the primary space.

Here is how the auxiliary columns connect to the original solutions. Restrict the physical jet system to either characteristic surface, keeping the transverse traceless metric, the transverse vectors and the two moduli. At infinity this gives Eq.~\eqref{supp:pair}. At a shrinking circle the same calculation uses its kernel generator and the nonshrinking cyclic coordinates. Interchanging the two base coordinates in Eq.~\eqref{a:bg} interchanges $X,W$ and sends $A_i$ to $\dd\eta^i-A_i$. After the orientation change and the compensating sign of the potentials, the cyclic residue matrices give exactly Eq.~\eqref{supp:change}. In particular the radial and angular roots must be paired. For a fixed $L$ take the kernel of $J_x\otimes I-I\otimes J_y$ on the product of the two label spaces, where $J_x$ includes the inverse shift and $J_y$ is the angular label matrix. At simple roots this has dimension $5\cdot4$ and is the sum of the matched planes. A common zero of two determinants alone does not impose this condition.

For the actual reconstruction use the first and second labels on the same initial jets as in Sec.~\ref{SM:Separation}. Evaluate the two line matrices and the inverse in Eq.~\eqref{a:deform}. The comparison of fundamental matrices needs only the values of the field projections and their first derivatives on the corresponding two-planes at a regular point. Equivalently impose the angular and horizon tests on the reconstructed jet basis itself. At a collision take the complete matched kernel and the regular limiting planes. For a real deformation of parameters the angular eigenspaces at a crossing are resolved by orthonormal analytic columns along the deformation~\cite{Kato}. For fixed integer weights one may first perturb the weights in the local equations and then take the regular integer-power subspace. No boundary condition is imposed on a deformed nonperiodic angle.
\lead{Regular representatives} In a stationary orthonormal frame let $\mathcal S=(\delta e,\delta\Gamma,\delta A_i)$ be the coframe, spin connection and potential variations. Use 18 gauge parameters $Y_g=(\xi,\Lambda,\ell_i)$ including ten frame rotations. Their action is
\begin{equation}
 \mathbb D_\mu Y_g=(\nabla_\mu\xi-\Lambda e_\mu,\nabla_\mu\Lambda+\mathrm{Riem}(\xi,e_\mu),\partial_\mu\ell_i+\mathcal F_i(\xi,e_\mu)),\qquad
 u_i\mapsto u_i+\xi(\log X_i).
\end{equation}
At fixed frequency $F_0=\mathbb D_T$ is algebraic with determinant tending to $(-\ii\omega)^{18}$. For an analytic radial direction $X$ commuting with $\partial_T$ set $U_0=\mathcal S_T$, $F_{j+1}=[\mathbb D_X,F_j]$, $U_{j+1}=\mathbb D_X U_j-F_j\mathcal S_X$. On pure gauge data $U_j=F_jY_g$. Finitely many stacked rows have full column rank at each point. Otherwise parallel transport of a common null vector along the ray would remain in $\ker F_0$ by analyticity, contradicting invertibility at infinity. Use regular radial charts across the roots. With $d_I=\det F_I$ and $v_I=\operatorname{adj}(F_I)U_I$ for any 18 rows, the expressions
\begin{equation}
 d_I^2\mathcal S-d_I\mathbb D v_I+(\dd d_I)\otimes v_I,\qquad
 d_I^2u_i-d_I v_I^\xi(\log X_i)
 \label{supp:charts}
\end{equation}
are gauge invariant. Divide by $d_I^2$ where possible. On overlaps combine the parameter left inverses by a partition of unity before subtracting the gauge variation.

At ordinary points the regular projection and prolongation arguments in Sec.~\ref{SM:Separation} apply to Eq.~\eqref{supp:charts}. For higher jets first recover the parameter value from the first jet, subtract its actual derivative in the field variation and eliminate the second jet with the unit restricted minor. The resulting invariant rows are regular on the enlarged jet system and can be differentiated again. After clearing apparent mixed poles the only mixed denominator factors are $\Sigma_i$. Taking a parameter leading coefficient preserves this property since the two plane frames depend on separate variables. Ordinary single-variable poles disappear by the noncharacteristic argument in full initial coordinates. In the physical exterior all $\Sigma_i>0$, as they are between the roots when $ab\ne0$.

\lead{Waves at infinity and the axes} On the primed plane use a minimum-order minor at $1/r=0$ in the value and $r$-derivative variables. The limiting eigenvalues are $\pm\ii\omega$ and sheet interchange makes the diagonal $1/r$ terms equal. Remove their common power and eliminate the off-diagonal $1/r$ terms by a near-identity transformation. The remaining perturbation of $\diag(\ii\omega,-\ii\omega)$ is $O(r^{-2})$. For the outgoing solution use a Volterra integral from infinity along $r+t$, $t\ge0$, in the closed first quadrant. After removing the outgoing phase its kernels contain only $1$ and $e^{2\ii\omega t}$, and the integral norm is $O(|r|^{-1})$. Iteration gives the full differentiable expansion. The fourth quadrant gives the incoming solution. These solutions decay on the positive and negative imaginary rays respectively. In the full 32-dimensional initial system the corresponding stable spaces depend continuously on parameters by the same integral equation with exponential weight between zero and $\operatorname{Re}\omega$. Their intersections with each limiting plane are lines, as the two signs remain distinct. This gives continuous Jost lines even through angular collisions.

Analytic elliptic regularity~\cite{MorreyNirenberg} gives analytic angular eigenfunctions in Cartesian frames. Their allowed signed-radius powers at each axis are preserved in every coefficient of the physical recursion. The two radial columns stripped of phases form an invertible formal Laurent matrix independent of latitude. Hence the coefficients multiplying radial data in Eq.~\eqref{supp:charts} themselves have the allowed powers. For these meromorphic coefficients formal divisibility implies analytic divisibility by Weierstrass division. Continue down the open axis. This reasoning uses convergence of the local coefficients, without requiring convergence of the asymptotic wave series.

\lead{The two roots} In this paragraph $h$ labels a signed radius. For $h=R,H_*$ let $k$ be the other signed radius and define
\begin{equation}
 d_h=h^2-k^2,\quad K_h=(2(hC+kH),ah+bk,bh+ak),\quad p=(-\omega,m,n),\quad
 \eta_h=-p\cdot K_h/(2d_h),\qquad \kappa_h=d_h/K_h^T .
 \label{supp:roots}
\end{equation}
Initially take generic points on the real deformation described above, with $ab\,K_h^T\eta_h\ne0$ for both roots. The surface gravity formula is used only when $K_h^T\ne0$. Adding $K_h\,\dd x/(2D)$ to the cyclic differentials cancels the pole of the inverse metric since the numerator there is $K_h K_h^t$. In the new coordinates $z^A_{\rm new}=z^A+\int K_h^A\,\dd x/(2D)$, one has $\widehat g^{xA}=2K_h^A/\Omega$. The poles of the potentials are exact with constant residues. The primed endpoint exponents are $\pm\ii\eta_h$ modulo integers. The plus chart selects $-\ii\eta_h$. In fact the original Fourier factor supplies $X^{\ii\eta_h}$ in the new coordinates, up to an analytic unit, where $X=x-h^2$. After removing this coordinate dependence the reconstructed gauge invariants have convergent Laurent expansions.

To exclude negative powers use corotating coordinates and put $V_K=e^{\kappa_h v_{\rm time}}$, $U_K=X/V_K$. The possible singular $\dd V_K^2$ term cancels by $\partial_X g_{vv}=-2\kappa_h g_{vX}$ on the root. Impose de Donder and three Lorenz conditions formally. Their gauge equations and the reduced field equations have wave principal part with at most first-order mixing. For a component of weight $w_i$ (lower $V_K$ indices minus lower $U_K$ indices) remove $V_K^{-2\ii\eta_h-w_i}$. The indicial diagonal at order $j$, after multiplication by $\Omega$, is
\begin{equation}
 4d_h j(j-2\ii\eta_h-w_i).
\end{equation}
By smooth boost covariance the off-diagonal normal terms at this order come only from weights at least $w_i+1$ and contain a factor $j$. Thus negative integer orders are invertible. The inhomogeneous gauge equations may require logarithms. For the homogeneous reduced fields the first negative term vanishes and the highest logarithm at zero is excluded by invertibility after division by $j$. Higher orders then contain no logarithm. Since Eq.~\eqref{supp:charts} is invariant this formal computation removes the actual poles. The opposite chart treats the other branch. At an axis corner the only remaining divisors are $X$ and the signed axis radius. Divisibility by each gives joint regularity.

\lead{Flux and continuation} We use the conserved symplectic current, whose energy interpretation for gravitational and charged systems is discussed in Refs.~\cite{HollandsWald,KeirEnergy}. We will also need analytic continuation around a radial root~\cite{CastroMonodromy}. Use physical variations $\widehat h=\delta\widehat g$ and field strengths $\mathcal F_i$. In the covariant symplectic current~\cite{LeeWald,IyerWald} antisymmetrize the variations of the potentials
\begin{equation}
 \sqrt{-\widehat g}\left(\widehat\nabla_b\widehat h^{ab}-\widehat\nabla^a\tr\widehat h
 -\sum_i X_i^{-2}\mathcal F_i^{ab}b_{ib}-\sum_i\widehat\nabla^a\log X_i\,u_i\right),\qquad
 \tfrac13\sum_{ijk} C_{ijk} A_i\wedge b_j\wedge\mathcal F_k .
\end{equation}
Conjugate the first slot, divide by $2\ii$ and choose positive outgoing sign. Integration at fixed $x$ over the sphere removes divergences, including changes by smooth gauge, since the time phases cancel. Infinity gives $\omega(\|g\|^2-\|f\|^2)$ up to a common positive constant for outgoing and incoming profiles $g,f$.

Between the two roots the primed spins and azimuthal parameters are purely imaginary, so the primed matrices are real in the original component basis. Factoring the two endpoint powers for each frame component gives real rational coefficients on all three real intervals. To compare these intervals first form the bilinear current with reversal of $(T,\phi,\psi)$ and of the three potentials in the first slot. Orientation reversal compensates the Chern--Simons sign. This involution preserves the symmetry equation and the radial current density. On an angular column in a real basis of the sphere problem it supplies the opposite Fourier weight. Its composition with conjugation interchanges the two phases with the prescribed vector sign. The reality condition is preserved by the inverse on the complete primary space. Thus the restricted bilinear form is alternating. It is nondegenerate at infinity. The alternating form is transported by the radial equation, and its determinant changes by the square of a nonzero transition determinant. Angular integration commutes with continuation along a small semicircle about either root by the joint regularity at the axes. Thus the continued form stays nondegenerate between the roots. Restore conjugation separately on each real interval to get the local Hermitian flux. This order of operations matters because complex conjugation does not continue holomorphically around a root.

In Gaussian null coordinates $g_{v\lambda}=1$ fix the null surface by the normal displacement equation with operator $\partial_v-\kappa_h$. Use tangential relabeling and Maxwell gauge to set $\widehat h_{v\bullet}=b_{iv}=0$ there, possible at nonzero generator frequency. The background tangential electric fields and generator derivatives of the moduli vanish. Linearized Raychaudhuri gives $(\partial_v-\kappa_h)\delta\vartheta=0$, hence zero expansion and zero section trace. The connection term $\delta\Gamma^\lambda_{AB}=-\partial_v\widehat h_{AB}/2$ now gives the tensor pairing. Variations of the Maxwell weights multiply vanishing tangential electric fields. The pullback of $b_i\wedge b_j\wedge\mathcal F_k$ vanishes and terms with constant $A_{iv}$ integrate to zero as exact forms. With section metric $\gamma$ the plus-chart flux is proportional to
\begin{equation}
 (p\cdot K_h)\int_{S^3}\frac{2\sqrt{-\widehat g}}{\Omega}
 \left(\tfrac12|\widehat h_{AB}|_\gamma^2+\sum_i X_i^{-2}|b_{iA}|_\gamma^2+\sum_i|u_i|^2\right)\dd^3 z .
 \label{supp:flux}
\end{equation}
The other chart reverses the sign. Mixed terms vanish because a nonconstant oscillatory power cannot be a constant flux. Nondegeneracy then excludes zero diagonal terms. Since $p\cdot K_h=-2d_h\eta_h$, the branch with exponent $+\ii|\eta_h|$ has sign $\operatorname{sgn} d_h$ even if the inner generator has negative time component.

Continue the outgoing solution through the upper $x$ half-plane using only the auxiliary radial equation, whose finite singularities are the two roots. It decays at negative real infinity. The unique decaying line there is conjugation invariant. Write $p_\pm$ for its coefficients immediately to the right of the inner root in a conjugate basis with exponents $\pm\ii\beta$, $\beta=|\eta_{H_*}|$. A positive half-turn multiplies the moduli by $e^{\mp\pi\beta}$. Reality on the left implies $|p_-|=e^{-2\pi\beta}|p_+|$. The flux between roots is therefore strictly negative.

In unit incoming and outgoing coordinates write the future and past columns at the outer root as $(a_-,a_+)^t$ and $(\bar a_+,\bar a_-)^t$. Set $\Gamma=|a_-|^2-|a_+|^2\ne0$, $E_R=e^{2\pi\eta_R}$ and let $M$ be positive monodromy about the outer root. The outgoing unit column has coefficients $(-\bar a_+,a_-)/\Gamma$. After the half-turn the two diagonal fluxes acquire factors $E_R,E_R^{-1}$. Thus
\begin{equation}
 d_0=M_{22}=\frac{E_R^{-1}|a_-|^2-E_R|a_+|^2}{\Gamma}<0 .
\end{equation}
The exterior limiting construction preserves $d_0\le0$, $\det M=1$ and $\tr M=E_R+E_R^{-1}$. With $J$ exchanging the two phases, $J\bar M J=M^{-1}$. Hence $M_{12}=-\overline{M_{21}}$ and $|M_{21}|^2=1-d_0(E_R+E_R^{-1}-d_0)>0$. The second row of the eigenvector equation for $(1,\rho)^t$ gives
\begin{equation}
 \rho=\frac{M_{21}}{E_R-d_0},\qquad |\rho|^2=\frac{E_R^{-1}-d_0}{E_R-d_0},\qquad
 \min(1,E_R^{-2})\le|\rho|^2\le\max(1,E_R^{-2}).
 \label{supp:reflectionSM}
\end{equation}
At synchrony $E_R=1$, $M$ cannot be the identity. Its unique eigenline is free of logarithms. Laurent coefficients of negative order vanish by continuity on a fixed small circle after removal of the chart phase. The same exterior limit covers $ab=0$ or $K_{H_*}^T=0$. The argument uses no physical extension across the inner root at those values. Equation~\eqref{supp:reflectionSM} controls one weight at a time.

\lead{Radiation profiles} Equation~\eqref{supp:reflectionSM} answers the existence question for a single channel. It cannot yet justify a sum over incident data, since $E_R^{-2}$ can grow exponentially with the angular weights. We first estimate a solution in terms of both of its traces. We then control their ratio by comparison with free propagation. Require smooth local representatives on the closed exterior in future coordinates. We use $\mathcal V$ in this section for an array of tensor variations. In a varying orthonormal frame collect as $\mathcal V_t$ the variations of
\begin{equation}
 \mathrm{Riem},\quad\mathcal F_i,\quad\nabla\mathcal F_i,\quad
 \varphi_i=\log X_i,\quad l_i=\nabla\varphi_i,\quad B_i=\nabla l_i
\end{equation}
in the far temporal gauge $\mathcal S_T=0$. Require $\sup_{D'>B}(D')^{-1}\int_{B<r<D'}|\mathcal V_t|^2\dd^4 X<\infty$ in asymptotically Cartesian coordinates. The Hilbert space $\HH$ is the $L^2$ space of the screen triples defined above, with unit sphere measure normalized to one. The incoming and outgoing profiles $f,g\in\HH$ are defined by
\begin{equation}
 \lim_{D'\to\infty}\frac1{D'}\int_{B<r<D'}
 \left|\mathcal V_t-r^{-3/2}(e^{-\ii\omega r}J_- f+e^{\ii\omega r}J_+g)\right|^2\dd^4X=0 .
 \label{supp:mean}
\end{equation}
Here $J_\pm$ apply the flat plane-wave symbols of the listed tensors to the corresponding screens. We seek one solution modulo smooth fixed-frequency gauge for each $f\in\HH$, with $g=\RR f$ in this sense. In particular the derivative slots include the frequency factors. This uses an averaged trace appropriate to $L^2$ data, consistent with the radiative power in five dimensions~\cite{GodazgarReall}.

To see closure, take exterior derivative and divergence in the curvature and Maxwell pairs and in the last index of $l_i,B_i$. The Bianchi source is $\nabla\mathrm{Ric}$ with $\mathrm{Ric}$ quadratic in $l,\mathcal F$. Maxwell divergence consists of $l\mathcal F$ and $\mathcal F\mathcal F$ contractions. Commuting a derivative adds curvature times $\mathcal F$ and $B\mathcal F$. Scalar divergence is the projected weighted Maxwell square and its derivative adds only curvature times $l$, $l\mathcal F\mathcal F$ and $\mathcal F\nabla\mathcal F$. Vary first, then apply the complementary exterior derivative or divergence. Together with the structure equations in a transport gauge $\mathcal S_\tau=0$ this gives
\begin{equation}
 \Box\mathcal V=B_1\nabla\mathcal V+B_0\mathcal V+D_1\nabla\mathcal S+D_0\mathcal S,\qquad
 \partial_\tau\mathcal S_j=C_j{}^k\mathcal S_k+D_j\mathcal V .
 \label{supp:closure}
\end{equation}
The second equation contains no angular derivatives. In the far temporal gauge its temporal version is algebraically invertible, with limiting matrix $-\ii\omega I$ plus a nilpotent. On a compact strip integrate inward in radial gauge from a section $b_0$ in the temporal region. Subscripts $r$ and $t$ on the arrays label the radial and temporal gauges, respectively. Tangential differentiation followed by Eq.~\eqref{supp:closure} bounds $\|\mathcal S_r\|_{H^j}+\|\partial_\tau\mathcal S_r\|_{H^j}$ by $C_j(\|\mathcal V_r\|_{H^j}+\|\mathcal V_t(b_0)\|_{H^j(S^3)})$. A cutoff on the gauge parameters joins the two representatives. Including the Hessians $B_i$ in the wave system is needed to close the differentiated scalar and Maxwell equations.

In the far gauge $P_t=\Delta_X+\omega^2+E_t$, where each coefficient of order at most two in $E_t$ and its derivatives obey $|\partial^\nu e_\alpha|\le C_\nu\langle X\rangle^{-2-|\nu|}$. Indeed metric and moduli corrections start at order two in $1/r$, field strengths and scalar gradients at three, curvature and differentiated matter at four. These bounds persist under rotations. Let $Y_j=H^{j,s}$ with weight $\langle X\rangle^s$, $1/2<s<1$. The outgoing free resolvent $R_0^+$ maps $Y_j$ to $H^{j+2,-s}$ and has bounded outgoing trace $\gamma_+R_0^+:Y_j\to L^2$~\cite{AgmonHormander}. The free Herglotz extension $W$ of incident data maps $L^2$ to $H^{j+2,-s}$ and exhausts entire finite-mean free solutions~\cite{HartmanWilcox}. These estimates follow componentwise by restriction to the frequency sphere and the free limiting absorption estimate. Write $U_f$ for free scattering. For a far cutoff $\chi$ set $h=(\Delta_X+\omega^2)\chi\mathcal V_t$. Local elliptic estimates and the mean bound give all negative-weight derivative bounds, hence $h\in Y_j$. Subtracting $R_0^+h$ and applying the free result gives
\begin{align}
 \chi\mathcal V_t&=WJ_- f+R_0^+ h,\qquad J_+g=U_fJ_- f+\gamma_+R_0^+ h,\nonumber\\
 (I+E_t R_0^+)h&=[P_t,\chi]\mathcal V_t-E_t WJ_- f .
 \label{supp:far}
\end{align}
The flat constraints select precisely the screen images. Rescale the curvature, Maxwell and modulus groups by their positive frequency factors so $J_\pm$ are isometries. Extending $E_t$ by zero with a cutoff inside $B/2$ gives $\|E_t R_0^+\|_{Y_j}\le C_j B^{-2+2s}$. For sufficiently large $B$,
\begin{equation}
 \|h\|_{Y_j}+\|\chi\mathcal V_t\|_{H^{j+2,-s}}+\|g\|\le C_j(\|f\|+\|\mathcal V_t\|_{H^{j+1}(K_\chi)}) .
 \label{supp:farbound}
\end{equation}

\lead{Vanishing of both traces} For $f=0$ rotational difference quotients in Eq.~\eqref{supp:far} and its bounded inverse give angular derivatives of $h$ of all orders. For $w=r^{3/2}\mathcal V_t$ the norm of $w''+\omega^2w$ in $H^k(S^3)$ is bounded by $C_k r^{-2}(\|w\|_{k+2}+\|w'\|_{k+1})$, integrable by Eq.~\eqref{supp:farbound}. Variation of constants yields the two coefficients in all angular norms. If $g=0$ as well, integration from infinity gives first $O(r^{-1})$ and then decay of all orders by iteration.

For each torus weight put $t=\operatorname{arsinh}\sqrt{(x-R^2)/d}$. Multiplication by $\Omega$ and conjugation by $(\sinh 2t)^{1/2}$ leave $\partial_t^2+\Delta_{S^3}+\omega^2x$ plus bounded zeroth-order and $O(e^{-2t})$ first-order terms. This uses the exact meridional inverse metric and the $O(r^{-3})$ Cartesian connection. Conjugate by $e^{\lambda\phi}$ with $\phi=t+e^{-t}$. For $v$ supported in the tail the symmetric and skew parts of the conjugated principal operator are $\partial_t^2+\Delta_{S^3}+\omega^2x+\lambda^2(\phi^\prime)^2$ and $-2\lambda\phi^\prime\partial_t-\lambda\phi^{\prime\prime}$. Their cross term, integrated in $t$ and on the sphere, is
\begin{equation}
 \int 4\lambda\phi''|v'|^2+
 [4\lambda^3(\phi')^2\phi''+2\lambda\omega^2\phi'x'-\lambda\phi^{(4)}]|v|^2 .
\end{equation}
Pair the symmetric part with $e^{-4t}v$ to absorb the angular errors. The remaining $C e^{-4t}(1+e^{2t}+\lambda^2)|v|^2$ is absorbed on the tail. Remove the outer cutoff by rapid decay and then let $\lambda$ increase. This gives zero on the far end. In the open exterior the fixed-weight de Donder and Lorenz gauge equations are elliptic in the meridional variables. Solving on small balls and using analytic regularity continues the vanishing of Eq.~\eqref{supp:charts}. The gauge inverse and radial transport then give a pure gauge solution.

\lead{Estimates uniform in the azimuthal numbers} Recall $d=R^2-H_*^2$ and set $l=x-R^2$, $u=x-H_*^2$, $\tau=\log(u/d)$, $h_0=1/(4d)$. Write $C_0,E_0$ for the two rotation fields given by the angular parts of $K_R,K_{H_*}$ and use the same symbols in the principal symbol for their contractions with a spherical covector $\eta$. Translate the ingoing angles by $h_0\tau C_0$. Partial fractions of $G_{\rm cyc}$ give the spatial principal symbol of $u\Omega$ times the fixed-frequency equation, with $\zeta$ dual to $\tau$,
\begin{align}
 p&=4l\zeta^2+4(1+2h_0l)C_0\zeta+u|\eta|^2+E_0^2/d+4h_0^2l C_0^2,\nonumber\\
 \partial_\tau p&=u[4(\zeta+h_0 C_0)^2+|\eta|^2]\ge c(\zeta^2+|\eta|^2),\qquad c=\frac{d}{1+2h_0^2\sup|C_0|^2}>0 .
 \label{supp:escape}
\end{align}
The frequency is fixed and no boost occurs in this principal symbol. The lower bound follows from $\zeta^2\le2(\zeta+h_0 C_0)^2+2h_0^2\sup|C_0|^2|\eta|^2$. Take a cutoff equal to one near $\tau=0$ and vanishing at the outer end of the strip. For the resulting column $U$ of $\mathcal V_r$ write $v=\partial_\tau^j U$, $w=\partial_\tau^{j-1}U$, $T^2=\|v'\|^2+\|\nabla_{S^3}v\|^2$. Let $L_j$ collect the $H^j$ norms of $U,\mathcal S_r,\partial_\tau\mathcal S_r$ and the cutoff sources. With $Q_\tau$ the integrated angular form at $\zeta=0$, the multiplier $v'$ after $j$ normal derivatives gives
\begin{equation}
 (jc-C_*)T^2+Q_0(v(0))/4\le C_j L_j(T+L_j).
\end{equation}
To see where the gain in $j$ enters, denote the coefficients of $\zeta^2$ and $\zeta$ by $a_\tau$ and $b_\tau$, with $b_\tau$ acting as a rotation field. Commuting the $j$ normal derivatives through the principal part produces $j a_\tau'v'$, $j b_\tau'v$, and the angular term with pairing $-jQ'_\tau(w,v')$. Integrating the last term in $\tau$ produces $jQ'_\tau(v,v)$ and terms involving $w$. The three leading terms give $j\,\partial_\tau p$ on the first derivatives of $v$. The undifferentiated radial coefficient vanishes at the lower boundary, the mixed term is skew in the angular variables, and the angular term contributes $Q_0(v(0))/2$ before absorption of the boundary errors. The boundary cross term costs $\|\nabla_S w(0)\|^2\le2L_jT$. A tangential structure source here has at least one normal derivative, controlled by Eq.~\eqref{supp:closure}. For each mixed derivative $\partial_\tau^a\mathcal L_{\rm rot}^\nu$ of total order $j$, pair the differentiated equation with that derivative of $U$, moving one angular derivative off the structure source. Positivity of $Q_\tau$ controls the next angular derivative by the already bounded normal derivative and lower terms. Descending from $a=j-1$ to zero gives $\|U\|_{H^{j+1}}\le C_j L_j$ for large $j$.

On a strip and an overlapping compact elliptic annulus $K$ this implies
\begin{equation}
 \|\mathcal V_r\|_{H^{j+1}(\mathrm{strip})}+\|\mathcal V_t\|_{H^{j+1}(K)}\le C_j(\|f\|+\|g\|).
 \label{supp:strip}
\end{equation}
Otherwise normalize the left side and let both traces tend to zero. Transport bounds the structure slots and Eq.~\eqref{supp:farbound} supplies an outer buffer. Interior elliptic estimates on the enlarged annulus give strong convergence on $K$ along a subsequence, and Eq.~\eqref{supp:far} gives strong convergence of $h$. The limit has zero traces. Apply the previous argument to this limit one torus weight at a time. In temporal gauge a pure gauge vanishes by the invertibility of $F_0$, and inward transport from the matching section then gives zero in radial gauge. No estimate depending on a fixed weight has been summed. Compact embedding gives strong convergence to zero in $H^j$ on the strip. Transport and the multiplier estimate upgrade this to $H^{j+1}$, contradicting normalization. Taking $j$ large ensures that the weak limit admits the local gauge changes used above.

\lead{Uniform reflection bound}
On the closure of finite sums of trace pairs the map $(f,g)\mapsto h$ is compact. On bounded annuli this follows from interior elliptic estimates in Eq.~\eqref{supp:far}, while the $Y_j$ tail beyond $D'$ is $O((D')^{-2+2s})$ by Eq.~\eqref{supp:farbound}. Thus $J_+g-U_f J_-f$ is compact as a function of the pair. Apply it to the orthonormal sequence $(C_{\rm in}a_j,\rho_j a_j)/\sqrt{1+|\rho_j|^2}$. Unitarity of free scattering gives
\begin{equation}
 \frac{\big||\rho_j|-1\big|}{\sqrt{1+|\rho_j|^2}}\longrightarrow0 .
\end{equation}
Indeed the normalized trace pairs are orthonormal in the direct sum and tend weakly to zero. The compact difference therefore tends to zero in norm. Taking the difference of the two norms yields the displayed limit. The function $|t-1|/\sqrt{1+t^2}$ tends to one as $t\to\infty$ or $t\to0$. Consequently $|\rho_j|\to1$. Equation~\eqref{supp:reflectionSM} bounds the remaining finitely many channels above and away from zero. Equations~\eqref{supp:farbound} and \eqref{supp:strip} now make finite sums Cauchy on compact sets at every required order for arbitrary $L^2$ incidence. Their limit has the mean traces in Eq.~\eqref{supp:mean} and is smooth up to the future horizon.

\lead{Uniqueness beyond separated sums} Suppose $f=0$. The far argument gives smooth $g$ and the outgoing expansion by successive transport. At a nonsynchronous weight apply inversion and conjugation to produce a past-regular, purely incoming solution with incoming profile $U_*g$ for an antiunitary $U_*$. Pair it by the conserved Hermitian current with each future-regular separated column at that weight. At the horizon the pairing is $X^{\pm2\ii\eta_R}$ times a smooth function divided by a finite power of $X$. Such a function cannot be a nonzero constant. Hence $\langle C_{\rm in}a_j,U_*g\rangle=0$ for every column and $g=0$.

At synchrony one must allow stationary variations of the horizon generators. The weight is nonzero since $\omega>0$. Fix the surface by the nonzero normal derivative $-2\kappa_R$ of $g_{vv}$ in Gaussian null coordinates. Let $Z_A=-\widehat h_{vA}$, $k_{AB}=D_{(A}Z_{B)}$, $W_i=b_{iv}$, $E_i=\mathcal F_{iv\lambda}$, $B_i=\mathcal F_i|_{S^3}$, $e_i=-\dd W_i+\iota_Z B_i$ and $f_i=X_i^{-2}$. Apply the following identities to real and imaginary parts separately. Raychaudhuri gives $\operatorname{div}Z=0$. Multiplying the normal Maxwell constraints by $W_i$ gives
\begin{equation}
 \int\sum_i f_i\,\dd W_i\cdot(e_i+E_i Z)=0 .
\end{equation}
Here the varied normal Maxwell density has tangential component $-f_i(e_i^A+E_i Z^A)$ after removal of the volume factor. The terms $C_{ijk}W_i\,\dd W_j\wedge B_k$ sum to an exact form and the remaining magnetic contractions vanish by $\iota_Z(B_j\wedge B_k)=0$. For $\varpi_A=-\partial_\lambda g_{vA}/2$ the null Codazzi constraint is
\begin{equation}
 (\mathcal L_Z\varpi)_A-D_A\delta\kappa+D^B k_{AB}
 =\tfrac12\sum_i[f_i(-E_i e_{iA}+B_{iAB}e_i^B)+Z(\varphi_i)D_A\varphi_i] .
\end{equation}
Contract with $Z$ and integrate. The first two terms on the left integrate to zero by $\operatorname{div} Z=0$, and the third gives $-\int|k|^2$. On the right, $\iota_Z B_i=e_i+\dd W_i$ and $e_i\cdot Z=-Z(W_i)$. Thus the terms linear in $\dd W_i$ cancel by the integrated Maxwell constraint, giving $-\int |k|^2=\frac12\int\sum_i(f_i|e_i|^2+|Z(\varphi_i)|^2)$. Thus $Z$ is Killing, preserves all moduli and has $e_i=0$. The individual Maxwell constraints give $Z(f_i E_i)=0$.

For unequal $q_i$ a modulus difference $\log(\Sigma_j/\Sigma_i)$ varies strictly with latitude. For all $q_i$ equal and nonzero, $E_i=2A_i(K_R)|_+/(\Omega \Sigma_i)$ varies since $A_i(K_R)|_+=2(Rp_i+H_* l_i)\ne0$. In vacuum the section scalar curvature is $2AB(4z-\Sigma)/(z\Sigma^3)$, with $z=R^2$, $A=z+a^2$, $B=z+b^2$, $\Sigma=A+(B-A)y$. Thus in each case $Z$ must be tangent to generic flat torus sections and restrict to translations there. The nonzero weight forces $Z=0$, then $W_i=\delta\kappa=0$ since both are constant. In transverse null gauge the stationary horizon current reduces to the alternating pairings of area with surface gravity and electric flux with potential. These vanish, as do the modulus contribution and the integrated exact form. Positive outgoing flux now gives $g=0$. The two-trace result finishes uniqueness, including independence of the limiting path for a prescribed incident field.

\lead{What the inverse controls}
The trace theorem applied to Eq.~\eqref{supp:strip} and the transport equations bounds the horizon field and its first jet in every fixed $H^s$ by $C_s\|f\|$. Conversely one can recover the two amplitudes of a finite modal plane by the jet inverse. For a regular horizon column the incoming coefficient is nonzero by Eq.~\eqref{supp:reflectionSM}. These finite-dimensional inversions do not give a bounded inverse from unrestricted horizon $L^2$ data. High angular frequencies can have arbitrarily small transmission.
\section{Boundary data and mode expansions in anti-de Sitter space}\label{SM:AdS}

\lead{Which data are prescribed}
Take $h>0$, a nonextremal exterior with the smooth axes of Sec.~\ref{SM:Fields}, a contractible orbit rectangle and the standard cylindrical conformal end. The background has zero Maxwell source and zero logarithmic scalar source. Let $\tau=x^{-1/2}$ to leading order. With a geodesic defining function and radial gauge the tangential fields have expansions
\begin{align}
 \tau^2\delta\widehat g_\parallel&=s_g+\tau^2 g_2+\tau^4(g_4+\widetilde g_4\log\tau)+\cdots,\nonumber\\
 b_{i\parallel}&=a_i+\tau^2(b_{2i}+\widetilde b_{2i}\log\tau)+\cdots,\qquad
 u_i=\tau^2(s_i^{\log}\log\tau+v_i)+\cdots .
 \label{a:boundary}
\end{align}
The double scalar root in Sec.~\ref{SM:Separation} corresponds to $m_{\rm sc}^2=-4h$, at the Breitenlohner--Freedman bound~\cite{BFStability}. We fix $s_i^{\log}$. Fixing $v_i$ instead would specify a different problem. The choice of boundary conditions matters equally for vectors~\cite{IshibashiWald,MarolfRoss}. We use Dirichlet sources.

A small gauge transformation has zero boundary parameters. Passing also to a boundary equivalence class identifies $s_g$ under a boundary Lie derivative and change of conformal factor and $a_i$ under $\dd\gamma_i$. The remaining sources are invariant at linear order. Choose a representative in the orthogonal complement of these variations in an auxiliary positive metric. At fixed frequency the spatial symbols of the trace-free symmetric gradient and the gradients are injective. Their normal operators therefore give elliptic slice projections, using the inverse on the complement of the finite kernel. For a prescribed representative add back a smooth lift of its boundary transformation. In particular one must keep the stabilizer at $\omega=0,\pm\sqrt h$ when present. For a frequency chain take the kernel and range of the full triangular Taylor matrix of the boundary transformation, rather than removing its kernel anew at every order.

The relative Sobolev orders are
\begin{equation}
 {\cal B}^l=\left(H^{l+2}_{\rm tf}\oplus(H^{l+1}_{\rm vec})^3
             \oplus H^l_{\sum=0}\right)/\im J_\partial .
\end{equation}
Here $J_\partial$ is the boundary gauge map just described and the trace is already removed. These orders follow by substituting Eq.~\eqref{a:boundary} in the first-order generators. For example the scalar row can depend on a second metric derivative and a first vector derivative through radial coefficients. The free normal data are the renormalized stress tensor, three currents and two scalar momenta~\cite{deHaro,BianchiRenorm}. With $T,J_i,O_i$ denoting the full momenta, impose the linearization of
\begin{equation}
 \nabla_a J_i^a={\cal A}_i,\qquad
 \nabla_a T^a{}_b=\sum_i(F^{\partial}_{i,ba}J_i^a+O_i\partial_b s_i^{\log})-\sum_i a_{ib}{\cal A}_i .
\end{equation}
The anomaly ${\cal A}_i$ starts quadratically in the boundary field strengths. The notation for the scalar pairing uses the constrained sum. In particular the varied connection multiplying the background stress and currents is retained. The radial constraint fixes the trace, including its local anomaly. Dropping the source variations in these equations misidentifies the normal data of a diffeomorphism as an independent wave.

\lead{Endpoint domains}
At either axis take the coframe formed from smooth Cartesian differentials in the collapsing plane. A component of frame weight $s$ and total weight $m$ has radial factor $r^{|m-s|}$ times a smooth function of $r^2$. Apply this rule before discarding any low harmonic. On the future horizon transform the tensor indices and the Fourier phase together, using the chart of Sec.~\ref{SM:Fields}. The required solution is smooth in that chart. In Eq.~\eqref{a:T}, the shrinking potential numerator vanishes quadratically in the axis radius and $\dd z\wedge\dd\phi$ or $\dd z\wedge\dd\psi$ is a regular area form. The radial pole cancels by antisymmetry. In the $c$ basis the other pole cancels by $N(x_+)v_c=0$, where $v_c$ is the horizon generator in that basis. Thus the symmetries preserve the two conditions in one chart at their intersection. This test applies to the whole reconstructed field. In particular a scalar without a logarithm does not ensure a regular vector.

Use wave gauge on the metric and Lorenz gauge on the potentials. The trace-reversed field equations then have a common scalar wave principal part. The divergences obey the homogeneous gauge equations by the identities of Sec.~\ref{SM:Fields}. We give details of the stationary realization since the two ends play different roles~\cite{Warnick,Gannot,GannotBessel,Vasy}. At fixed torus weight the interior operator is elliptic in the orbit variables. Use the smooth ingoing graph domain at the horizon, obtained by closing smooth extendible fields in the graph norm at sufficiently high Sobolev order for the frequency strip, and the zero-source energy domain after lifting Eq.~\eqref{a:boundary} at infinity.

Near a simple horizon, freeze tangential coefficients and rescale the squared distance by the square of tangential frequency. A diagonal normal block has the form
\begin{equation}
 L_b=-s\partial_s^2-(1+b)\partial_s+1,\quad
 \phi_b=s^{-b/2}I_b(2\sqrt s),\qquad \psi_b=s^{-b/2}K_b(2\sqrt s).
\end{equation}
Here $b$ is the horizon time weight $-\ii(\omega-m\Omega_\phi-n\Omega_\psi)/\kappa$ shifted by the tensor boost weight. The Wronskian is $-s^{-1-b}/2$. For a forcing $f$ the Green integrals are $2\psi_b(s)\int_0^s t^b\phi_b(t)f(t)\dd t$ and $2\phi_b(s)\int_s^\infty t^b\psi_b(t)f(t)\dd t$. At negative integers continue the entire product
\begin{equation}
 t_+^b\phi_b(t)=\sum_{j\ge0}\frac{t_+^{b+j}}{\Gamma(1+b+j)j!}.
\end{equation}
At $b=-N$ the first $N$ terms are delta derivatives, as follows by differentiating $t_+^a/\Gamma(a+1)$. Omitting them would incorrectly remove smooth inhomogeneous solutions. The exponential decay of $K_b$ at large argument controls the complementary end. Commuting normal derivatives increases $b$ by one, so a finite number of derivatives suffices on a bounded strip. The boost filtration treats triangular terms by successive substitution. It also gives the horizon recursion with the missing equations imposed as compatibility rows at integer indices.

At the other end the indicial operators following Eq.~\eqref{a:exponent} give the powers in Eq.~\eqref{a:boundary}. After removing the factor $\tau^2$ from the scalar, its normal energy is $\int\tau|\partial_\tau(\tau^{-2}u)|^2\dd\tau$. A nonzero logarithmic coefficient has infinite energy. With a Dirichlet cutoff at the inner end of a small collar the weighted Poincar\'e inequality controls the constant mode too. The remaining physical components have separated indicial roots. The background flux and modulus gradients decay and the errors of the frozen metric are $O(\tau^2)$ in an orthonormal frame. They are absorbed by shrinking the collar. Higher estimates follow by tangential differentiation and then the equations. The source lift is the finite radial recursion through the last nonintegrable order with a cutoff. Increasing this order permits extraction of any prescribed finite set of derivatives of the normal coefficients.

Patching the two model inverses to an interior parametrix gives compact errors, since cutoff commutators lose one derivative on compact overlaps. The construction applies to the gauge equations as well. For a large positive real time exponent the lapse term is coercive at fixed angular weight. Complete the square in the shift in a corotating chart at the horizon and use the zero-source estimate in the collar. The bounded first derivatives are then absorbed by the parameter energy. This supplies an invertible point and index zero. Analytic Fredholm reduction gives isolated finite-dimensional defects. At a possible gauge pole one must impose the original constraints before counting the kernel. In practice augment each reduced operator by bases for its nullspace and cokernel to obtain an invertible bordered operator. On its finite residual coordinates impose the divergences and quotient by the images of gauge parameters satisfying their own residual equations. The Noether rows are redundant by $\G^\dagger E=0$. Removing the paired gauge columns and their dual rows leaves the physical finite matrix. Computing this reduction over truncated power series retains generalized frequency chains. Its null vectors lift to original solutions and a solution maps back by taking its residual coordinates. A pole of the gauge inverse alone is thereby excluded from the physical count.

\lead{Uniform control of the angular sum}
Two estimates are needed. The first controls spectral projections on the boundary. Acting with $\mathbb D$ and reading the sources defines $D_\partial$. The free normal coefficients in Eq.~\eqref{a:boundary} enter this operation only through a boundary gauge variation or the normal constraints. This can be checked in the first-order rows by retaining the indicated logarithms and projecting off $J_\partial$ before composing. In particular the two ordinary scalar coefficients $v_i$ cannot contribute to the logarithmic row. Substitution of the principal part of Eq.~\eqref{a:K} gives
\begin{align}
 L_\partial&=-D_\partial-\mathcal P_*/h,\quad
 \mathcal P_*=-p_T^2/u_{1*}+h(p_\phi^2/u_{2*}+p_\psi^2/u_{3*}),\nonumber\\
 \sigma_2(L_\partial)&=\left[4(1-hz)y(1-y)\xi_y^2+A\xi_\phi^2/y+B\xi_\psi^2/(1-y)\right] I_{16}.
\end{align}
The $u_{i*}$ are the three background weights at $z_*$. The cyclic square of $R$ cancels against $d_e$. The displayed shift matters when comparing different torus weights.

Balance the Sobolev orders and extend on the orthogonal complement by a positive elliptic block of the same symbol. Take a positive self-adjoint first-order $\Lambda_0$ with symbol the square root of that scalar symbol. Then
\begin{equation}
 {\cal L}=\begin{pmatrix}0&\Lambda_0\\L_\partial\Lambda_0^{-1}&0\end{pmatrix},\qquad
 {\cal L}^2=\diag(\Lambda_0 L_\partial\Lambda_0^{-1},L_\partial).
\end{equation}
This is a bounded perturbation of the self-adjoint off-diagonal pair with both entries $\Lambda_0$. Symmetric cuts in its spectral plane retain both square roots and the whole generalized space of a zero root. For $M=|m|+|n|\le R=2^j$ the reference count through $2R$ is $O(1+R+M)$. Project onto sphere harmonics of degree $\le C(1+R+M)$ to see this. The elliptic estimate makes the projection injective for large $C$ and each weight occurs at bounded multiplicity per degree. Thus by averaging one can choose cuts near $\pm [R,3R/2]$ with boundedly many reference eigenvalues within any fixed width. Invert the far block by a Neumann series. The finite Schur complement is bounded on a fixed rectangle and uniformly invertible at sufficiently large imaginary height. A normal-family argument gives a common bounded displacement of the cuts avoiding its zeros, with resolvent bound $C/(1+|\Im z|)$. Otherwise a subsequence would give a nonzero analytic determinant vanishing above every allowed real part in a compact subrectangle.

We also choose the cuts away from the reference eigenvalues, which adds only a bounded number of excluded real parts in the rectangle. Denote the self-adjoint reference pair by $A_0$ and put $B_0={\cal L}-A_0$. On the two vertical cuts the identity
\begin{equation}
 (z-{\cal L})^{-1}-(z-A_0)^{-1}
 =(z-{\cal L})^{-1}B_0(z-A_0)^{-1}
 \label{a:resdiff}
\end{equation}
gives an integrable bound $C(1+|\Im z|)^{-2}$ independent of the weight and cut. Closing the contour at large imaginary height gives uniformly bounded spectral projections $P_{jmn}$. We take $P_{jmn}=0$ when $M>2^j$. For fixed $m,n$ and fixed imaginary part the reference resolvent tends strongly to zero on the moving cuts. Indeed this holds on every finite reference eigensum and the cut resolvents are uniformly bounded. Dominated convergence in Eq.~\eqref{a:resdiff} now shows that the two projections differ by an operator tending strongly to zero. The reference projections tend strongly to the identity. Orthogonality of the torus weights and the uniform bound extend this conclusion to the full space. This proves completeness before any norm equivalence is used.

Take nested cuts and set $Q_{jmn}=P_{jmn}-P_{j-1,mn}$, including the lowest finite part in the first band. Inside a cut, integrate Eq.~\eqref{a:resdiff} with the factor $z^k$ on a rectangle of height $2R$ and use the spectral theorem on the reference term. This bounds the $k$th power on a retained band by $C_k R^k$. For the exterior estimate integrate the same difference between two cuts with $z^{-k}$ and let the outer cut tend to infinity. The reference exterior part is $O(R^{-k})$ by self-adjointness. The integral of the difference has the same bound. No inverse at zero is taken. For omitted weights $M>R$ use angular differentiation. Applying these estimates also to the adjoint gives $\|Q_j\Delta_l\|+\|\Delta_l Q_j\|\le C_N2^{-N|j-l|}$ for reference dyadic projections $\Delta_l$ and successive differences $Q_j$ of the cuts. Summing this geometric bound in either order yields
\begin{equation}
 \|f\|_{{\cal B}^l}^2\asymp\sum_{j,m,n}2^{2jl}\|Q_{jmn}f\|_{{\cal B}^0}^2 .
 \label{a:clusters}
\end{equation}
In particular for $f\in{\cal B}^{l+s}$, $s>0$, the omitted bands above $j=J$ have norm at most $C_{l,s}2^{-sJ}\|f\|_{{\cal B}^{l+s}}$ in ${\cal B}^l$. To see this apply the lower inequality to the omitted sum and use disjointness of the spectral projections. The upper inequality with exponent $l+s$ then gives the bound. Only entire clusters can be omitted in this argument. The estimate places no bound on the condition number of an individual eigenvector inside a cluster.

The second estimate carries the sum through the exterior. Put $u=x-x_+$. In the cyclic frame self-adjoint for the constant indefinite form of the radial pencil, the timelike horizon kernel has a positive orthogonal complement. Let $\lambda_j>0$ be the two other eigenvalues of $X(x_+)$, $L=(u+\lambda_1)(u+\lambda_2)$ and $S=\sqrt L$. For spatial covectors at bounded frequency write $c,b_j$ for the cyclic components in this frame, the timelike one divided by $2\sqrt h$. In ingoing coordinates the scalar principal symbol is $P=4huL\xi^2+8hSc\xi+K+\sum_j b_j^2/(u+\lambda_j)$, with $K$ the positive angular symbol above. There is no time momentum in the spatial principal part. For $0<\epsilon<\min\lambda_j$ direct differentiation gives
\begin{equation}
 H_P[-(u+\epsilon)S\xi]+SP
 =S\left[K+4h\epsilon L\xi^2+
 \sum_j\frac{(\lambda_j-\epsilon)b_j^2}{(u+\lambda_j)^2}\right].
 \label{a:escape}
\end{equation}
In particular the cross term disappears at the horizon itself. The positive commutator with this multiplier controls the spatial derivatives on finite cylinders. To absorb first-order matrix couplings commute first with sufficiently many radial derivatives. The derivative of the radial quadratic coefficient contributes a positive multiple of the normal energy near the horizon. Away from it one uses an increasing multiplier weight along the escaping flow. The inner cutoff can be put just inside the horizon, where the additional cutoff symbol is proportional to $K+\sum b_j^2/(u+\lambda_j)-4huL\xi^2>0$. The remaining lower norms are absorbed at large $M$ by the two circle derivatives. This gives a uniform estimate at bounded complex frequency, so only finitely many weights need a Fredholm correction.

Finally solve first on a boundary collar and cut this solution off before a fixed compact interior cylinder $K_0$. The commutator forcing lies in a closed annulus where the stationary spatial part is elliptic. Conjugating the collar energy by $e^{\alpha M d}$, with $d$ increasing across that annulus and $\alpha$ small, absorbs the cost $O(\alpha^2 M^2)$ in the angular energy. Thus the forcing is exponentially small with all fixed derivatives. Applying Eq.~\eqref{a:escape} and the boundary estimates to the correction gives, at regular frequencies,
\begin{align}
 {\cal U}&=\chi_b V_b+{\cal U}_g,\qquad {\cal R}_\partial=R_b+R_g,\nonumber\\
 \|{\cal U}_{mn} f\|_{H^l(K_0)}+\|(R_g)_{mn} f\|_{H^l}&\le C_{l,q}e^{-\alpha M}\|f\|_{{\cal B}^{-q}},\qquad
 \|{\cal R}_\partial f\|_{H^l}\le C_l\|f\|_{{\cal B}^{l+20}} .
\end{align}
The loss of twenty derivatives allows tangential differentiation of the lift through the normal coefficients and the Ward projections. It keeps the local collar response $R_b$, which has no exponential bound.

\lead{Matching and poles}
Uniqueness at a regular frequency gives $\mathbb D{\cal U}={\cal U}D_\partial$ modulo gauge. Each cluster in Eq.~\eqref{a:clusters} can therefore be solved by taking its finite chains in Eq.~\eqref{a:deform}, imposing both axis conditions and future regularity and matching the full source. To invert the expansion, take the boundary trace of the field, pass to the source quotient, and apply the same cluster projections. The estimates prove unconditional convergence for smooth sources, on compact interior cylinders including the horizon and in the smooth topology of the response. Conversely a homogeneous finite kernel is invariant under the symmetry, and hence splits into finite chains obtained by the same two line equations.

For example, the response from bands above $J$ is bounded in $H^l$ by $C_{l,s}2^{-sJ}\|f\|_{{\cal B}^{l+20+s}}$ at a regular frequency. This follows by applying the response estimate to the omitted source, without taking an absolute sum over individual eigenvectors.

At a physical pole let $A(\omega)$ be the reduced boundary matrix and $b$ the forcing after eliminating the invertible block. Solvability at the center requires $w^\dagger b=0$ for every $w\in\ker A^\dagger$. One may then add $\ker A$. To compute frequency chains solve $\sum_{i=0}^j A^{(i)}(\omega_*)v_{j-i}/i!=0$, retaining the frequency dependence of the boundary representative and of the shift $\mathcal P_*$. These derivatives are independent of the separation-label derivatives. Contour integration of the regular inverse on a surrounding circle recovers the finite-rank principal part~\cite{GohbergSigal,Gannot}. This is a fixed-frequency expansion. Time evolution in AdS involves an additional spectral problem~\cite{GreenAdS}.

\section{Matter couplings and the polarization count}\label{SM:Matter}

\lead{What is held fixed}
Consider a two-derivative Abelian theory with a specified consistent STU truncation, transverse coordinates $U\in\mathbb R^r$ and Fayet--Iliopoulos covector $V=(1,1,1,0,\ldots,0)$. In conventions adapted to Eq.~\eqref{a:action}, very special real geometry~\cite{GSTGeometry,GSTGauging,deWitVanProeyen,CeresoleDallAgata} gives
\begin{align}
 {\cal N}&=X_1X_2X_3-\tfrac12\sum_i X_i U^t P_iU+\tfrac16 D(U,U,U),\qquad
 {\cal N}=1,\qquad {\cal G}_{IJ}=-\partial_I\partial_J\log{\cal N},\nonumber\\
 g_{\rm sc}&={\cal G}_{IJ}\dd X^I\dd X^J\big|_{{\cal N}=1},\qquad
 {\cal V}=2h[(V\cdot X)^2-V^t{\cal G}^{-1}V] .
\end{align}
Here $X_i=\X_i$ on the embedded solution and $D$ is any purely transverse symmetric cubic. The Chern--Simons coefficients are the third derivatives of ${\cal N}$. We assume a positive kinetic region including the exterior. Normalize the vacuum transverse metric to the identity. Then $P_i=P_i^t$ and $\sum P_i=I_r$, without a sign assumption on individual eigenvalues.

At $U=0$, ${\cal N}_A={\cal G}_{iA}=\partial_A{\cal G}_{ij}=0$ for transverse $A$. The same holds for $\partial_A{\cal G}^{ij}$. Since $C_{Aij}=V_A=0$, the transverse equations vanish for every longitudinal configuration. Differentiating this statement kills the mixed Hessian. The cubic $D$ affects a derivative of the transverse metric, but both transverse gradients and field strengths vanish in the background. In the inverse-metric term of the potential it first enters between two off-diagonal factors of order $U$, hence at cubic order. This is why different theories give precisely the same background and longitudinal waves.

\lead{The part of the Hessian probed by an extra wave}
Write $\varphi=\delta U$, $f=\dd B$ and $v=\varphi/\Omega$. Put $J_n=\sum_i s_i^{-n}P_i$, $J=J_1$. The common physical kinetic matrix is $\Omega J$. The scalar--vector mixing in the physical action is $\varphi^t Z:f$ with $Z=\sum_iP_i\X_i\sum_{j\ne i}\F_j/(2\X_j)$. The topological term is $B^t\wedge(\sum_iP_i\F_i)\wedge f/2$. These are different combinations of the background fields.

For a pure direction of type $k$ let $i,j$ be its complement. Put $L_k=s_i s_j$, $Z_k=(s_i\F_i+s_j\F_j)/2$, $l_k=1/s_k$. Its two equations in the coordinates of Sec.~\ref{SM:Fields} are
\begin{align}
 E_{v,k}&=\partial_a(L_kG^{ab}\partial_b v)+m_k v+l_k Z_k^\sharp:f,\nonumber\\
 E_{B,k}^{\,a}&=\partial_b[l_k(f-2vZ_k)^{\sharp\,ba}]+\beta[abcde]\F_{k,bc}f_{de},\\
 m_k&=\tfrac{s_i+s_j}2(\partial_xG^{xx}+\partial_zG^{zz})
 -\tfrac{(s_i-s_j)^2}{2L_k}(G^{xx}+G^{zz})+2h(s_i+s_j)L_k-l_k Z_k^\sharp:Z_k.\nonumber
\end{align}
For example, on this direction parametrize the scalar constraint by replacing $X_i,X_j$ by $X_i\cosh(u/\sqrt2),X_j\cosh(u/\sqrt2)$ and setting $U=\sqrt{2X_i X_j}\sinh(u/\sqrt2)$. Then $u=\sqrt{L_k}v$ to first order. Expanding the kinetic term gives the first two mass terms after integration by parts. Expanding the potential gives the third. For the full matrix multiply each pair of rows by $P_k$ and add, then add to the scalar row
\begin{equation}
 4hP^2(J_3-J_2J^{-1}J_2)v .
 \label{a:schur}
\end{equation}
Indeed the second variation of the inverse is $2{\cal G}^{-1}\delta{\cal G}\,{\cal G}^{-1}\delta{\cal G}\,{\cal G}^{-1}-{\cal G}^{-1}\delta^2{\cal G}\,{\cal G}^{-1}$. Its intermediate transverse block gives the ordered product in Eq.~\eqref{a:schur}. Commuting the factors would lose information.

For $e_i=e_j=\epsilon=\pm1$, $e_k=1$, use Eq.~\eqref{a:T} and its $h_i,c_{ij},r$ to form
\begin{align}
 (K_\epsilon\Psi)_v&=\frac{\epsilon}{4P}{\cal T}^\sharp:(f-vZ_k)+(h_i+h_j+2c_{ij})v,\nonumber\\
 (K_\epsilon\Psi)_B&=\tfrac12{\cal Q}_{\cal T}(f-vZ_k)+\tfrac\epsilon2{\cal T}G(\dd v+v\,\dd\log\sqrt{L_k})
 -\epsilon s_k(s_i+s_j)r v .
 \label{a:pure}
\end{align}
The coefficient $c_{ij}$ is constant because $l_j-l_i$ in Eq.~\eqref{a:T} is constant. Applying Eq.~\eqref{a:rec} gives $K_\epsilon\G=0$, $EK_\epsilon=K_\epsilon^\dagger E$, and the two maps commute modulo the equations and gauge. At $h>0$ their squares obey
\begin{equation}
 \rho_-\left(K_+^2+\partial_{R_+}^2/h\right)
 \equiv\rho_+\left(K_-^2+\partial_{R_-}^2/h\right).
\end{equation}
The common subtraction used in Eq.~\eqref{a:sq} removes the apparent pole at $h=0$. At fixed first label there are eight initial data, since the six fields have one gauge freedom and the first label fixes half of the second-label data. The two signs of the other label give four each. Taking $\chi=L_kv$ in the transverse row construction gives the two line systems. To check regularity at a moving divisor, multiply the scalar equation by $1/L_k$ and use the vector curl equation to eliminate its normal derivative. The allowed scalar pole at $s_i=0$ or $s_j=0$ is at most simple and is removed by $L_k$. At $s_k=0$ the combination $f-2vZ_k$ in the divergence fixes the polar part of the curl. The scalar is regular. These are the pure rows for which the additional term in Eq.~\eqref{a:schur} vanishes. The measured columns are $v,\dd v,f$. A potential representative is obtained from $\iota_{\partial_{c^\alpha}} f/p_\alpha$ at a nonzero cyclic weight.

\lead{What is counted}
We compare solutions within a class fixed before counting any modes. A scheme fixes finitely many base charts and, in each, a finite list of mixed functions. For a given mode choose one chart and write each physical component as a sum of at most $N$ terms
\begin{equation}
 g_\ell(x,z)\,a_\ell(x)b_\ell(z),\qquad
 H_\ell(x,z,G_1,\ldots,G_b,g_\ell)=0,\quad \deg H_\ell\le D_0 .
 \label{a:scheme}
\end{equation}
The polynomial must be nonzero after substitution as a polynomial in its last argument. Its numerical coefficients and both one-variable factors can depend on the mode. The list, $N$ and $D_0$ cannot grow with the Taylor order. A finite set of derivatives can be included by enlarging the list once. Each mode solves the field equations. We use the analytic class with single-valued meromorphic lists on a common complex algebraic open set for the continuation argument below. Finite algebraic sheets are harmless. For the converse we require the following uniformity. After reduction to line systems on each algebraic rank stratum, the evaluated physical rows and their derivatives have bounded pole order at moving mixed divisors in the parameters. The bound is independent of derivative order. The line systems and the mixed coefficients must continue along the paths used for the block under consideration, including nearby regular deformations. We first use the radial and angular coordinate lines. Section~\ref{SM:Source} treats changes of those lines for the single-multiplet example. Allowing arbitrary mixed functions of a continuously varying label would let the mixed coefficient itself be a two-variable solution.

Let $d_M$ denote the generic dimension of the span of the order-$M$ physical jets produced by a fixed scheme at a regular point. Generic means the maximal rank attained on a Zariski dense set of cyclic weights at that order. Simultaneous generic conditions over all orders require a countable intersection. For the unrestricted problem, at first order there are $3n_0-6g_0=3d$ data where $d=n_0-2g_0$. At order $j\ge2$ the new count is
\begin{equation}
 n_0(j+1)-n_0(j-1)+g_0(j-2)-g_0(j+2)=2d .
\end{equation}
The third term restores the differentiated Noether identities. Hence a full polarization contributes $2M+1$ data for $M\ge1$, and we define
\begin{equation}
 n_{\rm sep}=\sup_{\cal S}\limsup_{M\to\infty}\frac{d_M({\cal S})}{2M+1}.
 \label{a:countdef}
\end{equation}
\lead{How the separated columns fill the physical jets}
Freeze the principal equations at an ordinary point. Scale the cyclic covector by $L$ and divide each derivative of order $j$ by $L^j$. In a complex orthonormal frame normalize the non-null cyclic covector to $(1,0,0)$ with the first direction timelike. The null cone then cuts the base in $k=(\cos\theta,\sin\theta)$. A basis of the transverse screen consists of the two unused cyclic directions $e_1,e_2$ and the base vector $n=(-\sin\theta,\cos\theta)$.

The dependence of $n$ on direction matters when one counts derivatives. For a vector amplitude $A$, the two cyclic components are already gauge invariant in this frame. For its remaining amplitude $A_n$ the three curl components with indices $0x,0z,xz$ give
\begin{equation}
 -\sin\theta\, A_n,\qquad \cos\theta\, A_n,\qquad A_n
\end{equation}
in a transverse representative. The same calculation applies to each mixed metric row $H_{a\mu}$, $a=1,2$, since the derivative in direction $e_a$ vanishes. The three entries of $H_{ab}$ with $a,b=1,2$ are gauge invariant and the screen trace fixes $H_{nn}$. This accounts for all five graviton amplitudes. The scalars need no projection at principal order.

For $M\ge1$ the curls and their derivatives through order $M-1$ therefore test every harmonic through degree $M$ on the corresponding amplitude. The directly visible components do so by differentiation through order $M$. At $N$ distinct points of the conic the resulting rank is $d\min(N,2M+1)$. Indeed multiplication by $e^{\ii M\theta}$ turns the evaluation matrix for each amplitude into a Vandermonde matrix. The unrestricted jet count supplies the matching upper bound. The test in \texttt{tests/screen\_rank.py} computes this rank by adjoining the waves to the gauge columns before taking the quotient.

A generic value of the quadratic separation constant picks four points on the conic. Use both signs of the corresponding first-order label. At each point the first-order symbol $K$ on the screen satisfies $K^2=\beta^2 I$ with $\beta\ne0$ by the square identities. The two projectors $(I\pm K/\beta)/2$ sum to the identity, so the two signs together supply the entire screen. For $k_0$ distinct generic quadratic values this gives $N=4k_0$.

To return to finite $L$, use the paired equations of Sec.~\ref{SM:Separation} with the first-order labels scaled by $L$. In the scaled jets their coefficients tend to the frozen ones. For each sign the frozen pairing has the same rank as the ordinary finite system by the symbol count and the absence of stabilizers at nonzero cyclic weight. A nonsingular minor thus lifts the plane-wave data to nearby paired jets, and prolongation realizes them by actual solutions. The joint projections express each such solution as a sum of separated columns. The nonzero interpolation minor, computed with the gauge columns included, persists for large finite $L$. Taking $4k_0\ge2M+1$ proves the lower bound for STU and each pure transverse direction. Only the number of modes in the sum grows with $M$.

\lead{An upper bound from polarization transport}
The converse has three steps. A bounded product formula gives two finite line systems. Positive growth of the physical jet span forces a family of characteristic directions in their high-frequency limit. Finally, transport along such a family must respect the finite branching allowed by Eq.~\eqref{a:scheme}. The argument applies to the stated analytic class and does not require a prescribed choice of symmetry generator. Work on a common invariant species block of dimension $r_0$. On a noncharacteristic cut the free data are $8r_0$ functions of one variable. One can eliminate the normal potential by gauge, the Gauss equation by one cyclic component at nonzero weight and the remaining pure gradient by the same cyclic gauge. Equivalently use $v,\dd v,f$ and retain their first-order curl and divergence constraints.

\lead{Reduction to line systems} Write a column as $B(x,z)a(x)$ and choose a maximal nonsingular evaluation minor of $B$ over a finite set of latitudes and components. Dependent columns can be eliminated over functions of $x$ by the same evaluation. The inverse expresses the surviving factors through values of the actual field. Repeat in the other direction. In a wave equation for the visible fields the leading matrix for the highest pure $x$ derivatives at those latitudes is this same minor times the nonzero normal symbol. For a closed higher-order system use its scalar principal power. Solving gives a finite line system, with the values of the other factors and their finitely many derivatives at the samples treated as constants. This works separately on each rank stratum. Include the two initial columns in a tensor product and restrict to the kernel of the original equations and their derivatives. Only finitely many independent rows are needed on each stratum because the initial space is finite. Clearing denominators and repeating on vanishing minors terminates by the descending chain condition on algebraic parameter sets. This is the reason for bounding the algebraic degrees.

\lead{Moving poles} Bounding the order of a line system does not bound the span as its constants vary. Regard differentiated evaluation rows as functions of these constants and of $p$. At a moving pole in the constants depending on just one base variable, differentiate first in the other direction, which preserves the pole order. The original equation then reduces all higher normal derivatives to a fixed list, without a spectral denominator. At a pole moving in both variables the two line matrices are regular at its generic point. A noncharacteristic polar part is annihilated by comparing the leading normal derivative. In the analytic class a mixed characteristic would continue along a straight complex characteristic of the isothermal base. Equivalently at a local moving root $\lambda=b(x,z)$ expand the coefficients in two formal displacements. The first term of the defining polynomial at fixed $\lambda=b$ is proportional to $b_x\,\delta x+b_z\,\delta z$. If the hypersurface is characteristic, its leading singular coefficient obeys homogeneous tangential transport. In the product of two ordinary line systems the common horizontal initial columns continue regularly across the mixed hypersurface. The physical comparison is made on that horizontal subspace, before differentiating any singular basis for its kernel. The remaining exceptional case of an invariant characteristic divisor requires a separate continuation test. For the meromorphic argument we take the ordinary charts in which the mixed spectral pole orders of all evaluated rows are bounded. This condition is automatic for mixed algebraic coefficients with denominators independent of the spectral parameters and regular line matrices at the generic mixed divisor.

\lead{From rank growth to a ray} Choose independent spectral coordinates on a rank stratum and work in a finite algebraic extension of their rational function field. The field of coefficients consists of meromorphic germs in the base variables. If all differentiated rows have a common pole bound, including at infinity, the span over the coefficient field is finite. To see this take traces against a dual basis of the finite extension. This adds a fixed divisor. Clearing it leaves polynomials of uniformly bounded degree. Conversely, unbounded rank requires an unbounded pole order. Moving divisors have already been treated. At a divisor fixed under the base derivatives, a monic recurrence with integral coefficients preserves a pole bound under iteration. Hence some coefficient $a_j$ of a minimal monic scalar differential relation of order $s$ must have a pole there.

Scale $p=P_0/\epsilon$ and use an independent indeterminate $\mu$. Take the field norm of
\begin{equation}
 \mu^s+\sum_{j<s}\epsilon^{s-j}a_j\mu^j .
\end{equation}
The order of each conjugate at a spectral divisor equals the minimum of the orders of its coefficients because $\mu$ is independent. Monicity makes every such order nonpositive. A genuine pole therefore survives in the norm. After canceling common factors restrict the independent spectral coordinates to a generic affine line with coordinate $l$. A finite pole survives by a transverse intersection outside the numerator zeros. For a pole at infinity choose a direction where the leading homogeneous terms survive. This cut is made in the independent coordinates and need not be a straight line on the algebraic cover.

Here is the zero and pole argument on that line. Let $k$ be the algebraic closure of the constant field generated by the scaled cyclic parameters, excluding $\mu$ and the base variables. Expand all zeros and poles of the norm in Puiseux series in $\epsilon$, with multiplicities. A point with all coefficients in $k$ can be a pole but cannot be a zero, by monicity in $\mu$. This includes infinity. For each remaining point retain the finite prefix $l_<$ preceding its first coefficient outside $k$, say at exponent $\beta$. Substitute
\begin{equation}
 l=l_<(\epsilon)+c\,\epsilon^\beta
\end{equation}
with $c$ independent. A factor belonging to this prefix contributes its multiplicity at the corresponding value of $c$ to the first nonzero coefficient of the norm. A different prefix contributes nothing at that value. If all contributions outside $k$ canceled for every prefix, the divisor on the projective line would contain a pure spectral pole with no compensating net zero. This contradicts degree zero. Thus for some prefix the leading coefficient has a zero or pole in $c$ that depends on the base or on $\mu$.

In a cyclic basis, rescale successive derivative rows by the steepest Newton slope. Split the distinct leading eigenvalues by solving the off-diagonal Sylvester equations at successive orders. For a repeated eigenvalue subtract its scalar part and continue with the lower slope~\cite{PutSinger}. In each direction only the negative powers of the formal parameter enter the phase. A pair of such phases with a nonzero physical column must be null at highest order. Indeed away from the cone the principal gauge-fixing equations are invertible, followed by the gauge-fixed principal field equations. This would leave a pure gauge.

For an exponent larger than one, the cyclic momentum drops out. The two leading line momenta $U(x,c)$ and $V(z,c)$ then solve the base null equation. Their ratio is one of the two metric roots and is independent of $c$. Hence $\partial_c\log U=\partial_c\log V$ is independent of both coordinates. After normalization at an ordinary $c_0$ these factors can have zeros or poles in $c$ only at constants of the base differential field. In the norm polynomial their leading factors are independent of $\mu$. A slope less than one contributes only a power of $\mu$. If all slope-one factors $\mu-U$ were independent of $c$ as well, dividing the leading norm by its value at $c_0$ would give a rational function of $c$ constant in the base and in $\mu$. This contradicts the first escaping coefficient, which depends on the base or the indeterminate $\mu$. Thus a moving factor occurs at slope one. On this scale the original principal equation forces
\begin{equation}
 k_x=k_x(x),\quad k_z=k_z(z),\quad
 4D k_x^2=C-p_\eta^tX^{-1}\Lambda p_\eta,\qquad
 4Y k_z^2=-C-p_\eta^t W^{-1}\Lambda p_\eta .
 \label{a:scan}
\end{equation}
The varying label sweeps an open part of the conic. A change of web requires a second quadratic integral for the Jacobi metric. Section~\ref{SM:Source} gives the test that fixes this web for the example used in the Letter.

\lead{Preserving the number of amplitudes} Localize the tangential derivative on the cut by inverting its nonzero differential polynomials. If the evaluated physical rows have rank $l$ there, their order-$M$ span has dimension $lM+O(1)$. Indeed choose $l$ independent rows. Each remaining generator modulo their span is killed by a nonzero ordinary differential polynomial. All its high derivatives therefore reduce to a finite list, and differentiating the independent rows increases their order by one. On the principal layer the two radial roots in Eq.~\eqref{a:scan} are conjugate over the rational field of the tangential momentum, so $l$ is even and each root carries $l/2$ columns. In taking a leading amplitude one must preserve this rank. Choose pivot columns by least order in $\epsilon$, divide out common powers and reduce modulo $\epsilon$. For two lattices $L,N$ in the same finite meromorphic space use the images of $L\cap\epsilon^j N$ in $L/\epsilon L$ and $N/\epsilon N$, dividing by $\epsilon^j$ in the second projection. The successive quotients are isomorphic by the common representatives. Their ranks sum to the original rank. The next transport operator $(\epsilon\partial_x-k_x)/\epsilon$ preserves these quotients after removing the phase, since the leading roots have been split. Thus the comparison concerns actual physical transport, even when the first leading columns are dependent.

\lead{A moving kinetic zero}
Suppose $t=t_*$ is a regular point of the background with $P(t_*)\ne0$ and $J(t_*)$ has an $m$-dimensional kernel with projection $\Pi$. On an ordinary root take $\Pi P_i\Pi=c_i\Pi$ and $\Pi J'\Pi=j\Pi$ with $j=-\sum c_i/s_i^2\ne0$. Evaluations in the following residue are at the root. The Schur complement gives $J^{-1}=\Pi/[j(t-t_*)]+O(1)$. Write
\begin{equation}
 a_i=c_i/(s_i j),\qquad {\cal U}=\sum_i a_i s_i\F_i,\qquad
 \delta=\dot x+\dot z,\qquad A=|{\cal U}Gk|_G^2/P ,
\end{equation}
using the Hamiltonian $k^tGk/2$. After the common optical expansion is removed, transport in $y=t-t_*$ is
\begin{equation}
 \frac{\dd a}{\dd y}=-\frac1{y\delta}
 \begin{pmatrix}I_m\otimes(\delta I_4/2+T)&*\\0&0\end{pmatrix}a+O(1)a,\qquad
 T^2=-A I_4/4 .
 \label{a:res}
\end{equation}
For clarity, the diagonal half comes from differentiating the kinetic coefficient in the divergence. The scalar--vector term contracts ${\cal U}$ with the ray, while the Chern--Simons term rotates the transverse three-vector about that contraction. In an oriented orthonormal screen, up to a constant sign choice, twice the skew part acts by $(s,v)\mapsto(-w\cdot v,sw+w\times v)$ with $w^2=A$. Squaring this map proves the stated identity. There are $4(r_0-m)$ zero exponents and two exponents
\begin{equation}
 \mu_\pm=\tfrac12(1\pm\sqrt{-A}/\delta)
 \label{a:expo}
\end{equation}
of multiplicity $2m$ each. The pole lies on a complex continuation of the equations. No physical kinetic coefficient vanishes outside the horizon.

The factors of a product transport are regular on a sufficiently small transverse loop about a generic point of this oblique divisor. Its two line coordinates encounter no singularity there. A single-valued meromorphic multiplier returns to its initial value, and an algebraic multiplier returns after a bounded number of circuits. The two eigenvalues $\exp(-2\pi\ii\mu_\pm)$ of physical transport have no such property when $A/\delta^2$ varies with the ray. Hence only the unit eigenspace can contribute. For any one such root this gives at most $4(r_0-m)$ polarizations. For one mixed species it gives zero. We have compared monodromy of amplitudes, not the scalar Hamilton--Jacobi equation.

\lead{Matrix weights and the scope of the count}
Set $V_i=\bigcap_j\ker(P_j-\delta_{ij}I)$. Real symmetry makes these subspaces orthogonal and reducing. Their orthogonal complement can be split into common irreducible blocks. On an ordinary block the preceding loss is strict. One sufficient condition for excluding the whole block is that its physical transport has no proper real parallel orthogonal projection meromorphic in the base and rational in direction. To see this, take the sum of the images of all continued leading columns and their reflection conjugates at a real point. A finite subset spans this sum. Transport them all down the same path to the same kinetic zero. They lie in the same unit eigenspace, so their sum is proper. Continuation permutes the summands. For a matrix of independent real columns $B$ and positive physical screen pairing $M$, the orthogonal projection $B(B^t MB)^{-1}B^t M$ is therefore single valued and parallel. Its direction dependence is rational after summing the algebraic conjugates. This contradicts the stated irreducibility condition. Irreducibility of the three constant matrices by itself would not justify this last step.

On the domain where each nonpure block passes this transport test and the regularity tests above one obtains
\begin{equation}
 n_{\rm sep}=16+4\sum_i\dim V_i,\qquad
 n_{\rm sep}=16+4r\quad\Longleftrightarrow\quad
 P_iP_j=\delta_{ij}P_i .
 \label{a:sum}
\end{equation}
The second continuation below removes the parallel-projection condition for the distinct-shift AdS family. Scalar blocks already admit a shorter argument. In particular mutually commuting symmetric weights reduce by a single orthogonal change of basis. On each line $j(t)=\sum c_i/(t+q_i)$. Its numerator over the distinct supported poles has degree one less than the number of poles, with leading coefficient one. At generic distinct shifts every mixed line has an ordinary zero, whereas a pure line has none. Thus Eq.~\eqref{a:sum} is an exact count there with no assumption on irreducible matrix transport. For the full-growth test one ordinary zero already rules out full rank. An independent check on the positive case is $J^{-1}=tI+\sum_i q_iP_i$. Conversely for distinct shifts this affine inverse implies $(\sum_jq_jP_j)P_i=q_iP_i$ by residues. Orthogonality and $\sum_i P_i=I$ give the projections.

If both $q_i$ and the actual two-form $\F_i$ agree in a group, replace its weights by their sum in these tests. The kinetic, mixing and topological terms all agree, including Eq.~\eqref{a:schur}. For $q_1=q_2\ne q_3$ and $\F_1=\F_2$ the two weights $I-P_3,P_3$ commute, and the count is $16+4\dim\ker[P_3(I-P_3)]$ at ordinary roots. For three identical pairs all directions are pure. Opposite fluxes at equal shifts keep distinct topological couplings. They cannot be combined by inspecting $J$. Losses at different roots of the same block cannot simply be added. We next examine a signed collision, then remove the parallel-projection hypothesis for distinct AdS shifts by comparing two paths.

\lead{A signed collision}
One can see the need for a signed test even with a single extra multiplet. Let $s_1=s_2=s$, $s_3=s+d$, $d\ne0$, $\F_1=-\F_2\ne0$, and let the weights be $((1+\gamma)/2,(1-\gamma)/2,0)$. Now $J=1/s$ for every $\gamma$. To compute transport at $s=0$, use $U=-\iota_{\partial_x}F_1$ and $V=\iota_{\partial_z}F_1$ as two cyclic coframe rows, with $F_i=s_i\F_i$. Complete them by a regular independent cyclic row. In fact $U=A_1$ and $V=\partial_z(s A_1)-A_1$, so $\dd U=F_1/s=-\dd V$. The inverse optical metric in this frame has a finite nondegenerate limit at an ordinary collision. Denote the difference of the first two dual vectors by $n$. On the divisor $g(n,n)=-1/d$ and $k(n)=0$. Write $a=\iota_{Gk}F_1$ and $c=\iota_{Gk}F_3$ as screen covectors. Contracting the metric in Eq.~\eqref{a:bg} in this frame gives $a\cdot c=0$ and $c^2+a^2=-d\dot s^2$. The singular connection term from $\dd U$ and $\dd V$ is $(a^\sharp n^\flat-na^t)/2$. Its screen action is $-J_c/(2\sqrt d)$, with $J_c$ the oriented cross product about $c^\sharp$. The topological term adds $\gamma J_a/(2\sqrt d)$. For $w=(c-\gamma a)/(2\sqrt d)$ the residue in $s$ on the normalized scalar $\sqrt P v$ and the vector is therefore
\begin{equation}
 -\tfrac12 I_4+\frac1{\dot s}\begin{pmatrix}0&w^t\\-w^\sharp&-J_w\end{pmatrix},
 \qquad \mu_\pm=-\tfrac12\pm\tfrac12\sqrt{1+(1-\gamma^2)a^2/(d\dot s^2)} .
\end{equation}
At a general point the two exponents vary when $\gamma^2\ne1$. For instance one may approach a tangent ray with $\dot s=0$ and $a^2\ne0$. Such a direction exists whenever the restriction of $a^2$ to the tangent null cone is nonzero, an ordinary algebraic condition. The same finite-sheet test then excludes all four polarizations on this line. At $\gamma=\pm1$ the exponents are $0,-1$ and the pure construction applies. Thus the sign can change the count even when the entire function $J$ is held fixed.

\lead{Noncommuting couplings on the three-charge AdS family}
At an ordinary kinetic zero the residue tests only the species in its kernel. The surviving spaces at different zeros are measured in different frames. To compare them we use two continuations based at the same ray. We give the argument for distinct shifts in AdS in the analytic class above. The continuation needed here is along the finite paths specified below, including their deformations at nearby regular cyclic weights. The single-variable systems must be ordinary on the projections of the small transverse loops, and the mixed coefficients meromorphic up to finite branching there. For rational reconstruction these conditions follow by avoiding the finite set of line singularities. No assumption on parallel projections is needed in this version.

Use AdS units $h=1$, translate the origin of $t$ so that $\sum q_i=0$, and write
\begin{equation}
 \langle l\rangle=\sum l_i P_i,\qquad
 {\cal V}(l)=\langle l^2\rangle-\langle l\rangle^2 .
\end{equation}
Products inside angular brackets are componentwise. We show that positive growth on a transverse block requires, for a real interval of auxiliary parameters $m_0$, a common nonzero species vector $v$ satisfying
\begin{equation}
 \langle c\rangle v=\mu_0 v,\qquad {\cal V}(q\pm c)v=0,\qquad c_i^2=q_i^2+m_0 .
 \label{a:joint}
\end{equation}
Only one sign is needed. Here $c$ is an interpolation vector, unrelated to the cyclic coordinates. The first equation comes from varying a period and the second from a loop enclosing the finite singularities. We derive both because a kernel of ${\cal V}$ alone need not contain a pure direction.

\lead{Transport on a rational curve}
Put $p=p_\eta$ in Eq.~\eqref{a:scan}, $u=\dot x$, $w=\dot z$, $d=(u+w)/2$. The complex scalar plus three-vector screen can be identified with two-by-two matrices by using the scalar as the identity component and the three quaternion units for the vector. Left and right multiplications commute. Denote the action on the right factor of a two-form $F$ by ${\sf T}(F)$, normalized by ${\sf T}(F)^2=-|FGk|_G^2 I/(4P)$ with the orientation in Eq.~\eqref{a:res}. In the scalar normalization $\sqrt P v$, subtraction of two pure transport equations gives ${\sf T}(F_i-F_j)$. The divergence contributes the kinetic derivative. Thus the block connection, writing $\nabla_1$ for the pure orthogonal transport with its kinetic derivative removed, is
\begin{equation}
 \nabla_1+\tfrac12 J^{-1}\dot J+\sum_i (J^{-1}P_i/s_i)\otimes{\sf T}(F_i-F_1).
\end{equation}
The left action is common to all species. In the rest of this calculation we use $\Lambda$ for the charge-difference matrix of Sec.~\ref{SM:Fields}, so $\lambda_i=\Lambda_{ii}$.

First take Carter constant $C=0$ and $p^t\Lambda p=1$. Put $b=\Lambda^{-1}{\bf1}$, $a=\sum p_i$, $c_i=\lambda_i p_i$, $c(t)=P\sum p_i/s_i$ and $T(v)={\sf T}(\sum v_i F_i)$. The following two traceless matrices define a moving basis for the right action.
\begin{align}
 H&=T(Sb)/a,\qquad E_0=P T(b)-c(t)H,\qquad K_i=E_0+c_i H,\nonumber\\
 H^2&=-I,\qquad E_0^2=\mathfrak h I,\qquad
 HE_0+E_0H=0,\qquad \mathfrak h=d^2+p^t(\ad S)\Lambda p .
\end{align}
The last scalar is constant along the ray by differentiating the two velocities in Eq.~\eqref{a:scan}. The symbol $E_0$ in this calculation denotes a spin matrix only. Interpolating the three ${\sf T}(F_i)$ at $s_i$ gives ${\sf T}(F_i-F_j)=K_i/s_i-K_j/s_j$, using $c(-q_i)=c_i$.

Here are details fixing the common, species-independent part of the right connection. Let $I(r,\epsilon)$ have cyclic rows $r^tW,\epsilon r^t X$ in its $\dd x,\dd z$ components. Then $F_i=I(-S^{-1}{\bf e}_i,-1)$. For two such forms, set $v=Sr$, $v'=Sr'$, $\epsilon_0=\epsilon\epsilon'$. At $C=0$ the half trace pairing of their right actions is
\begin{align}
 \frac1P\bigg\{&\det\Lambda\, (v\times p)^t\Lambda^{-1}(X+\epsilon_0 W)(v'\times p)\nonumber\\
 &-(r^t S\Lambda r')\left[p^t(\ad X+\epsilon_0\ad W)\Lambda p+
 (\epsilon+\epsilon')uw/4\right]\bigg\}.
\end{align}
This is obtained by polarizing the square of ${\sf T}$ and substituting the two velocities. It gives the three spin identities above. The pure symmetry symbol $L_i={\sf T}(I(\Lambda^{-1}(2{\bf e}_i-{\bf1}),+1))$ is parallel for its own transport by Eq.~\eqref{a:pure}. In the frame with $H,E_0$ constant, the pairing gives
\begin{align}
 L_i^2&=-(2p_i-a)^2 I,\qquad \partial_x(K_i,L_i)=\partial_z(K_i,L_i)=0,\nonumber\\
 s_i^2\left[\partial_\tau(H,L_i)\right]^2
 &=4\{\mathfrak h[(L_i,L_i)+(H,L_i)^2]-(E_0,L_i)^2\} .
\end{align}
Here $\partial_\tau=u\partial_x+w\partial_z$. To verify the derivative identity write $f=a s_i(H,L_i)$, $F_j^*=s_i\partial_j f-f$, $n=f^2-s_i^2a^2(2p_i-a)^2$. Multiplying out the pairing gives $F_x^*F_z^*=n$ and $u^2(F_x^*)^2+w^2(F_z^*)^2=(4\mathfrak h-2uw)n-4a^2s_i^2(E_0,L_i)^2$. These yield the displayed equation.

Thus $\dot L_i=\pm[L_i,K_i/s_i]$ by resolving along $H,E_0,HE_0$. Any common correction $B$ to $K_i/s_i$ must be parallel to $L_i$ for the positive sign, and $B+2K_i/s_i$ must be parallel to $L_i$ for the other sign. Two negative signs would force $L_i,L_j,{\sf T}(F_i-F_j)$ to be dependent. Their three Gram determinants are generically nonzero. One test uses $S=\diag(3,4,6)$, $p=(1,2,4)^t$ before normalization and $W=\Lambda\left(\begin{smallmatrix}1&2&3\\2&0&1\\3&1&2\end{smallmatrix}\right)$. At least two signs are positive, giving $B=0$. This determines a rational identity before specialization.

Impose $p^t Q\Lambda p=0$ as well. Interpolation now gives $p^t(\ad S)\Lambda p=t^2+m_0$ and the three squares in Eq.~\eqref{a:joint}. Conversely the squares give both constraints. Solving the two quadratic velocity equations gives
\begin{align}
 x&=A Z+x_0+\alpha/(A Z),\qquad z=B Z-x_0+\beta/(B Z),\qquad A+B=1,\nonumber\\
 \dot Z&=2\ii Z,\qquad t=Z+R^2/Z,\qquad R^2=\alpha/A+\beta/B,\qquad \mathfrak h=4R^2+m_0 .
\end{align}
Use $\sigma=\diag(1,-1)$, $J_s=\left(\begin{smallmatrix}0&1\\-1&0\end{smallmatrix}\right)$, $H=\ii\sigma$ and $E_0=\ii\sqrt{\mathfrak h}J_s$. The right equation and the fundamental solutions of the pure rows are
\begin{equation}
 \sum_i \frac{P_i}{s_i}\otimes\left(\partial_\tau+\frac{K_i-dI}{s_i}\right)\Psi_R=0,\qquad
 U_i=\sqrt Z\left(I+\frac{\sqrt{\mathfrak h}J_s+D_i}{2Z}\right),\qquad
 D_i=q_i I+c_i\sigma .
\end{equation}
Differentiation verifies the pure equations and $\det U_i=s_i$.

\lead{The finite loop}
Here $A,B$ are the two coefficients of $Z$ in the ray solution. Let $B$ approach zero in a sector. Generically $\beta\ne0$, so $|R|$ grows. Indeed $\beta=0$ requires a repeated root of $p^t(\ad W)\Lambda p$. In orthonormal cyclic coordinates this is a repeated eigenvalue of the compression of the angular matrix to $p^\perp$. The plane must then contain a null line of both the identity and that matrix. The angular matrix has three distinct eigenvalues, hence there are four such lines. Their orthogonal planes cannot cover the cone $p^tQ\Lambda p=0$. Even if a centered shift vanishes, the two planes of this cone have non-null normals.

In $y=Z/R$ take a small circle around $\ii$. It encloses one set of preimages of all finite $t$ singularities. The contour may be shrunk to the inverse image of a sufficiently large fixed $t$ circle as $R$ grows. Its projections then lie in bounded disks near large opposite $x,z$, with no turning points. Write $\bar U=\sum P_i\otimes U_i$, $B_i=(I\otimes U_i^{-1})\bar U$. Substitution of $\Psi_R=\bar U b_0$ and multiplication by $\bar U^t(I\otimes J_s)$ give
\begin{equation}
 \sum_i B_i^t(P_i\otimes J_s)(B_i\,\dd b_0+\dd B_i\,b_0)=0,\qquad
 B_i-I=\frac{[I\otimes(y I+J_s)^{-1}](\bar D-I\otimes D_i)}{2R}+O(R^{-2}),
\end{equation}
where $\bar D=\sum P_i\otimes D_i$. The first-order terms sum to zero. At second order a single differentiated second-order term integrates to zero. The product of first-order terms contains $-(y I-J_s)\dd y/(y^2+1)^2$ with residue $-\ii J_s/4$. Keeping the two matrix factors on opposite sides of $P_i$ gives the continuation in the frame at infinity,
\begin{equation}
 M_R=I+\gamma R^{-2}G_0+O(R^{-3}),\quad
 G_0=(I\otimes J_s)\diag({\cal V}(q+c),{\cal V}(q-c)),\qquad \gamma\ne0,
 \label{a:loop}
\end{equation}
where the diagonal blocks are ordered by spin. A common sign is removed by taking an even number of turns. The left factor is then the identity. Indeed on any pure row the right factor returns by the explicit $U_i$, and the full transport returns on all four polarizations by the pure product construction.

\lead{A second path acting on the same amplitudes}
We need the variation of transport along a common period of $x,z$. At $C=0$ both large circles have period $2\pi\ii/\kappa_0$, $\kappa_0=2\ii$. Write $X=xI+N_0$. The coefficient of $\dd x/x$ in $\partial_C(\dd x/u)$ at zero is
$-2(\tr N_0-6b_x/\kappa_0^2)/\kappa_0^3$ with $b_x=-p^t(\tr N_0-N_0)\Lambda p$. The angular expression has opposite sign and uses $M$ in place of $N_0$. Thus the period difference divided by $C$ at zero is a nonzero multiple of $p^tQ\Lambda p$. Its generic differential on $p^t\Lambda p=1$ is nonzero. The implicit function theorem supplies nearby $p(C)$ with exactly equal periods.

For a fixed large circle write its period transport as $P_{\rm per}=I+C W_*+O(C^2)$, taking an even multiple as above. The constant term is the identity since the normalized transport at $C=0$ is ordinary at $1/Z=0$. To compute the right contribution, first differentiate at fixed circle and then increase its radius. With $\zeta$ the exponential of the period-normalized parameter, $\zeta=Z$ at zero,
\begin{equation}
 \partial_C(x,z)|_0=2\zeta^2(A^2,-B^2)/\kappa_0^2+O(\zeta).
\end{equation}
The leading cyclic metric is $(xz/t)\Lambda^{-1}$. In an orthonormal frame the cyclic momentum has a fixed direction, so the leading metric rotation mixes only that direction with the base and drops out of the screen. The normalized species derivative is common at leading order since $J=t^{-1}I+O(t^{-2})$. Hence the right variation is $W_R=\sum_i P_i\otimes W_i$. To see its dependence on $c_i$, put $k_x=u/x,k_z=w/z$ temporarily. Contracting $F_i$ with the ray and dividing by $2\sqrt P$ gives the leading axial and transverse components
\begin{equation}
 c_i\frac{x k_z+z k_x}{\kappa_0 t^2},\qquad
 \frac{\sqrt{xz}(k_z-k_x)}{2t^2}\operatorname{pr}_{\perp}\Lambda^{1/2}{\bf e}_i .
\end{equation}
Terms of order $\zeta^{-2}$ before variation still decay afterwards. Since $\partial_C(k_x,k_z)|_0=(2x,-2z)/\kappa_0+O(1)$, the constant terms of the variation are $-2(A-B)c_i/\kappa_0^2$ and $-\sqrt{AB}\operatorname{pr}_{\perp}\Lambda^{1/2}{\bf e}_i/\kappa_0$. Their differences determine $W_i-W_j$ up to the common nonzero period factor. The remaining common part is fixed by $ W_i$ commuting with the parallel $L_i$. At infinity these axes have components $(-(A-B)e_i^tp,2\ii\sqrt{AB}\operatorname{pr}_{\perp}\Lambda^{-1/2}e_i)$, $e_i=2{\bf e}_i-{\bf1}$. They form a uniformly invertible basis after dividing the transverse plane by $\sqrt{AB}$. Thus the coefficients of $W_i$ along their axes are bounded. Also $(E_0,L_i)=(K_i,L_i)-c_i(H,L_i)$ stays bounded, so $E_0=O(B^{-1/2})$ in this orthonormal frame. The normalized spin basis $H,E_0/\sqrt{\mathfrak h}$ has bounded change of frame and inverse. Along a subsequence we obtain
\begin{equation}
 W_R\longrightarrow W_0=(a_0 I+a_1\langle c\rangle)\otimes H,\qquad a_1\ne0 .
\end{equation}

To compare the two paths, go around the period $j$ times, perform the finite loop, and retrace the first path. For nearby nonresonant parameters the first path need not close. Its endpoint still admits the deformed finite loop, since $u+w\ne0$ there and $\dd x/\dd t=u/(u+w)$ is regular on the bounded disk. The projected loop on each line contracts at an ordinary point. Algebraic coefficients return after a common finite number of circuits. Thus a separated leading space returns on every such conjugated loop. If a filtration of leading columns is required, the maps act trivially on its successive quotients. Their differences from the identity are then simultaneously strictly triangular on this space. Every nonempty product of differences has trace zero there.

For clarity, one first fixes a nonzero value of $B$ and finitely many integers $j$. For $C$ sufficiently close to zero these paths vary on a compact subset of the regular locus after arbitrarily small detours. The limit to the common period is taken along regular parameters with the same finite bound on the number of sheets. Compactness of the Grassmannian retains a common positive-dimensional invariant subspace. This avoids differentiating the subspace itself at resonance. The limiting maps are $P_{\rm per}^{-j}M_R P_{\rm per}^j$ where the loop is understood to include the common left action before taking $C=0$. Order-$l$ forward differences divided by $C^l$ have finite limits, since the difference operator is $\operatorname{Ad}_{P_{\rm per}^{-1}}-1$. For order zero subtract the identity. On sending $C$ to zero the left generator commutes with the limiting right loop and drops out. Multiply by $R^2$ and take the large-$R$ limit last. On a common nonzero invariant space every nonempty product of
\begin{equation}
 G_0,\quad [W_0,G_0],\quad [W_0,[W_0,G_0]],\quad\ldots
\end{equation}
has trace zero. Only finitely many iterates are needed by Cayley--Hamilton. Every element of the algebra they generate without a unit has vanishing power traces, hence is nilpotent. Engel's theorem gives a common null vector. The common kernel in the full space is $W_0$ invariant by the commutator recursion, so it contains a $W_0$ eigenvector. Taking a nonzero spin component of this vector proves Eq.~\eqref{a:joint}.

\lead{Eliminating the species vector}
This last step uses real symmetry, without positivity of the individual $P_i$. Write $\prod_i(y-q_i)=y^3+e y-f$. For a large real parameter $r_0$ of the sign of $f$ (positive if $f=0$) use
\begin{equation}
 c_i=a(q_i^2+r_0 q_i+s),\qquad
 s=e-f/(2r_0),\quad a^{-2}=r_0^2+e-f/r_0,\quad m_0=a^2(s^2+2r_0f) .
\end{equation}
Squaring modulo the cubic verifies the interpolation. Put $M_1=\langle q\rangle$, $N_1=\langle q^2\rangle$, and take an analytic eigenvalue $\lambda$ of $N_1+r_0M_1$ with orthogonal projection $\Pi$ at ordinary multiplicity. A sign and a branch in Eq.~\eqref{a:joint} persist on an interval by the vanishing of the stacked minors. Differentiation gives $\Pi M_1\Pi=\lambda'\Pi$. Compressing the variance equation shows that $\Pi M_1^2\Pi$ on this eigenspace has an eigenvalue
\begin{align}
 &\lambda-r_0\lambda'+a^2 b\ \pm 2a[r_0\lambda+f-(\lambda+r_0^2+e)\lambda'],\nonumber\\
 & b=(r_0^2-e)\lambda+[f-r_0(r_0^2+e)]\lambda'+2r_0f-\lambda^2 .
\end{align}
In particular the compression of the square has been kept distinct from the square of the compression.

At $r_0=q_{\min},q_{\max}$ the function $a^2$ has simple poles. Real symmetric analytic matrices admit analytic eigenbranches through crossings~\cite{Kato}. The compressed eigenvalues therefore have bounded expansions in integer powers there. The half-integer terms must vanish, as must the two residues. Thus
\begin{equation}
 (\lambda+r_0^2+e)\lambda'=r_0\lambda+f,\qquad b(q_{\min})=b(q_{\max})=0 .
\end{equation}
These conditions hold for every algebraic conjugate of $\lambda$. Indeed the projection is obtained by interpolation in the distinct eigenvalues, and algebraic continuation changes at most the choice of sign of $a$. At either endpoint $r_0=q_i$ the three numbers $q_j^2+r_0q_j$ take only two values, $2q_i^2$ and $-e-q_i^2$. At such an endpoint, substituting $r_0^3+er_0=f$ in $b$ gives $b=-(\lambda-2r_0^2)(\lambda+e+r_0^2)$. Hence $b=0$ forces one of those two values. If the first occurs, uniqueness for the displayed regular differential equation gives $\lambda=q_i^2+r_0q_i$. Otherwise all conjugates coincide at each of two distinct real points. The sum of their squared pairwise differences is symmetric in the conjugates. It belongs to $\mathbb R(r_0)$ and is integral over $\mathbb R[r_0]$ because the characteristic polynomial is monic. It is therefore a polynomial. The real symmetric pencil has real eigenvalues of at most linear growth, so this polynomial is nonnegative on the real axis and has degree at most two. Two distinct real zeros force it to vanish identically. Separability of the irreducible polynomial in characteristic zero makes the branch linear. Substitution again gives $\lambda=q_i^2+r_0q_i$ for some $i$.

For the unit vector in Eq.~\eqref{a:joint}, $v^tM_1v=q_i$ and $\|M_1v\|^2=q_i^2$. Hence $M_1v=q_i v$ and $N_1v=q_i^2v$. Interpolating $1,q,q^2$ at the distinct shifts gives $P_jv=\delta_{ij}v$. This contradicts positive growth on the orthogonal complement of $\bigoplus V_i$. The projection onto this complement is constant and preserves the class of formulas. Adding the pure contributions proves Eq.~\eqref{a:sum} for arbitrary real symmetric weights under the stated AdS continuation hypotheses.

\section{An obstruction at fixed frequency}\label{SM:Source}

An obstruction to spanning local Taylor data need not prevent the excitation of a particular physical wave. We give a source that tests this distinction. Use a nonextremal AdS exterior as in Sec.~\ref{SM:AdS}, distinct shifts, and one transverse multiplet with weights $(1-\eta,\eta,0)$, $0<\eta<1$. Choose $q_1,q_2$ adjacent in the ordered list, so the extra zero lies away from every background pole. In this section angles and $z$ are made dimensionless using the AdS radius. We consider Eq.~\eqref{a:scheme} for the visible fields $(v,\dd v,f)$, with the meromorphic continuation and bounded moving pole orders of Sec.~\ref{SM:Matter}. We allow a finite choice of analytic point coordinates, with the same bounds in any chart that gives the radial and angular coordinate lines. The bounds apply to each separated solution. The number of solutions superposed can be infinite.

\lead{A positive flux}
Write $\Omega_{H,i}$ for the two angular velocities in the nonrotating frame and choose signs $\sigma_i\Omega_{H,i}\le0$. Let $\chi_0$ be a smooth cutoff supported away from both axes and equal to one on an interval $I$ of nonzero length. Prescribe zero vector source. For the coefficient of $\tau^2\log\tau$ in $\varphi$ take
\begin{equation}
 s_*(z,\phi,\psi)=\chi_0(z)\sum_{m,n\ge1}
  \exp[-4^m-n^2+2^m z+\ii(\sigma_1m\phi+\sigma_2n\psi)] .
 \label{a:source}
\end{equation}
The factor $e^{-4^m}$ dominates $e^{2^m z}$ and every power of $2^m$ on the compact support. The Gaussian in $n$ controls every angular derivative in $\psi$. The series and all its derivatives therefore converge uniformly. The time dependence is $e^{-\ii\omega T}$ with any fixed $\omega>0$. Every occupied mode has $\omega_H=\omega-\sigma_1m\Omega_{H,1}-\sigma_2n\Omega_{H,2}>0$. This choice avoids a possible cancellation of horizon fluxes of opposite signs.

For one such mode use a Gaussian null coordinate $u$ vanishing at the horizon, generator $\partial_\upsilon$ and screen metric $\gamma$. Set $B_u=0$ and use the residual gauge to set $B_\upsilon|_0=0$. Then $f_{\upsilon A}=-\ii\omega_H B_A$ there. In the Green identity for the equations of Sec.~\ref{SM:Matter} the scalar--vector term drops out because $Z^{uA}=0$. The topological current pulls back to a four-form with legs in the three-dimensional section, modulo a divergence. The inward symplectic flux, with the current divided by $\ii$ and oriented inward, is
\begin{equation}
 2\omega_H\int_{\cal H}\Omega J_\eta
 \left(\gamma^{AB}\bar B_A B_B+|\varphi|^2\right)\dd{\rm vol}_\gamma .
 \label{a:hflux}
\end{equation}
The boundary flux vanishes for zero source. Positivity then forces both horizon values to vanish.

Here vanishing on the future horizon determines the solution even for nonzero source. Set $\nu_H=-\ii\omega_H$. If the fields vanish through order $j-1$, the normal Maxwell equation first gives $j\nu_H B_{\upsilon,j}=0$ after division by the nonsingular kinetic factor. The tangential Maxwell equation and scalar equation give $2j(\nu_H+j\kappa)(B_{A,j},\varphi_j)=0$, where $\kappa>0$ is the surface gravity. The terms containing $Z^{uA}$ and $\F_{i,\upsilon A}$ gain a power of $u$. Induction gives infinite-order vanishing.

To pass to an open set differentiate the scalar equation and use the divergence and curl of $f$. The system for $Y_0=(\varphi,\dd\varphi,f)$ has a common wave principal part. In $t_0=-\log u$, after multiplication by $u$ and normalization, an angular flow of velocity $O(u)$ removes the mixed derivatives. The principal operator becomes $\partial_{t_0}^2-u{\cal A}$, where ${\cal A}$ is positive elliptic on the section after adding a constant, $\partial_{t_0}{\cal A}=O(u)$ as a form on $H^1$. The remaining terms are bounded multiples of $\partial_{t_0},u\nabla_\gamma,1$. For a compactly supported column $w$ near the end set $S_\lambda=\partial_{t_0}^2+\lambda^2-u{\cal A}$. Integration by parts gives
\begin{align}
 \|(S_\lambda-2\lambda\partial_{t_0})w\|^2={}&
 \|S_\lambda w\|^2+4\lambda^2\|\partial_{t_0}w\|^2+
 2\lambda\int u\langle({\cal A}-\partial_{t_0}{\cal A})w,w\rangle\,\dd t_0 .
\end{align}
Pairing $S_\lambda w$ with $w$ also controls $\lambda^3\|w\|^2$ by this right-hand side. Thus the conjugated lower terms can be absorbed for large $\lambda$. Apply the estimate to $e^{\lambda t_0}Y_0$ cut off below $T+1$, removing the far cutoff by flatness at fixed $\lambda$. Letting $\lambda$ increase proves vanishing beyond $T+2$. Interior elliptic continuation finishes the argument.

For existence use the zero-source domains of Sec.~\ref{SM:AdS}. The kinetic coefficient $\Omega J_\eta$ is smooth and positive up to the two ends in the physical normalization. After division the wave principal part and the indicial powers are the same as for a pure vector and scalar. The index-zero deformation applies also to the scalar gauge and constraint equations, which have the same zero-trace argument. Thus the zero-source operator in the fixed gauge is invertible on each occupied weight. If $V_0$ lifts the asymptotic source and ${\cal P}$ is the gauge-fixed operator, the solution is $V_0s_*-{\cal P}^{-1}{\cal P}V_0s_*$. The constraint solves its homogeneous equation and vanishes. The large-weight estimate of Sec.~\ref{SM:AdS} depends on the principal part, positive end coefficients and bounds for lower terms, all retained here. Hence the smooth sum exists and is unique in the prescribed support. Its flux is strictly positive by Eq.~\eqref{a:hflux} and zero-trace uniqueness.

\lead{Keeping the frequency fixed}
A relation valid at generic cyclic momenta could vanish identically on a specified frequency slice. We perform the reduction of Sec.~\ref{SM:Matter} directly on the line $n=Nm$, $p=p_0+\ii m p_N$, with $p_0=(-\ii\omega,0,0)$ and $p_N=(0,\sigma_1,\sigma_2 N)$ in physical coordinates. The first angle fixes the potential gauge since $m\ne0$. In the formal scaling $m=\epsilon^{-1}$ the fixed term enters only at positive order in $\epsilon p$. We now show that one of the first eleven positive integers $N$ suffices.

Put $d_x=4D$, $d_z=4Y$ and $\dd\xi=\dd x/\sqrt{d_x}$, $\dd\zeta=\dd z/\sqrt{d_z}$, with $\xi=0$ at infinity. Use $p$ for the transform of $p_N$ to the matrix coordinates of Sec.~\ref{SM:Fields}. Write the cyclic potential as
\begin{equation}
 F(\xi)+H(\zeta)=f_0(x)+g_0(z),\qquad
 f_0=p^tX^{-1}\Lambda p,\quad
 g_0=p^t W^{-1}\Lambda p=\frac{c_1}{z-r_1}+\frac{c_2N^2}{z-r_2},
 \label{a:jac}
\end{equation}
where $r_0=1/h,r_1=a^2,r_2=b^2$ and $c_1c_2\ne0$. The last equality follows by using the three cyclic eigenvectors of $M$. Inversion of the cubics gives meromorphic $x(\xi),z(\zeta)$. In particular $x$ has a double pole at zero and $z$ is elliptic with one double pole $\zeta_\infty$ per period cell.

For any fixed meromorphic germ $Z(\xi)$ away from the two angular poles, $f_0(x(\xi))+g_0(Z(\xi))$ cannot vanish identically for more than two slopes. Indeed vanishing of the three coefficients in $N$ determines the whole symmetric spatial block. In the eigenbasis of $M$, write $\widetilde Q$ for $Q$ and $s$ for the two spatial indices. Taking its Schur complement gives
\begin{equation}
 \widetilde Q_{ss}-\frac{\widetilde Q_{s0}\widetilde Q_{0s}}{x+r_0+\widetilde Q_{00}}=(-Z-x)I_2 .
\end{equation}
Both constant matrices on the left must be scalar by taking the trace-free part. The rank-one product must then be zero. This would give $Q$ a repeated eigenvalue.

Discard at most two positive slopes for $c_1+c_2N^2=0$ or $g_0(r_0)=0$. Now $F$ has a double zero at zero, and the only multiple zeros of $H$ occur at translates of $\zeta_\infty$. An identically zero characteristic line $\xi\pm\ii\zeta={\rm const.}$ must pass through such a point at $\xi=0$. Evenness at the pole reduces both choices to $Z=z(\zeta_\infty+\ii\xi)$, excluding at most two slopes. Finally, if $f_0(t-z)+g_0(z)$ vanished identically for a constant $t$, then $t-r_1$ would be a root of $\det X$. Each of the three candidates excludes at most two slopes by taking $Z=t-x(\xi)$. This accounts for at most ten exclusions.

\lead{Why the coordinate lines are forced}
For completeness, a varying additive phase in orthogonal coordinates obeys $a U^2+d V^2+V_0=0$, with $U=U(x,c),V=V(z,c)$ and $c$ a separation label. Differentiating in $c$ factors $a/d$ into a function of each coordinate. Rescale the coordinates to make the two coefficients equal. The remaining potential is then additive. This gives a quadratic first integral of the two-dimensional Jacobi metric.
For nonorthogonal coordinates $X_0,Z_0$ choose the sign of the Jacobi metric to be positive locally. This is possible by a common complex scaling of the momenta. The compatibility of the two lifted coordinate derivatives on the momentum conic is a rational identity there. It holds on an open arc of the complex conic by the varying phase, hence also at ordinary real directions. Write the two coordinate lengths as $h_1,h_2$ and their included angle as $\theta$. A unit covector has components $h_1\cos\alpha$ and $h_2\cos(\alpha-\theta)$. Vanishing of their crossed derivatives gives
\begin{equation}
 \alpha_{Z_0}=a\cot\alpha,\qquad
 \alpha_{X_0}=\theta_{X_0}+b\cot(\alpha-\theta),\qquad
 a=(\log h_1)_{Z_0},\quad b=(\log h_2)_{X_0}.
\end{equation}
If $ab\ne0$, compare double poles of the compatibility identity at $\alpha=0,\theta$. They give $\theta_{X_0}=b\cot\theta$ and $\theta_{Z_0}=a\cot\theta$. The constant and simple-pole terms give $\theta_{X_0 Z_0}=0$ and $b_{Z_0}=-2ab\csc^2\theta$. Differentiating the first double-pole identity now forces $\cot\theta=0$. If $a=0$ and $b\ne0$ then $b_{Z_0}=\theta_{Z_0}=0$. Reparametrizing $Z_0$ makes that direction Killing. The other case follows by interchange. If both vanish, rescale the lengths to one. The angle is additive and the metric is flat, as seen by integrating two planar unit vectors with the specified difference of angles. Thus any genuinely nonorthogonal choice would give a linear integral.

In isothermal coordinates the trace-free coefficients $A,B$ of a quadratic integral obey the Cauchy--Riemann equations. Eliminating its trace from the two remaining symmetrized derivative equations gives
\begin{equation}
 B(F''-H'')+3(B_\xi F'-B_\zeta H')+2(F+H)B_{\xi\xi}=0,\qquad
 2\ii B=L(\xi+\ii\zeta)-R(\xi-\ii\zeta).
 \label{a:web}
\end{equation}
Fix the second argument in a small disk. This is a second-order linear equation for $L$. At any given first argument the fixed value can be chosen so that there is no pole and the leading coefficient is nonzero. Failure would give an identically zero characteristic line. On overlaps the equation holds for every value in the disk by analytic continuation. Switching the fixed value along a path therefore extends $L$ to an entire function, and likewise $R$. At each double pole $\zeta_0$ of $H$ the fourth-order coefficient forces $B(\xi,\zeta_0)=0$. Thus $L(s)=R(s-2\ii\zeta_0)$. Period translates give two independent periods of the entire function $R$. It is constant, $B=0$, and the only nontrivial quadratic integral gives the original coordinate lines. A linear integral would square to one with these lines. It would require a cyclic coordinate, whereas both potentials vary.

\lead{Changing direction on a fixed cone}
At $t=t_*$ put $R=-a^t S^{-1}W$, $T=a^t S^{-1}X=R+a^t$, with $a$ as in Sec.~\ref{SM:Matter}. Write $C^{-1}=(X^{-1}+W^{-1})\Lambda$, $u=\dot x,w=\dot z$. On the conic $u^2/d_x+w^2/d_z+p^tC^{-1}p=0$ the numerator of Eq.~\eqref{a:expo} is obtained from
\begin{equation}
 PA=d_x(RC^{-1}p)^2+d_z(TC^{-1}p)^2+(uR+wT)C^{-1}(uR+wT)^t .
\end{equation}
This follows by differentiating $S^{-1}W$ in the potential. If $A/(u+w)^2$ were constant, the difference of these quadratics would be a multiple of the conic equation, irreducible at a general point by the slope choice. Comparing the three quadratic coefficients gives $-d_xRC^{-1}a=d_zTC^{-1}a$. Multiply out using $WC^{-1}=SX^{-1}\Lambda$ and $XC^{-1}=SW^{-1}\Lambda$ to obtain
\begin{equation}
 a^t(\ad X-\ad W)\Lambda a=0 .
\end{equation}
Along the divisor $X=S-M-zI$. The quadratic terms cancel, but the linear coefficient is
\begin{equation}
 -\sum_i(\tr S-s_i)\lambda_i a_i^2
 =-2\left(\sum_i s_i a_i\right)\left[\sum_i s_i(\tr S-s_i)a_i\right]=-2P/j\ne0.
\end{equation}
Here $\sum a_i=0$, $\sum a_i/s_i=-1$ and $\sum s_i a_i=1/j$. This proves the variation required for the monodromy obstruction at fixed frequency.

\lead{A determinant at the boundary}
Unbounded rank of the differentiated scalar rows over rational functions of $m$ would now give the scan of Sec.~\ref{SM:Matter} and hence the forbidden transport. Finite rank gives a nontrivial common relation, after clearing denominators,
\begin{equation}
 \sum_{j=0}^{J_0}\sum_{a=0}^{d} c_{ja}(x,z)\,m^a\partial_z^j v_m=0 .
\end{equation}
Take the direct sum of the finitely many evaluation spaces before finding this dependence. Exceptional weights can be included by multiplying by a polynomial vanishing on them. The relation persists under distributionally convergent sums at fixed weight. For $K=(J_0+1)(d+1)$ distinct positive integers $m_\ell$ the matrix with entries $m_\ell^a\partial_z^j v_{m_\ell}$ must therefore have zero determinant on an open set. The actual fields are analytic in the interior by ellipticity. This extends the determinant identity to the whole interior, without requiring any continuation of $c_{ja}$ to the boundary.

Multiply each column by $x^2/\log(x^{-1/2})$ and take the boundary limit. Since $v=\varphi/\Omega$, this extracts precisely the source. On $I$ each column contains a common nonzero exponential, leaving
\begin{equation}
 \det\left[m_\ell^a\,2^{jm_\ell}\right]_{(j,a),\ell}=0 .
\end{equation}
A nonzero linear combination of the real functions $t^a e^{j(\log 2)t}$ has at most $K-1$ distinct real zeros. Divide out the smallest exponential and differentiate $d+1$ times to kill its polynomial. Rolle's theorem and induction on the number of exponentials give the bound. Thus the determinant is nonzero. This contradicts the relation forced by separation. The order of the quantifiers matters. The source in Eq.~\eqref{a:source} is fixed once the signs of the horizon angular velocities and the cutoff have been chosen. For each admissible scheme and each positive frequency one can then select finitely many occupied weights that contradict the scheme. The witnessing weights may depend on the scheme. The positive flux belongs to the solution in the occupied Fourier sectors. Uniqueness in a sector outside that support is unnecessary.

\bibliography{references}